\documentclass[aps,twocolumn,floats,pre,superscriptaddress,nofootinbib]{revtex4-1}

\usepackage{graphics,graphicx,epsfig}
\usepackage{amssymb,color}
\usepackage{epsf,epstopdf,wrapfig}
\usepackage{amsmath}
\usepackage{amsmath}
\usepackage{amssymb}
\usepackage{graphicx}
\usepackage{bm}
\usepackage{xr}
\usepackage{scrextend}
\definecolor{purple}{rgb}{0.58, 0.44, 0.86}
\usepackage{lipsum}  
\usepackage{float}

\newcommand{\beqa}{\begin{eqnarray}}
\newcommand{\eeqa}{\end{eqnarray}}

\newcommand{\beq}{\begin{equation}}
\newcommand{\eeq}{\end{equation}}

\def\qs{q_\mathrm{self}}
\def\qc{q_\mathrm{cross}}

\def\tr{\mathrm{Tr}}

\begin{document}

\makeatletter
\let\SM@addcontentsline\addcontentsline
\renewcommand{\addcontentsline}[3]{}
\makeatother

\title{A random matrix theory of cellular memory}




\author{Andrea Cavagna}
\affiliation{Istituto Sistemi Complessi, Consiglio Nazionale delle Ricerche, UOS Sapienza,  Rome, Italy}
\affiliation{Dipartimento di Fisica, Sapienza Universit\`{a} di Roma,  Rome, Italy}
\affiliation{Istituto Nazionale di Fisica Nucleare, Sezione Roma 1, Rome, Italy}

\author{Alessandro Corsi}
\affiliation{Dipartimento di Medicina Molecolare, Sapienza Universit\`{a} di Roma,   Rome, Italy}

\author{Giuseppe Giannicola}
\affiliation{Dipartimento di Scienze Anatomiche, Istologiche, Medico Legali e dell'Apparato Locomotore, Sapienza Universit\`{a} di Roma,  Rome, Italy}

\author{Irene Giardina}
\affiliation{Dipartimento di Fisica, Sapienza Universit\`{a} di Roma,  Rome, Italy}
\affiliation{Istituto Sistemi Complessi, Consiglio Nazionale delle Ricerche, UOS Sapienza,  Rome, Italy}
\affiliation{Istituto Nazionale di Fisica Nucleare, Sezione Roma 1,  Rome, Italy}

\author{Tom\'as S. Grigera}
\affiliation{Instituto de F\'\i{}sica de L\'\i{}quidos y Sistemas Biol\'ogicos, CONICET and  Universidad Nacional de La Plata,  La Plata, Argentina}
\affiliation{CCT CONICET La Plata, Consejo Nacional de Investigaciones Cient\'\i{}ficas y T\'ecnicas, Argentina}
\affiliation{Departamento de F\'\i{}sica, Facultad de Ciencias Exactas, Universidad Nacional de La Plata, Argentina}
\affiliation{Istituto Sistemi Complessi, Consiglio Nazionale delle Ricerche, UOS Sapienza,  Rome, Italy}
    
\author{Stefania Melillo}
\affiliation{Istituto Sistemi Complessi, Consiglio Nazionale delle Ricerche, UOS Sapienza,  Rome, Italy}
\affiliation{Dipartimento di Fisica, Sapienza Universit\`{a} di Roma,  Rome, Italy}

\author{Biagio Palmisano}
\affiliation{Istituto Sistemi Complessi, Consiglio Nazionale delle Ricerche, UOS Sapienza,  Rome, Italy}
\affiliation{Dipartimento di Medicina Molecolare, Sapienza Universit\`{a} di Roma,   Rome, Italy}

\author{Leonardo Parisi}
\affiliation{Istituto Sistemi Complessi, Consiglio Nazionale delle Ricerche, UOS Sapienza,  Rome, Italy}
\affiliation{Dipartimento di Fisica, Sapienza Universit\`{a} di Roma,  Rome, Italy}

\author{Mara Riminucci}
\affiliation{Dipartimento di Medicina Molecolare, Sapienza Universit\`{a} di Roma,   Rome, Italy}

\author{Francesco Saverio Rotondi}
\affiliation{Dipartimento di Fisica, Sapienza Universit\`{a} di Roma,  Rome, Italy}

\begin{abstract}
Cellular memory is determined by the transmission of thousands of regulatory factors from mother to daughter, 
each of them potentially influencing the others, making the complexity of the problem staggering. 
But do we actually need to know the values of all these couplings to predict cellular memory?
A seventy-year-old anomaly in cell lineages suggests that we may not:
cell-cycle time correlations within the same generation
are far stronger than those between different generations,
a paradox consistently observed in a vast array of
systems, pointing to a cellular memory largely
indifferent to the specific values of the inheritance couplings.
Here, by tracking lineages of primary human
bone marrow stromal cells to unprecedented depth and precision, we show that the kin
paradox is a very general consequence of irreversibility in high dimension,
thus justifying a random-matrix theory of cell-state memory. The theory
reproduces the correlation data remarkably well, requiring no
knowledge of the actual couplings, but only a few biological traits: weak self-talk, 
strong and directional cross-talk.
It also yields a parameter-free prediction---cousins are just sisters
squared---which we find satisfied across very diverse cell types.
Finally, we demonstrate that the experimental sister--grandmother correlation gap gives a direct measure of the
entropy production rate of inheritance, nearly one bit per division in primary
bone marrow stromal cells.
\end{abstract}
\maketitle

{\bf Introduction.}
Cellular memory---namely how dividing cells pass their internal state on to
their progeny---is a central problem in cell biology, with consequences from
embryonic development to tissue regeneration and cancer
\cite{burrill2010making,bonasio2010molecular,raj2008nature}. Cell-state
inheritance, however, is determined by a {\it huge} number of epigenetic,
transcriptional and biochemical factors, and by their couplings, which measure how 
strongly each factor in the mother influences those in the daughter.
Specifying all these quantities seems hopeless; can the problem be simplified?

Time-lapse microscopy \cite{locke2009using} offers a way in, as it can produce deep lineages 
and kin correlations, probing cell states that are not directly accessible \cite{hormoz2015inferring}.
Since the earliest studies \cite{powell1955some,froese1964distribution}, these correlations have presented
a puzzling yet remarkably consistent picture: the cell-cycle times of cousins
are far more correlated than those of mother and daughter, and more generally
correlations within a generation are much stronger than those across
generations. This {\it kin paradox} takes the same form in cell types very
different from each other, ranging from bacteria to mammalian cells, including
primary and cancer cell lines. Such universality suggests an underlying cause that 
largely transcends the molecular details.

The problem, then, seems amenable to simplification; the question is how. Two
routes are available, and they sacrifice opposite things. The standard approach
gives up dimensionality and saves specificity, retaining only a {\it few} clear
biological mechanisms; the right mechanisms must be guessed system by system, 
and no model has so far accounted for the general pattern of kin correlations \cite{staudte1984additive, cowan1986bifurcating, sandler2015lineage, chakrabarti2018hidden,martins2018cell, mosheiff2018inheritance,kuchen2020hidden, hughes2022patterns,govindaraj2022transcriptional}. 
Here we show that the better strategy is the opposite: dimensionality matters far more than specificity,
hence the number of factors must be kept {\it very large}, while it is not essential to
specify what they are, nor how they are coupled. Thus, in the spirit of May's approach to complex ecosystems \cite{may1972will}, we describe the hereditary transmission of the cell state through a large random matrix, drawn from an ensemble defined by just a handful of biological traits. The resulting theory not only explains the kin paradox at
a very general level, but also gives a quantitative account of new lineage
data that we obtained on primary human bone marrow stromal cells (BMSCs).
Finally, our theory yields a parameter-free prediction, which we successfully
test on fourteen widely different biological systems.

\begin{figure*}
\centering
\includegraphics[width=1.0 \textwidth]{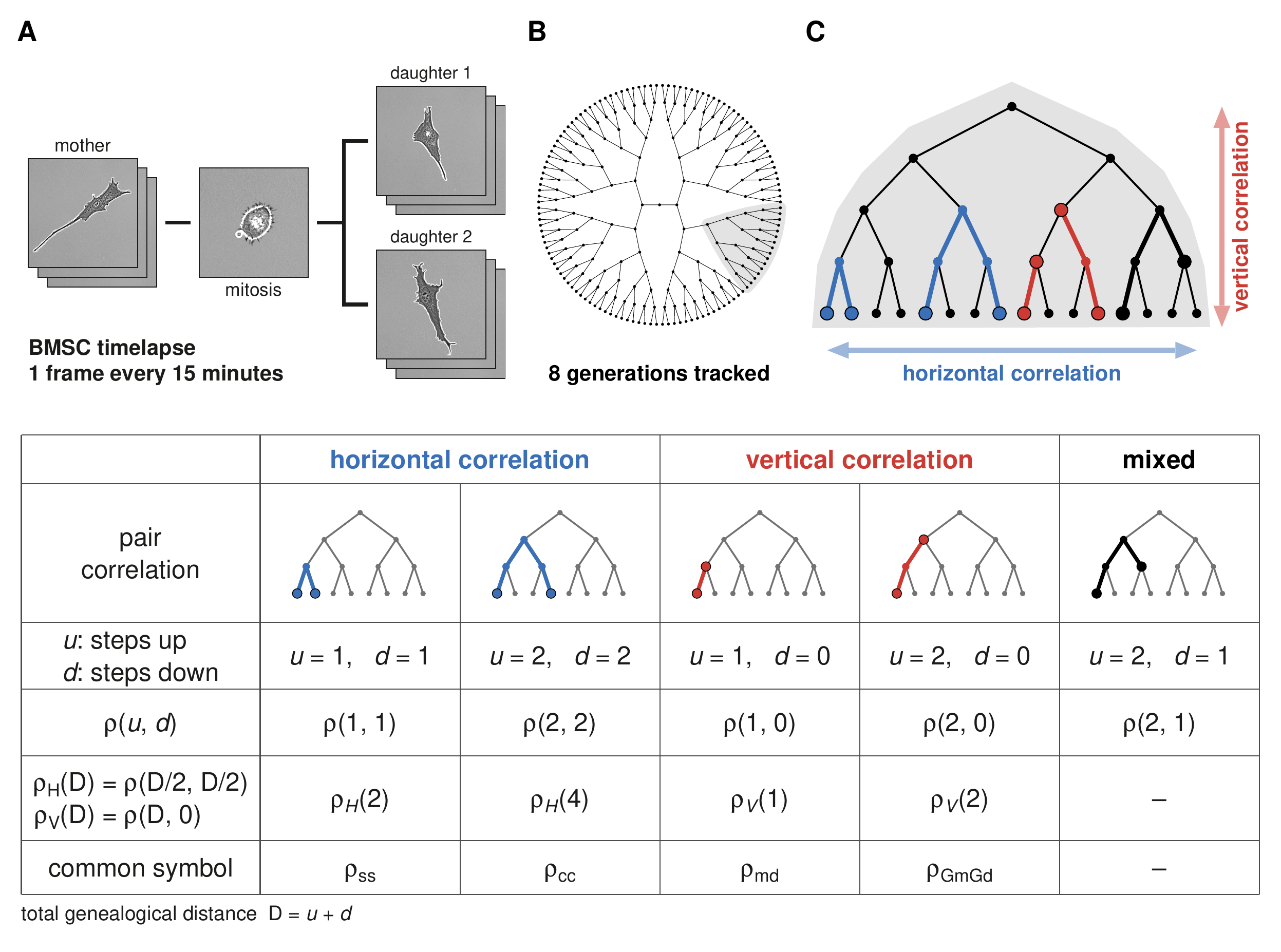}
\caption{
\textbf{From time-lapse to kin correlations.}
\textbf{(A)} 32 colonies of primary BMSCs were imaged by phase-contrast
time-lapse microscopy, starting from a single root cell, 
always plated within passage 3.
\textbf{(B)} Each lineage is tracked up to the birth of the eighth generation, so that division times
are available up to the seventh generation (cells are nodes in this representation).
\textbf{(C)}
Horizontal correlations connect cells of the same generation (sisters,
cousins, second cousins, etc.); vertical correlations connect a cell
with one of its ancestors (mother, grandmother, great-grandmother, etc.); all other pairs
(e.g.\ aunt--niece) are mixed. 
\textbf{(Table)}
A correlation pair is identified by the number
of generations $u$ one has to go {\it up} from the first cell to reach the closest
common ancestor, and the number of generations $d$ one has to go {\it down}
from the ancestor to reach the second cell, with the convention $u\geq d$.
The Pearson correlation between the cell-cycle times is denoted $\rho(u,d)$, where
$D=u+d$ is the total genealogical distance. The same kin pair occurs at different levels
of the tree, and correlations are averaged over all occurrences.}
\end{figure*}

\begin{figure*}
\centering
\includegraphics[width=1.0 \textwidth]{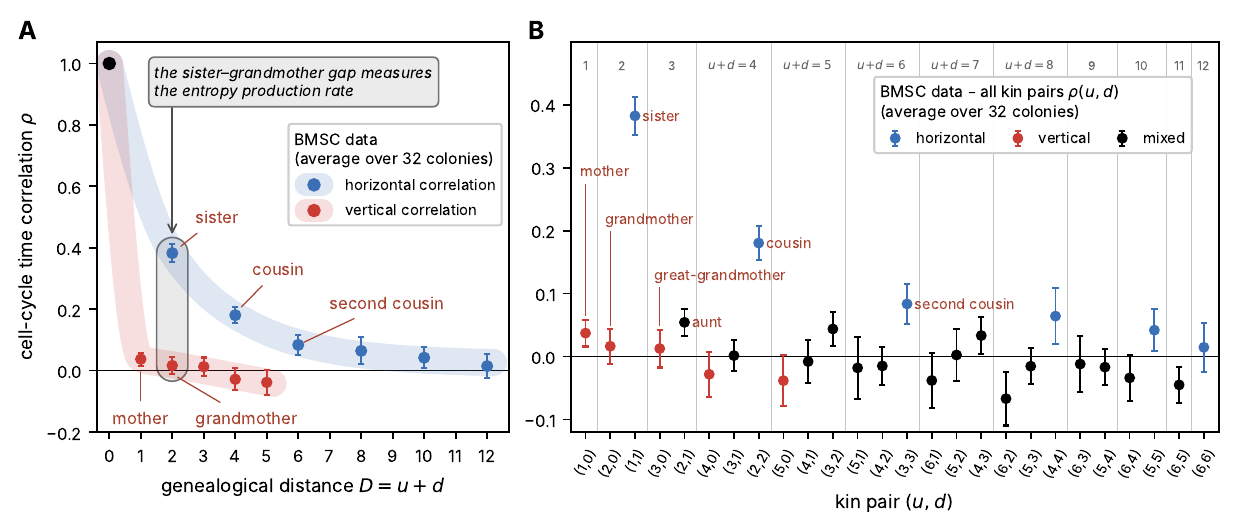}
\caption{
\textbf{Kin paradox on the BMSC dataset.}
\textbf{(A)} Experimental horizontal (blue) and vertical (red) correlations of
the cell-cycle time in human primary BMSCs,
as a function of the total genealogical distance $D$; at $D=0$ the correlation
is $1$ by definition. Bands are guides to the eye. Horizontal
correlations decay slowly and remain sizeable over many generations, while
vertical correlations are small already at $D=1$. In high dimension, the gap 
between sister and grandmother correlations is a measure of 
the entropy production rate.
\textbf{(B)} All  BMSC kin correlations $\rho(u,d)$, ordered by total
genealogical distance: within each sector of constant $D$ the
horizontal pair is always the highest and the vertical one the lowest, which is the kin paradox. All correlations are averaged over 32 colonies
from 11 independent experiments, carried out over two years; error bars are the larger 
of the standard error across colonies and the error propagated from the colony-by-colony estimates (see Methods). 
}
\end{figure*}

{\bf The naive expectation about kin similarity.}
The mother-to-daughter transmission of the cell state cannot be perfect, due to
various sources of stochasticity, hence we expect the kin
correlation between the division times of two cells to decay by the same amount
at each mother--daughter step separating them on the lineage. A very simple
inheritance model helps to fix ideas: the fluctuation $x$ of the
cell-cycle time  is passed from the mother $m$ to the two
daughters, $d_1, d_2$, with an accuracy $q<1$, plus some stochastic noise,
\begin{equation}
\left\{
\begin{aligned}
x_{d_1} &= q \, x_{m} + \xi_{d_1}  
\\
x_{d_2} &= q \, x_{m} + \xi_{d_2} \ ,
\end{aligned}
\right.
\label{sim0}
\end{equation}
where the noise has variance $\langle \xi_a\xi_b\rangle = \lambda^2 \delta_{ab}$.
In a stationary lineage $\langle  x_m^2\rangle = \langle  x_{d_1,d_2}^2\rangle$,
so that the Pearson correlation between mother and daughter,
$\rho_\mathrm{md}= \langle x_{m}x_{d_1}\rangle/\langle x^2\rangle$, is equal to
the accuracy itself, $\rho_\mathrm{md}=q$. Sisters and cousins are separated by
two and four steps respectively (Fig.1), so that $\rho_\mathrm{ss}=\rho_\mathrm{md}^2$
and $\rho_\mathrm{cc}=\rho_\mathrm{md}^4$; according to this rather  naive model, the 
general correlation between two cells separated by $u$ steps up and $d$ steps down is
therefore given by,
\beq 
\rho(u,d) = q^{u+d} \ ,
\label{semolino}
\eeq
hence it depends only on the total genealogical distance, $D=u+d$, and not on
the specific way the steps are taken on the tree. 

{\bf The kin paradox.}
As Powell first discovered in his pioneering experiments on bacteria
\cite{powell1955some}, and as every experiment of the past seven decades has
confirmed \cite{froese1964distribution, sandler2015lineage,
chakrabarti2018hidden, martins2018cell, mosheiff2018inheritance,
kuchen2020hidden, vashistha2021non, hughes2022patterns,
govindaraj2022transcriptional}, this naive expectation is emphatically
violated by actual biological lineages: not only
$\rho_\mathrm{ss}\gg\rho_\mathrm{md}^2$ and
$\rho_\mathrm{cc}\gg\rho_\mathrm{md}^4$, in blatant contradiction with
\eqref{semolino}, but---very surprisingly---experiments report that $\rho_\mathrm{cc}\gg\rho_\mathrm{md}$.
How is {\it that} possible? Cells that only have the grandmother in
common, separated by four mother--daughter steps, are more akin than a daughter
to her mother! This seems positively bizarre, whence the paradox.

We present here new experimental data on human primary BMSCs, 
a well-characterized population of skeletal stem
and progenitor cells \cite{bianco2013meaning,bianco2015skeletal}.
Our dataset probes the
kin paradox at an unprecedented level of depth and resolution: we measure 26
kin correlation pairs, out to $D=12$, in 32 lineages (Fig.2 and Methods---the
deepest set published so far on mammalian cells reported 9 pairs out to $D=6$
\cite{kuchen2020hidden}). These data show that even {\it second} and
{\it third} cousins ($D=6$ and $D=8$) are more correlated than mother and
daughter ($D=1$). In fact, BMSC data are deep enough to state the paradox at the level of
{\it functions}, rather than of a handful of correlations.
Let us call {\it horizontal} the correlation between two cells belonging to the
same generation, $\rho_\mathrm{H}(D) = \rho(D/2,D/2)$, and {\it vertical} that
between two cells one of which is a direct descendant of the other,
$\rho_\mathrm{V}(D) = \rho(D,0)$ (Fig.1). Equation \eqref{semolino} predicts the
two to be the same, $\rho_\mathrm{H}(D)=\rho_\mathrm{V}(D)$, whereas BMSC
data show that horizontal correlations are much
larger than vertical ones, at all distances (Fig.2),
\beq
\rho_\mathrm{H}(D) > \rho_\mathrm{V}(D) \ .
\label{paradox}
\eeq
Inequality \eqref{paradox} is the general form of the kin paradox,
and the one we shall use throughout the rest of this work.

The most natural step beyond model \eqref{sim0}---and still a standard strategy---rests on the observation that sisters 
are a special pair of cells, as they share part of their state at birth: a factor fluctuating during the mother's cycle is
passed on to both daughters at nearly the same value, raising
$\rho_\mathrm{ss}$, while that same fluctuation erodes the memory of the
mother's own cycle time, lowering $\rho_\mathrm{md}$.
This idea was formalized in \cite{staudte1984additive,cowan1986bifurcating} by
introducing correlated sisters' noise (CSN) into the
one-dimensional dynamics of \eqref{sim0}: when  $\langle \xi_{d_1}\xi_{d_2}\rangle  = \lambda^2 \varphi$, 
the sisters' shared noise, $\varphi$, can be used
to match the experimental value of $\rho_\mathrm{ss}$, which thus becomes the
second parameter of the model, besides $q=\rho_\mathrm{md}$. In this way, how large
$\rho_\mathrm{ss}$ is with respect to $\rho_\mathrm{md}$ is just a matter of parameters, 
while the nontrivial prediction of CSN becomes:
$\rho_\mathrm{cc}  =  \rho_\mathrm{ss}\, \rho_\mathrm{md}^2$
\cite{cowan1986bifurcating}. But this relation implies
$\rho_\mathrm{cc} < \rho_\mathrm{md}$, exactly the opposite of the kin paradox! 
In fact, experiments consistently show that $\rho_\mathrm{cc}  \gg \rho_\mathrm{ss} \rho_\mathrm{md}^2$
\cite{sandler2015lineage,hughes2022patterns}; in BMSC data
$\rho_\mathrm{cc}=0.18$, while $\rho_\mathrm{ss} \rho_\mathrm{md}^2
=5\cdot10^{-4}$. The only way to account for cousins would be to
add a further parameter, $\varphi_\mathrm{cc}$, tuned to set
$\rho_\mathrm{cc}$ to its experimental value; but this would be pointless:
unlike sisters, cousins are born at two distinct divisions, so there is no
shared event that could justify such a noise, and the whole operation would merely
turn the quantities we are supposed to predict into parameters of the model.
In conclusion, CSN alone does not resolve the kin paradox (see Supplemental Material (SM), Sec.~2.2.1 for a CSN fit of
all BMSC correlation pairs).

{\bf The multi-dimensional model.}
 As several authors have noted \cite{hormoz2015inferring, kuchen2020hidden, hughes2022patterns}, there is only so much we can do as long as we try to write a hereditary dynamics directly for the phenotype. In fact, the fluctuation of the division time, $x=\tau-\langle\tau\rangle$, is determined by {\it many} factors regulating the cell state, and these hidden factors are the ones actually transmitted by inheritance. This means that we must go from a one-dimensional hereditary dynamics to a multi-dimensional one. Let us call $\mathbf y = \{y_1, \dots, y_M\}$ the vector of the $M$ factors regulating the cell-cycle time. The simplest model then is one in which the state vector $\mathbf y$ is subject to the same linear hereditary dynamics described above, namely \cite{kuchen2020hidden,hughes2022patterns},
\begin{equation}
\left\{
\begin{aligned}
\mathbf y_{d_1} &= \mathbb Q \, \mathbf y_{m} + \bm \xi_{d_1} \\
\mathbf y_{d_2} &= \mathbb Q \, \mathbf y_{m} + \bm \xi_{d_2} \ .
\end{aligned}
\right.
\label{GLIM}
\end{equation}
Through the {\it inheritance matrix}, $\mathbb Q$,  each factor of the daughter becomes a linear combination of the factors of the mother, plus some noise.\footnote{Stationarity requires the spectral radius of $\mathbb Q$ to be smaller than one (SM Sec.~4.2).} The noise---which now has dimension $M$---is completely uncorrelated and isotropic in the cell-state space, $\langle \xi_{a,i} \xi_{b,j} \rangle  = \lambda^2 \delta_{ab} \delta_{ij}$. Finally, a vector $\mathbf f = \{f_1, \dots, f_M\}$ determines the linear connection between the cell-state factors and the phenotype,  
\beq
x = f_1 y_1 + \dots + f_M \, y_M \ .
\eeq
In this model, the Pearson correlation of the division times of two cells separated by $u$ steps up and $d$ steps down is given by (SM Sec.~4.3---\cite{kuchen2020hidden,hughes2022patterns}), 
\beq
\rho(u,d) =  \frac
{\mathbf f^\intercal \,\mathbb Q^u \, \mathbb C \, (\mathbb Q^\intercal)^{d} \, \mathbf f}
{\mathbf f^\intercal \,\mathbb C \, \mathbf f}  \ ,
\label{sumo}
\eeq
where $C_{ij} = \langle y_i y_j \rangle$ is the equal-generation correlation matrix of the cell-state factors (the symbol $^\intercal$  denotes the transpose).
In one dimension everything is a scalar, $\mathbb Q=q$, whence we recover $\rho(u,d) =q^{u+d}$. On the other hand, in dimension larger than one the correlation may depend on the specific way the $u+d$ steps are taken. 

{\bf Irreversibility.}
In the specific cases of horizontal and vertical correlations, Eq.~\eqref{sumo} becomes,
\begin{equation}
\begin{aligned}
\rho_\mathrm{H}(D) &= \frac
{\mathbf f^\intercal\, \mathbb Q^{D/2}\, \mathbb C \,(\mathbb Q^\intercal)^{D/2} \,\mathbf f}
{\mathbf f^\intercal \,\mathbb C \,\mathbf f} \\
\rho_\mathrm{V}(D) &= \frac
{\mathbf f^\intercal \,\mathbb Q^{D} \,\mathbb C \,\mathbf f}
{\mathbf f^\intercal \,\mathbb C \,\mathbf f}
\ .
\end{aligned}
\label{ussaro}
\end{equation}
From these two equations we can read a key result, 
\beq
\mathbb C \,\mathbb Q^\intercal  = \mathbb Q \,\mathbb C 
\ 
\implies
\ 
\rho_\mathrm{H}(D) = \rho_\mathrm{V}(D) 
 \ ,
\label{rev}
\eeq
or, more generally, $\rho(u,d) =h(u+d)$, namely, {\it no kin paradox}. 
Interestingly, $\mathbb C \,\mathbb Q^\intercal  = \mathbb Q \,\mathbb C$ is the general condition satisfied by a {\it time-reversible} dynamical process:
in a stationary cell lineage, reversibility means that---given a pair of consecutive cell states---%
the joint probability of observing them in the forward order (mother to daughter) and
in the backward one (daughter to mother) is the same.
A consequence of time reversibility is that sisters---one step backward and one step forward in time---should be exactly as correlated as grandmother and granddaughter, two steps forward.\footnote{The fact that detailed balance implies $\rho(u,d)=h(u+d)$ was also noted
in the completely different context of eternal cosmological inflation
\cite{harlow2012tree}.} Therefore, reversibility implies that horizontal and vertical correlations must be identical.  But experiments tell us that they are not, hence the long-standing kin paradox is the experimental fingerprint of hereditary irreversibility,
\beq 
\rho_\mathrm{H}(D) \neq \rho_\mathrm{V}(D) 
\ \ 
\implies
\ \ 
\mathbb C \,\mathbb Q^\intercal  \neq \mathbb Q \,\mathbb C  \ . 
\label{irrev}
\eeq
When the noise is isotropic, the
reversibility condition reduces to a simpler property of the inheritance
matrix alone, namely $\mathbb Q^\intercal=\mathbb Q$ (SM Sec.~4.5). The kin paradox therefore implies that 
the daughter's recombination of the mother's regulatory factors is non-symmetric.

It is important to understand that such irreversibility has nothing to do with the fact
that {\it one} mother produces {\it two} daughters; what we are describing
here is not related to the irreversible bifurcation process responsible for the increase
in the total number of cells \cite{england2013statistical}. 
Imagine the---slightly dystopian---case in which
at each mitosis one of the two daughters dies: 
in such a purely vertical
lineage
there would be no
proliferation, 
no sisters, cousins or any other horizontal family member, so we
would not be able to compare vertical to horizontal correlations;
yet, if $\mathbb Q^\intercal \neq \mathbb Q$, irreversibility would still be present in the hereditary dynamics. 
Hence, the bifurcating nature of the lineage is not the cause of irreversibility, but rather the
probe allowing us to uncover it.

\begin{figure*}
\centering
\includegraphics[width=1.0 \textwidth]{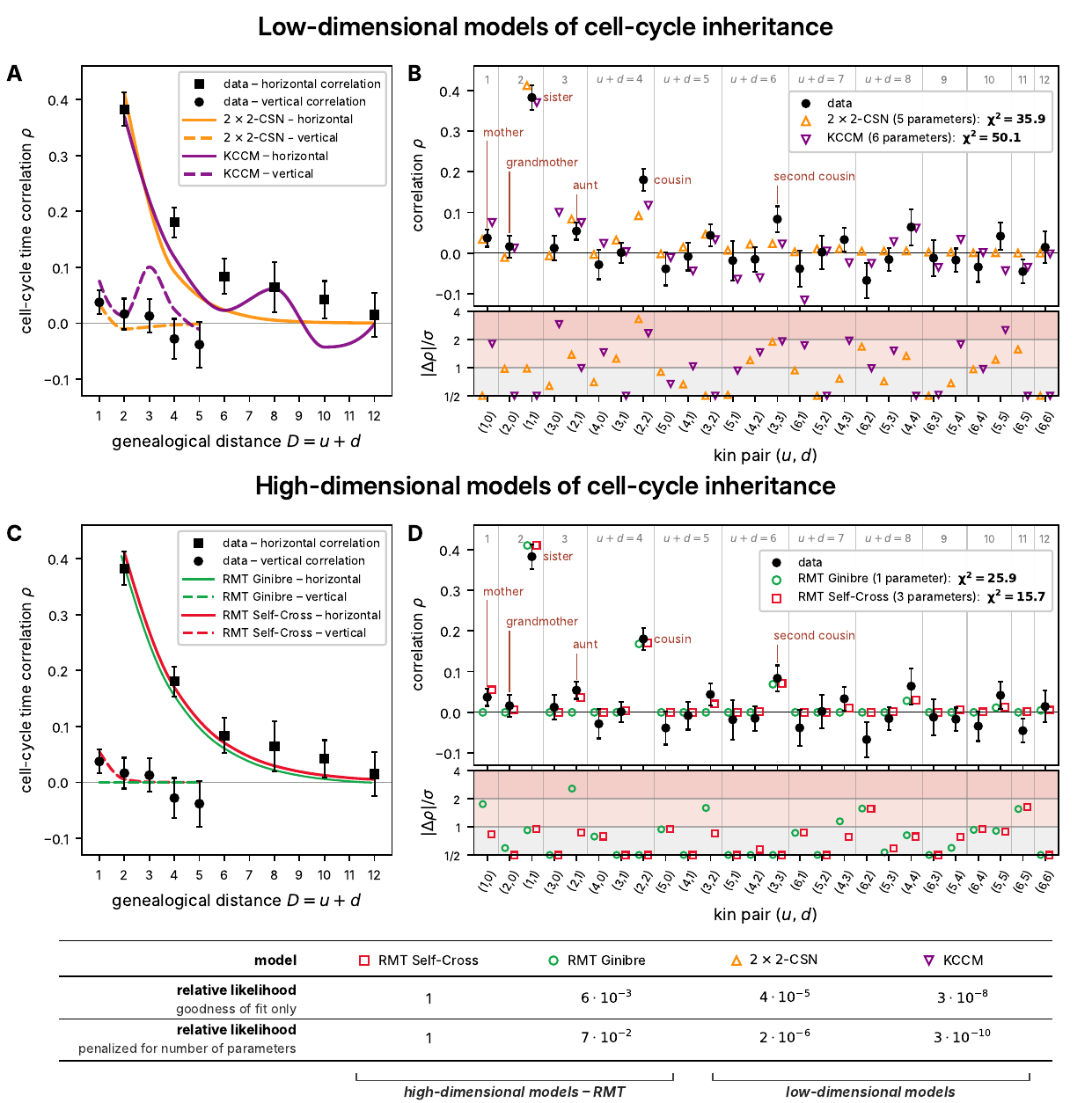}
\caption{\textbf{Low- vs high-dimensional models of cell-cycle inheritance.}
\textbf{(A, C)}~Horizontal (squares) and vertical (circles) correlations of BMSC
cell-cycle times vs genealogical distance $D=u+d$, with the best fits of
low-dimensional (A: linear $2\times2$-CSN; nonlinear circadian KCCM) and high-dimensional
models (C: RMT Ginibre; RMT Self-Cross).
Lines connect model predictions at integer $D$; solid: horizontal, dashed: vertical;
in (C) the horizontal Ginibre correlation is slightly offset for visibility, as it is nearly identical to the Self-Cross one.
\textbf{(B, D)}~All 26 kin-pair correlations $\rho(u,d)$ (black) and model
predictions (open symbols, slightly offset horizontally for clarity); the legend
gives the number of fitted parameters and
the $\chi^2$ of each fit. Bottom strips: discrepancy $|\Delta\rho|/\sigma$ on a
$\log_2$ scale; shaded bands mark $1\sigma$ and $2\sigma$; values below
$\sigma/2$ are drawn on the bottom edge.
\textbf{Table:}~Relative likelihood with respect to the best model (RMT Self-Cross), from the $\chi^2$ only
and penalized for the number of parameters with the small-sample corrected Akaike criterion (see Methods).}
\end{figure*}

{\bf Low-dimensional approach.}
Since the dimension $M$ determines the number of parameters of model \eqref{GLIM}, 
it seems a good idea to adopt a low-dimensional approach, starting from $M=2$, the smallest dimension at which $\mathbb Q^\intercal \neq \mathbb Q$ makes sense. Biologically, this amounts to assuming that the many factors determining the cell state reduce to a couple of regulatory {\it mechanisms}. A two-dimensional linear model with correlated sisters' noise (2$\times$2-CSN, 5 parameters \cite{kuchen2020hidden, hughes2022patterns}), however, does not fare well on our BMSC dataset (Fig.3A,B and SM Sec.~5.4). One may object to the linearity of the model and try a nonlinear---but still low-dimensional---dynamics. This is the case of the kicked cell cycle model (KCCM, 6 parameters), in which a circadian clock modulates the cell cycle \cite{sandler2015lineage,mosheiff2018inheritance}. 
We find, however, that the KCCM cannot fit the BMSC data either (Fig.3A,B, SM Sec.~3.1);
moreover, KCCM predicts oscillations of the cell-cycle time that we do not find in the BMSC data (SM Sec.~3.1).

\begin{figure*}
\centering
\includegraphics[width=0.80 \textwidth]{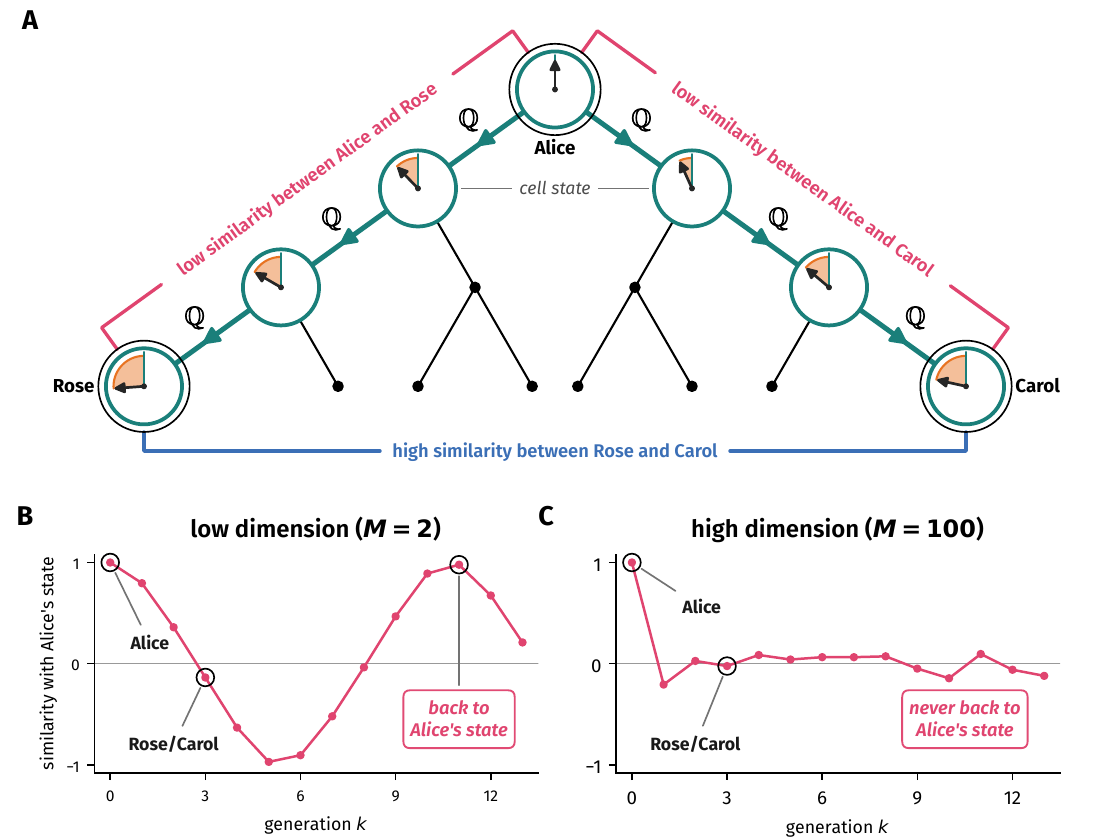}
\caption{
\textbf{Geometric origin of the kin paradox.}
\textbf{(A)} Alice is the common ancestor of Rose and Carol; at each
division the inheritance matrix irreversibly transforms the cell state by the same amount; 
Rose's and Carol's states both derive from applying $\mathbb{Q}$ three times, and they differ only because of the noise, so their horizontal similarity is high.
Instead, the vertical similarity between Alice and Rose/Carol is low, because the cell state has changed a lot.
\textbf{(B, C)} Similarity between Alice's state vector and that of her descendants $k$ generations later, measured as the cosine of the angle 
between vectors, for a Gaussian random matrix $\mathbb{Q}$
of dimension $M=2$ (B) and $M=100$ (C). In low dimension the cell state sooner or later returns close to
Alice's, so the vertical similarity cannot stay small at all genealogical distances, unless the noise itself degrades it. Instead, in high dimension
there are infinitely many directions to escape to, so that the vertical similarity drops to
zero after a couple of generations and never comes back up.
}
\end{figure*}

{\bf High-dimensional approach.}
If one assumes a low-dimensional cell state, 
everything depends on the specifics of $\mathbb Q$:
different matrices produce different results, including horizontal correlations 
{\it smaller} than vertical ones, which clashes with the universality of the kin 
paradox. We argue here for a different approach. Given our fundamental
ignorance about the values of the inheritance couplings, we make
no assumptions about how they
reduce to a few mechanisms and accept the fact that the vector
$\{y_1, \dots, y_M\}$ corresponds to {\it all} epigenetic, transcriptional and biochemical factors
regulating the cell cycle. Surprisingly, once we surrender to a {\it very} high-dimensional
cell state, instead of becoming intractable (an infinite number of
parameters!), the problem simplifies enormously: the kin paradox emerges as a very general
phenomenon and the number of free parameters
becomes {\it smaller} than in low-dimensional models, yet giving a
far better fit of the data. How is this possible?

A first hint comes from a simple geometric argument (Fig.4).
We may think of the cell state as a vector in a space of dimension $M$; at each division, 
the states of the daughters are transformed by the same inheritance matrix $\mathbb Q$, while the noise 
adds a further jiggling. This implies that the horizontal similarity between same-generation
cells is only degraded by the noise, while vertical similarity decays rapidly, due to the repeated irreversible transformations of the 
cell-state. But here is the catch: in low dimension (say, $M=2$), the cell-state vector is bound to return
close to its initial position; hence, to suppress vertical correlation at later generations, a low-dimensional model
is forced to increase the noise degradation, but in so doing it degrades also the horizontal correlation, which is exactly what happens to the
$2\times2$ model in Fig.3A.
By contrast, in high dimension, once the cell state becomes orthogonal to the initial one, there are infinitely many other directions to escape to, so that  
it {\it never} goes back for purely dimensional reasons and there is no need to increase the noise to suppress vertical correlation. This high-dimensional decoupling between the geometric decay of the vertical correlation and the noise-controlled decay of the horizontal correlation is the key to unlock the kin paradox in full generality.

\begin{figure*}
\centering
\includegraphics[width=1.0 \textwidth]{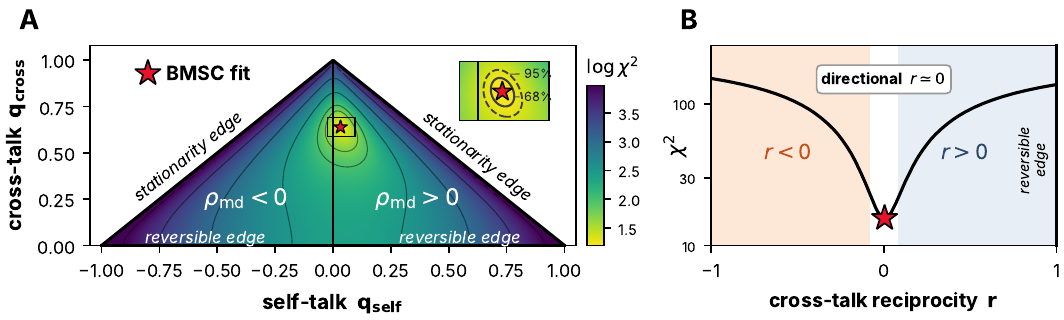}
\caption{
\textbf{RMT Self-Cross model.}
To fit the model to the data we minimize the
$\chi^2$ over the 26 BMSC kin correlation pairs in the parameters space.
\textbf{(A)}
$\chi^2$ as a
function of the self-talk $q_\mathrm{self}$ and of the cross-talk
$q_\mathrm{cross}$, with the reciprocity fixed at its best-fit value $r=0.004$
(correlations computed analytically for $M\to\infty$). The triangle is the
stationary region, where the spectral radius of $\mathbb Q$ is below one (SM Sec.~6.2.1); along its bottom edge, $q_\mathrm{cross}=0$, 
there is no cross-talk and the dynamics is reversible. The sign of the mother--daughter correlation $\rho_\mathrm{md}$ is
that of $q_\mathrm{self}$. The star is the best fit to the BMSC data: strong cross-talk; weak but non-zero and positive self-talk (the inset zooms on the boxed region around the minimum, with the $68\%$ and $95\%$ confidence contours).
\textbf{(B)} $\chi^2$ as a function of the cross-talk reciprocity
$r$, minimized over $q_\mathrm{self}$ and
$q_\mathrm{cross}$ at each $r$;
$r=1$ is the reversible (symmetric) edge. The BMSC data select $r\simeq 0$, i.e.\ cross-talk that is neither
reciprocal nor anti-reciprocal, hence likely directional, given the directed nature of biological regulatory networks.
}
\end{figure*}

{\bf From matrices to ensembles.}
Once we accept the idea that the cell state is truly high-dimensional, it becomes completely hopeless, and
utterly unnecessary, to determine the inheritance matrix element by element:
in high dimension the relevant properties of $\mathbb Q$ become self-averaging, i.e. shared
by all matrices with the same statistical features. Therefore,  it is natural to stop
structuring the inheritance matrix itself and to structure instead the {\it ensemble} it belongs to.
This is the realm of Random Matrix Theory (RMT) \cite{mehta2004random, crisanti2012products}. 
We do not mean to imply, of course,  that
the actual inheritance couplings are random: they are definitely {\it not} random at the molecular
level, but at large scale $\mathbb Q$ may display the same statistical properties as a random
matrix: natural selection does not need to fine-tune millions of individual
biochemical parameters, but rather shapes macroscopic traits \cite{gutenkunst2007universally}. 
RMT immediately delivers a crucial result. 
The degree of irreversibility of a process is quantified by its
entropy production rate, $\sigma$, namely the average
over all pairs of consecutive cell states of the log-ratio between
the forward and backward probabilities \cite{kawai2007dissipation,roldan2010estimating,seifert2012stochastic}.
In low dimension, $\sigma$ depends explicitly on the elements of $\mathbb Q$, 
hence there is not much we can say about it. On the contrary, in the high-dimensional case 
we demonstrate (SM Sec.~6.1.4) that the intensive entropy production rate is given by the sister--grandmother correlation gap (Fig.2),
\beq
\sigma = 
 \frac{\rho_\mathrm{ss} - \rho_\mathrm{GmGd}}{1-\rho_\mathrm{ss}} 
 \ .
\label{epr2}
\eeq
Since $\sigma>0$ for any irreversible process, this gap must always be
{\it positive}, that is $\rho_\mathrm{H}(2) > \rho_\mathrm{V}(2)$: in high dimension, irreversibility 
not only causes the kin paradox, 
but it predicts the correct sign 
consistently found in {\it all} experimental datasets, with zero fitting parameters.
This exact result for $D=2$ suggests that the same inequality holds for other correlations;
indeed, an extensive numerical survey of high-dimensional inheritance matrices $\mathbb Q$
shows that $\rho_\mathrm{H}(D)>\rho_\mathrm{V}(D)$ holds for every $D$, with
the only counterexamples being extremely atypical matrices with an extensive number of quasi-resonant eigenvalues (SM Sec.~7).
Applied to our BMSC data, Eq.~\eqref{epr2} gives $\sigma = 0.59$,
corresponding to about $0.9$ bits per division: each
mother--daughter transmission carries nearly one bit of information
about the arrow of time, namely about which of the two cells came first (SM Sec.~4.5.1).

{\bf High-dimensional RMT models.} 
By far the simplest ensemble for the inheritance matrix $\mathbb Q$ is one in which all
elements $Q_{ij}$ are zero-mean random numbers independent from each other. We can write, 
\beq
\mathbb Q = q \, \mathbb N  \quad , \quad q^2=\frac{1}{M}\sum_{ij} Q_{ij}^2 \ , 
\eeq
where we have singled out the mean scale of inheritance,  $q<1$, so that $\mathbb N$ is a normalized Gaussian random matrix (see Methods); this is the so-called Ginibre ensemble \cite{ginibre1965statistical}. The kin correlations for this model can be derived exactly in the limit $M\to\infty$ (see SM Sec.~6.3),
\beq
\rho(u,d)= q^{u+d} \, \delta_{u,d} \ ,
\label{ginbo}
\eeq 
which implies that all horizontal correlations are fixed by
the sisters, $\rho_\mathrm{H}(D)=\rho_\mathrm{ss}^{D/2}$, while all vertical and mixed
correlations ($u \neq d$) are zero. The striking result is that even this, namely the
{\it simplest} high-dimensional RMT model, with just one parameter, fits the data significantly better than
low-dimensional models with 5 and 6 parameters (see Fig.3C,D---the fit gives $q=0.64$).

In BMSC data, though, as well as in other datasets \cite{sandler2015lineage,kuchen2020hidden,hughes2022patterns}, 
not all vertical and mixed correlations vanish (Fig.2). The Ginibre model therefore goes too far. 
To make progress, we recognize that the influence of a
factor on itself (the {\it self-talk}) and its influence on other factors (the {\it cross-talk}) are distinct mechanisms; it is
therefore reasonable to separate them and write,
\beq
\mathbb Q = q_\mathrm{self}\, \mathbb I + q_\mathrm{cross}\, \mathbb K    \  .
\label{brodino}
\eeq
The identity matrix $\mathbb I$ represents the contribution of the self-talk to 
inheritance, while $\mathbb K$ is a traceless random matrix representing the
cross-talk (see Methods). Notice that $q_\mathrm{self}$ can
be either positive or negative, while $q_\mathrm{cross}$ is non-negative, because it multiplies
a random matrix that already has entries of both signs. The kin paradox requires irreversibility, namely a non-symmetric
$\mathbb K$, which can be quantified by its {\it reciprocity},
\beq
r = \frac{1}{M} \sum_{ij} K_{ij} K_{ji}  \ .
\label{erre}
\eeq
The model has therefore three parameters, ($q_\mathrm{self}$, $q_\mathrm{cross}$, $r$), and Ginibre is
recovered for $q_\mathrm{self} = 0$ and $r = 0$; the dynamics is reversible for $r = 1$, or---trivially---for $q_\mathrm{cross} = 0$. 
With considerable analytical effort (see SM Sec.~6.2.2), 
it is possible to derive the exact expression of the correlation, $\rho(u,d)$, 
in the limit $M\to\infty$ and use it to fit the BMSC correlation pairs, which gives (Fig.5), 
\beqa
q_\mathrm{self} &=& 0.032\pm0.011
\nonumber
\\  
q_\mathrm{cross}&=&0.639 \pm 0.016
\label{semisucatina}
 \\  
 r&=&0.004 \pm0.031
 \ .
\nonumber
\eeqa
The Self-Cross model fits the BMSC data significantly better than
 Ginibre (raising the mother and other mixed correlations from zero, thanks to the self-talk), 
 and decisively better than the low-dimensional models (Fig.3C,D).
The kin paradox observed in such a diverse array
of cell lineages can therefore be explained by three
simple ingredients: first, a very high-dimensional cell state; from a practical point of view, 
for $M \gtrsim 100$ all results are indistinguishable from
their infinite-dimensional limit (SM Sec.~8). Second, a hereditary cross-talk much stronger
than the self-talk; the sign of $q_\mathrm{self}$ is dictated by that of $\rho_\mathrm{md}$, which may change from system to system \cite{hejblum1988cell}. Third, near-zero reciprocity of the cross-talk, which therefore
is neither reciprocal, nor anti-reciprocal, but simply {\it non}-reciprocal. 
This last result is consistent with the largely directed nature of biological regulatory networks \cite{milo2002network, huang2005cell, alon2019introduction}, where the influence of factor $i$ on factor $j$ is typically not matched by the influence of $j$ on $i$. A consistent biological scenario (and an equally good fit) emerges by fitting the Self-Cross model to the TET21N neuroblastoma dataset of \cite{kuchen2020hidden}: $q_\mathrm{self} = 0.091\pm0.048$, $q_\mathrm{cross}=0.727 \pm 0.032$, $ r=-0.058 \pm0.042$ (SM Sec.~9); weak self-talk, strong and non-reciprocal cross-talk.

\begin{figure}
\centering
\includegraphics[width=1.0 \columnwidth]{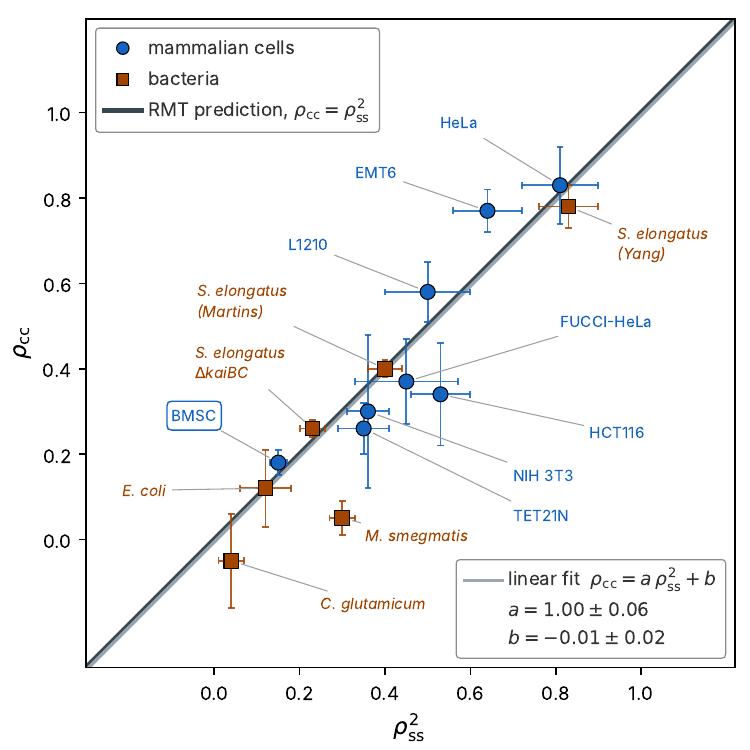}
\caption{{\bf Parameter-free prediction of RMT.}
Cousin--cousin correlation $\rho_\mathrm{cc}$ of the cell-cycle time against the square of the
sister--sister correlation, $\rho_\mathrm{ss}^2$, in fourteen different biological systems (see SM Sec.~11 for a full 
survey of the data from the literature).
The dark line is the RMT prediction, $\rho_\mathrm{cc} \approx \rho_\mathrm{ss}^2$, which follows from the theory with no
adjustable parameters; the grey line is a weighted least-squares fit on the
vertical residuals (including the outlier {\it M. smegmatis}). There is no significant difference between the fit to the data and the RMT prediction.}
\label{fig:prediction}
\end{figure}

{\bf A parameter-free prediction.}
The Self-Cross fit lies close to $q_\mathrm{self}=0$ and $r=0$; expanding the
correlations of the model around this point yields (SM Sec.~6.4.4) $\qs \approx \rho_\mathrm{md}\,
(1-\rho_\mathrm{ss})$, $\qc \approx \sqrt{\rho_\mathrm{ss}}$ and $r \approx
\left(\rho_\mathrm{GmGd} - \rho_\mathrm{md}^2\right)(1-\rho_\mathrm{ss})/
\rho_\mathrm{ss}$, which give simplified access to the model parameters through experimental correlations
that can be measured from just three generations.
Remarkably, the same expansion shows (SM Sec.~6.4.4) that up to second order
corrections in $q_\mathrm{self}/q_\mathrm{cross}$ and $r$, the model gives
$\rho_\mathrm{H}(D)\approx \rho_\mathrm{ss}^{D/2}$: the horizontal
correlation decays exponentially in $D$, at a rate set by the sisters alone,
a general parameter-free prediction of the theory. To test it on existing---and typically quite limited---datasets, we can restrict it to $D=2$ and
$D=4$, obtaining a very simple and easy-to-test prediction,
\beq
\rho_\mathrm{cc} \approx \rho_\mathrm{ss}^2 \ ,
\label{prediction}
\eeq
namely, cousins are just sisters squared.
The regime of validity of this prediction is biologically very broad: a numerical exploration shows that \eqref{prediction} holds within $10\%$ as long as $|q_\mathrm{self}/q_\mathrm{cross}| < 0.2$---namely $\rho_\mathrm{md}^2 \ll \rho_\mathrm{ss}$, which is the kin paradox itself---and $|r| < 0.2$---a small reciprocity, which is what one expects from largely directed regulatory networks \cite{milo2002network,alon2019introduction}. Prediction \eqref{prediction} sharply distinguishes RMT models from the alternatives: the naive model predicts $\rho_\mathrm{cc} = \rho_\mathrm{md}^4$, and the CSN $\rho_\mathrm{cc} = \rho_\mathrm{ss}\,\rho_\mathrm{md}^2$, both of which, as we have seen, are terribly wrong, while the low-dimensional models do not provide parameter-free predictions, as they require fitting their parameters case by case. We tested \eqref{prediction} across a wide array of published datasets, ranging from bacteria to primary, immortalized and cancer
mammalian cell lines (Fig.6 and Table S4 in SM Sec.~11): the prediction is satisfied within two standard errors in thirteen out
of fourteen systems (it fails only for \emph{M.~smegmatis} \cite{priestman2017mycobacteria}, for which,
however, the division times were not measured directly, but
reconstructed from a fit to the single-cell growth curves). A fit of $\rho_\mathrm{cc}$ against $\rho_\mathrm{ss}^2$
over the whole set gives slope $1.00\pm0.06$ and intercept $-0.01\pm0.02$, that is the
RMT line \eqref{prediction} itself. It is therefore fair to say that the experimental data strongly support the RMT prediction, which---we stress again---has {\it no} adjustable parameters.

{\bf Conclusions.}
By shifting the biological focus from the specific entries of the inheritance matrix 
to the biological properties of its ensemble, we have followed for cell-state memory the path opened by May for
ecological networks \cite{may1972will} and by Wigner for atomic nuclei
\cite{wigner1951statistical,wigner1993characteristic}: the {\it true} couplings
are not random, and yet---when the dimension of the problem is very large---%
the system behaves statistically as if they were, and a handful of general
traits are sufficient to make precise predictions. 
A somewhat similar philosophy has been adopted in \cite{kaplan2021observation}
for bacterial recovery from acute stress, although with some key differences:
there, the random matrix represents molecular couplings within one
cell, and only in a {\it disrupted} state, while in our case it represents hereditary
couplings between generations, in unperturbed cells.

Although we tested our theory on the cell-cycle time, its results do not
depend on the specific phenotype, but only on irreversibility and the high dimensionality of the
cell-state. We have made, however, some assumptions:
 a stationary and linear inheritance dynamics,
isotropic noise, a phenotype linear in the cell
state, and no circadian forcing. We cannot exclude that some of these
assumptions may be relaxed  in the future; but for now, this simple framework is enough to accurately fit the
BMSC dataset, which is the deepest and most precise set of kin
correlations measured in mammalian cells to date.

Our results have practical consequences for the inference of hereditary
dynamics from lineage data. Since the kin paradox is the fingerprint of
irreversibility, horizontal and vertical correlations carry different
information, and neither can be reconstructed from the other. This contrasts
with the model of Ref.~\cite{hormoz2015inferring}, where reversibility was assumed
and horizontal correlations alone---obtainable from a snapshot of the
population---were argued to determine the dynamics of the phenotype. We note,
however, that Ref.~\cite{hormoz2015inferring} considers the concentration of
pyoverdine in \emph{P.~aeruginosa} rather than the cell-cycle time, so that a
direct comparison is not straightforward.

Irreversibility has been detected before in several biological systems---the
cytoskeleton, hair bundles, flagella and other active cellular assemblies---%
either by testing the fluctuation--dissipation theorem
\cite{martin2001comparison}, or by tracking two distinct traits and measuring
the probability flux in their joint phase space
\cite{battle2016broken,gnesotto2020learning, gnesotto2018broken}.
The irreversibility we
find here, though, is of a different nature: it does not concern proliferation, nor the real-time dynamics within one
cell \cite{li2014landscape}, but the hereditary dynamics along the lineage, namely how the cell-state is transmitted
from one generation to the next. Moreover, it is revealed by a {\it single}
trait, because the bifurcating lineage automatically provides a replica of the system
that other methods must obtain from a second observable. In this sense the kin paradox---known for seventy
years---was a measurement of irreversibility waiting to be read as such.

The RMT approach paves the way to studying other ensembles of inheritance matrices, and
since RMT is a well-developed tool, several generalizations are immediately possible. 
A relatively easy thing to do would be to explore heterogeneities: for example, the small mean value of the self-talk that we find may be 
due either to most self-couplings being similarly small (the homogeneous case we consider), or to a few being large, 
with all the others zero (the heterogeneous case); this could be studied by drawing the diagonal elements of $\mathbb Q$
from some probability distribution, instead of using a constant $q_\mathrm{self}$.
A second relevant direction to probe is finite connectivity: the models
used here are fully connected---namely every factor of the mother may have an
impact on every factor of the daughter---whereas in real regulatory networks each
element interacts with a number of partners smaller than the full dimension of the state. 
In this case, connectivity would emerge as a natural new
parameter, and hierarchical structures \cite{shen2002network, yu2006genomic}, hubs
\cite{jeong2001lethality,barabasi2004network} and different distributions of incoming
and outgoing connections could be studied within the same framework. Finally, correlated sisters' noise can be easily accommodated within the RMT framework (SM Sec.~4.4): although it cannot generate the kin paradox on its own, it does describe a real effect, namely the fact that two sisters share part of their state at birth, and nothing prevents it from acting on top of a high-dimensional inheritance ensemble. Of course, the issue with all generalizations is
whether the experimental data are deep and precise enough to select them: it seems hard to perform a 
significantly better fit of the BMSC data than the one provided by the Self-Cross model; hence, some 
non-trivial experimental effort would be required to further refine the inheritance matrix ensemble.

We close with an intriguing observation. Across mammalian systems, 
the intensive entropy production rate predicted by the sister-grandmother gap, Eq. \eqref{epr2}, appears to grow with cell-cycle dysregulation:
it is smallest in primary BMSCs, with $0.9$ bits per
division, intermediate in the immortalized fibroblasts NIH3T3, with $2.1$, and
largest in the two cancer lines, with $2.2$ in the neuroblastoma TET21N and
$4.3$ in the colon carcinoma HCT116 (SM Sec.~11 and table therein). With a single datapoint for primary cells
and sizeable errors this remains a mere suggestion; much more data
will be needed to test it. And yet, were it confirmed, it would mean that
the degree of irreversibility in cell-state inheritance gives a quantitative measure---in bits per division---of
how far a cell has drifted from its normal cell-cycle control. It is, we believe,
a question  worth pursuing.

{\bf Acknowledgements.}
We thank  Enzo Branchini, Francesco Cavagna, Chiara Cammarota, Fabio Cecconi, Giulio Costantini, and Andrea Puglisi for discussions; we also thank Edo Kussell for a critical reading of the manuscript and for valuable suggestions. This work was supported by ERC Grant RG.BIO (Contract n. 785932), MIUR Grant INFO.BIO (Protocol n. R18JNYYMEY), and MIUR Grant PRIN2020 (Contract n. 2020PFCXPE-005).

\bibliographystyle{apsrev4-1}
\bibliography{bibliography_paradox}

\section*{Materials and Methods}

\begingroup
\footnotesize

{\bf Time-lapse microscopy.}
 Data were collected in 11 experiments (2023--2025). Primary human BMSCs were isolated from humerus and radius bone surgeries. Cells were plated at passages P0--P3 and grown under standard conditions  \cite{allegrezza2026lineage}. We only consider single-cell derived and isolated colonies; to this aim, cells were seeded at very low density (10--20$\,$cells/dish). Each experiment lasted between 10 and 14 days. Time-lapse was performed through a Nikon Inverted Eclipse Ti2-U phase contrast microscope, equipped with a Nikon DS-Qi2 14$\,$bit monochrome camera, with a resolution of 16.25$\,$megapixels, recording images at 20$\times$, every 15--20$\,$minutes;  the mean division time of BMSCs is $20.3$ hours, median division time $17.7$ hours \cite{allegrezza2026lineage}.

{\bf Cell tracking and lineage reconstruction.}
The tracking of individual cells was performed manually via custom software. Mitoses were identified by mitotic cell rounding. Some cells stop dividing and enter the $G_0$ phase \cite{allegrezza2026lineage}; we tag a cell as `inactive' when it has not divided within $84$ hours and we stop tracking it. We keep tracking all active cells until they reach the same maximum generation, $k_{\rm max}$; this procedure avoids incurring statistical biases due to incomplete observations when working at fixed time. In our previous studies \cite{allegrezza2026lineage,allegrezza2026inheritance}, we performed lineage reconstruction up to $k_{\rm max}=7$. In this work we extended full lineage reconstruction up to $k_{\rm max}=8$, so that we have the cell-cycle time up to generation $k=7$ (cells of the $8$-th generation are not tracked up to their division).

{\bf Early generations transient.}
Stationarity is reasonably well verified in the data (SM Sec.~1.4). The median division time of the first two generations, though, is slightly smaller than that of later generations, an effect likely due to plating.  Using the whole  pool of cells in our dataset, we estimated this time difference to be  $\Delta \tau \approx 3.5\,$h (see SM Sec.~1.4). This small shift would produce an artificial bias on the correlations, not due to the inheritance process. To get rid of it, we added $\Delta \tau$ to the division times of the first- and second-generation cells before computing the correlations. This correction lowers the $\chi^2$ of {\it all} models, but it does not change the model-comparison ranking of Fig.3, neither qualitatively, nor quantitatively.

{\bf Pearson correlations from the data.}
For each lineage $\alpha$, we compute the mean division time of all cells belonging to that lineage, $\bar\tau=(1/N)\sum_i\tau_i$, where $N$ is the number of cells in the lineage, and define the fluctuation $x_i=\tau_i-\bar\tau$. We estimate the cell-cycle variance as $\sigma^2=(1/N)\sum_i x_i^2$. We  then compute the linear correlation function for lineage $\alpha$ as,
\begin{equation}
  \rho_\alpha(u,d) = 
  \frac{ \sum_{i,j} x_i x_j \; \delta [D_{ij} - (u,d)]}{\sigma^2 \sum_{i,j} \; \delta [D_{ij} - (u,d)]}
  \ , 
  \label{eq:correalpha}
\end{equation}
where $D_{ij}$ represents the distance  between cells $i$ and $j$ on the tree, and $\delta [D_{ij} - (u,d)]$ selects cell pairs with $D_{ij}=(u,d)$ (SM Sec.~1.1).  
All quantities in the r.h.s. refer to colony $\alpha$.  In SM Sec.~1.2 we show that estimator \eqref{eq:correalpha} is unbiased in the asymptotic limit of infinite generations and we discuss the bias occurring for finite trees.  We compute the mean correlation of a certain kin pair as the average over all the available lineages, i.e.\ $\rho(u,d) = (1/N_c) \sum_\alpha \rho_\alpha(u,d)$, where $N_c = 32$ is the total number of lineages.  Error bars are computed, for each $\rho(u,d)$ pair, as the maximum between two independent uncertainties: the first one is the standard error of the average across different colonies; the second refers to intra-lineage fluctuations, and it is the error on the average across independent cell pairs inside the same lineage (see SM Sec.~1.3). To check the stability of the measured correlation, we performed a finite-size scaling (FSS) analysis computing $\rho(u,d)$ using 6, 7 and 8 generations.  All data points showed changes within the error bars when adding the last generation.  Correlation pairs $(7,d)$ and $(6,0)$ cannot be computed with less than 8 generations, so their stability cannot be assessed by FSS. These pairs are therefore excluded from the analysis. This gave us 26 correlation pairs in total (see SM Sec.~10 for the list).

{\bf The multi-dimensional linear model}. 
Model \eqref{GLIM} is a bifurcating multivariate autoregressive process of order 1, which is stationary when the Lyapunov condition $\mathbb{C} = \mathbb{Q} \mathbb{C} \mathbb{Q}^\intercal + \lambda^2 \mathbb{I}$ is obeyed \cite{hamilton1994time}, which requires the spectral radius $\mathcal{R}(\mathbb{Q})$---i.e.\ the largest absolute value of the eigenvalues of $\mathbb{Q}$---to be smaller than one (see SM Sec.~4.2). At steady state, the same-generation correlation matrix $\mathbb{C}=\langle {\mathbf y} {\mathbf y}^\intercal\rangle$,  as well as the correlation matrix between two cells at different generations, can be computed explicitly. In this last case, the two cells are correlated because they share a common ancestor. If the first cell  is $u$ generations down from the common ancestor, its state can be obtained from the state of the ancestor by iterating $u$ times Eq.~\eqref{GLIM}; the same holds for the other cell, at distance $d$ from the ancestor. Their correlation will therefore be $\langle {\mathbf y}_1 {\mathbf y}_2^\intercal\rangle= \mathbb{Q}^u \mathbb{C}  (\mathbb{Q}^\intercal)^d$ (SM Sec.~4.3). The corresponding correlation for the phenotype is $\langle x_1 x_2 \rangle ={\mathbf f}^\intercal  \langle {\mathbf y}_1 {\mathbf y}_2^\intercal \rangle {\mathbf f}  = {\mathbf f}^\intercal  \mathbb{Q}^u \mathbb{C}  (\mathbb{Q}^\intercal)^d{\mathbf f}$, immediately leading to Eq.~\eqref{sumo}. 

{\bf Irreversibility and entropy production rate.}
Markovian dynamics \eqref{GLIM} is reversible if for any pair $\mathbf y,\mathbf y'$ of consecutive cell states detailed balance holds \cite{gardiner1985handbook},
\beq
P(\mathbf y)\, W(\mathbf y \to \mathbf y')=P(\mathbf y')\, W(\mathbf y' \to \mathbf y) \ ,
\eeq
where $P(\mathbf y)$ is the stationary distribution, and $W(\mathbf y \to \mathbf y')$ is the conditional probability to have a daughter cell in state $\mathbf y'$ if the mother is in state $\mathbf y$. Both these quantities can be computed explicitly from Eq.~\eqref{GLIM} (see SM Sec.~4.5), giving the reversibility condition $\mathbb{Q} \mathbb{C} = \mathbb{C} \mathbb{Q}^\intercal$.  When this condition is violated, 
the degree of irreversibility can be quantified by the Kullback--Leibler divergence rate between the probability of a trajectory and that of its time reverse, 
known as the entropy production rate \cite{roldan2012entropy,peliti2021stochastic,seifert2012stochastic},
\beq
\sigma = \frac{1}{M}\left\langle \ln \left( \frac{P(\mathbf y)\, W(\mathbf y \to \mathbf y')}
{P(\mathbf y')\, W(\mathbf y' \to \mathbf y)} \right) \right\rangle \ ,
\eeq
where the average is performed with the distribution of the forward process, and we normalized by the total number of degrees of freedom; $\sigma$ is positive by construction.
 Using the expressions of $P$ and $W$ for model \eqref{GLIM}, we obtain (SM Sec.~4.5.1),
\beq
\sigma = \frac{1}{\lambda^2 M}\,\mathrm{Tr}\,
 \left [\mathbb Q \left(\mathbb C \mathbb Q^\intercal - \mathbb Q \mathbb C\right)  \right ] \ ,
\label{epr}
\eeq
which, in the limit $M\to\infty$, gives Eq.~\eqref{epr2} (SM Sec.~6.1.4).

{\bf The Self-Cross Model.} 
In the Self-Cross RMT model the inheritance matrix is written as, 
\beq
\mathbb Q = q_\mathrm{self}\, \mathbb I + q_\mathrm{cross}\, \mathbb K    \  ,
\label{brodazzo}
\eeq
and the explicit expressions of the self and cross-talk, given the inheritance matrix $\mathbb{Q}$, are,
\begin{equation}
q_\mathrm{self} = \frac{1}{M} \sum_i Q_{ii} \ ,
\qquad
q_\mathrm{cross}^2 = \frac{1}{M} \sum_{ij} \bigl( Q_{ij} - \delta_{ij}\, q_\mathrm{self} \bigr)^2 \ .
\end{equation}
The reciprocity of the cross-talk, $r=(1/M) \sum_{ij} K_{ij} K_{ji}$, can be made an explicit
parameter of the model by decomposing the cross-talk into its symmetric and
antisymmetric parts, 
\beq
\mathbb K(r) = \sqrt{(1+r)/2}\ \mathbb S + \sqrt{(1-r)/2}\ \mathbb A \ ,
\eeq 
where $\mathbb S$ and $\mathbb A$ are symmetric and antisymmetric Gaussian random
matrices with zero mean and variance $1/M$ (the square-root mixing guarantees
that $\mathbb K$ too has variance $1/M$); in this way the cross-talk $\mathbb K$ belongs to the
elliptic RMT ensemble \cite{sommers1988spectrum}, used to
generalize May's stability criterion to ecosystems with correlated interactions
\cite{allesina2012stability}. 
The Ginibre model is recovered for $q_\mathrm{self} = 0$ and $r = 0$, in which case $\mathbb K(r=0)=\mathbb N$, with $\sum_{ij} N_{ij}^2/M=1$, whereas $q_\mathrm{cross} = q$.
In the Self-Cross model, for $r\approx 0$, the spectral radius of the inheritance matrix is $|q_\mathrm{self}|+ q_\mathrm{cross} <1$, which in the Ginibre case simplifies to $q=q_\mathrm{cross} <1$ (for the general expression of the spectral radius see SM Sec.~6.2.1).

{\bf Model fitting and model comparison.}
We fitted all models using a weighted chi-squared minimization procedure, via bounded nonlinear least-squares algorithms (\texttt{scipy.optimize.least\_squares} and the Julia package \texttt{LsqFit.jl} \cite{LsqFIT}), under the appropriate constraints on the parameters ensuring stationarity. The Lyapunov equation has been solved using the routine
\texttt{scipy.linalg.solve\_discrete\_lyapunov}.
For the $2\times 2$-CSN and RMT models all initial conditions led to the same fit. On the other hand, the KCCM fit is highly dependent on the initial conditions; hence, optimization was initialized on $8\cdot10^5$ random extractions of the parameters and the solution with the lowest $\chi^2$ was retained as best fit. 
The uncertainties on the best-fit parameters have been estimated from the curvature of the $\chi^2$ at its minimum.
 To compare different models, we used the relative likelihood with respect to the best model, from the goodness
of fit only, $\exp[-(\chi^2-\chi^2_{\min})/2]$, and penalized for the number of
parameters $p$, $\exp[-(\mathrm{AICc}-\mathrm{AICc}_{\min})/2]$, with the small-sample
corrected Akaike criterion \cite{hurvich1989regression} $\mathrm{AICc}=\chi^2+2p+2p(p+1)/(n-p-1)$ and $n=26$.

\endgroup




\clearpage
\onecolumngrid

\setcounter{figure}{0}
\renewcommand{\thefigure}{S\arabic{figure}}

\setcounter{table}{0}
\renewcommand{\thetable}{S\arabic{table}}

\renewcommand{\theequation}{S\arabic{equation}}
\setcounter{equation}{0}

\setcounter{section}{0}
\renewcommand{\thesection}{\arabic{section}}
\renewcommand{\thesubsection}{\thesection.\arabic{subsection}}
\renewcommand{\thesubsubsection}{\thesubsection.\arabic{subsubsection}}
\makeatletter
\renewcommand{\p@subsection}{}
\renewcommand{\p@subsubsection}{}
\makeatother

\section*{Supplemental Material}

\makeatletter
\let\addcontentsline\SM@addcontentsline
\makeatother
\tableofcontents



\section{Computing Pearson correlations from experimental data}
\label{sec_experimental_correlations}

Our study of phenotype similarity across a lineage is based on linear correlations.  Finding a valid estimator for the correlation function of the phenotype is thus extremely important.  The theoretical definition of the linear, or Pearson, correlation coefficient is
\begin{equation}
  \rho_\text{th}(u,d) = \frac{ \langle \delta \tau_i \delta \tau_j\rangle_{u,d}}{\sigma_\text{th}^2}, 
\end{equation}
where $\delta \tau_i = \tau_i -\langle \tau\rangle$, and the average is over the ensemble of cells such that their closest common ancestor is $u$ generations (or links) above cell $i$ and $d$ above cell $j$ (we write $\rho_\text{th}$ and $\sigma_\text{th}$ to distinguish the theoretically defined quantities over the actual probability distribution from the estimates computed from the data).  Since exchanging the two descendants of any node of the lineage produces an equivalent tree, it follows that $\rho_\text{th}(u,d) = \rho_\text{th}(d,u)$ (in our plots we always choose $u\ge d$).  The denominator $\sigma_\text{th}^2$ is the variance of $\tau$, so that the correlation is normalized, $\rho_\text{th}(0,0) = 1$ and $-1 \le \rho_\text{th}(u,d) \le 1$.

\subsection{Estimator}

To estimate $\rho_\text{th}(u,d)$ we essentially average the product $\delta\tau_i \delta\tau_j$ over all pairs of nodes of a lineage lying at the appropriate distance from each other.  To be explicit, let us define $D_{ij} = (a_i,b_j)$, with $a_i$ (or $b_i$) the topological distance (number of links) between $i$ (or $j$) and their closest common ancestor.  Then the estimator is
\begin{equation}
  \rho(u,d) = \frac{1}{\sigma^2 N(u,d)}  \sum_{i,j}\delta\tau_i \delta\tau_j \delta [D_{ij} - (u,d)], \qquad N(u,d) = {\sum_{i,j} \delta [D_{ij} - (u,d)] }
  \label{eq: correlation estimator},
\end{equation}
where $i,j$ run over all $N$ cells in the lineage, the $\delta$ function is to be understood as the product of two Kronecker deltas, $\delta_{a_i,u} \delta_{b_i,d}$, with $(a_i,b_i)=D_{ij}$, and
\begin{align}
        \sigma^2 &= \frac{1}{N}\sum_i \delta\tau_i^2 , \\
        \delta \tau_i &= \tau_i - \bar{\tau} ,\\
        \bar{\tau} &= \frac{1}{N} \sum_i \tau_i.   \label{eq:average}
\end{align}
The definitions of the estimators of the correlation, mean, and variance are valid under the assumption of a stationary process. 

All above quantities, $\bar \tau$, $\sigma$ and $\rho$,  vary from one lineage to the other, due to statistical fluctuations. Less trivially, also the number of cells $N$ can be different in different colonies; indeed during colony growth some cells become \emph{inactive} (i.e.\ stop dividing) \cite{allegrezza2026lineage}, meaning that even if we track all dividing cells up to the $8^\text{th}$ generation in all colonies, some of them might have more inactive cells and therefore smaller $N$ overall. A detailed analysis of the structure of inactive cells in the lineages can be found in \cite{allegrezza2026lineage,allegrezza2026inheritance}.

The final reported values for the Pearson correlations are averages over all colonies: if $\rho_\alpha(u,d)$ is the estimate~(\ref{eq: correlation estimator}) computed for colony $\alpha$, then the final estimate is
\begin{equation}
  \rho(u,d) = \frac{1}{N_c} \sum_\alpha \rho_\alpha(u,d),  
\end{equation}
where $N_c$ is the number of colonies.

\subsection{Estimator bias}

The estimator~(\ref{eq: correlation estimator}) is asymptotically unbiased (see below), i.e.\ it gives results closer to the true correlations the larger the number of generations in the tree.  For finite trees, though, it is affected by bias due to the use of the average~(\ref{eq:average}) as an estimate of the mean.  This implies that $\sum_i \delta \tau_i = 0$, and thus $\sum_{u,d} \sum_{ij}\delta \tau_i \delta \tau_j \delta[D_{ij}-(u,d)] =0$, which means that the estimator must necessarily be negative for some $u,d$, even if the actual correlations are strictly positive.

To minimize the effect of the bias on our determination of experimental correlation, we have performed a finite-size scaling (FSS) analysis of our trees, computing $\rho(u,d)$ using 6, 7 and 8 (i.e.\ all) generations.  All data points show change within the errorbars when adding generations.  Correlations with $u=7$ and the vertical correlation $\rho(6,0)$ cannot be computed with less than 8 generations (note that the last generation has recorded birth times but no division time), so their stability with respect to tree size cannot be assessed by finite-size scaling.  Moreover, the pairs at $u=7$ all share the root as common ancestor, and are therefore maximally exposed to the bias due to the use of the colony average.  These pairs are excluded from the analysis. The exclusion has in any case little practical consequence: being estimated from few pairs of cells, these correlations carry large error bars, typically two to three times larger than those of the other kin pairs, and are compatible with the model predictions within their uncertainties. Including them would leave the fits essentially unchanged.

\begin{figure}
  \centering
  \includegraphics[width=\textwidth]{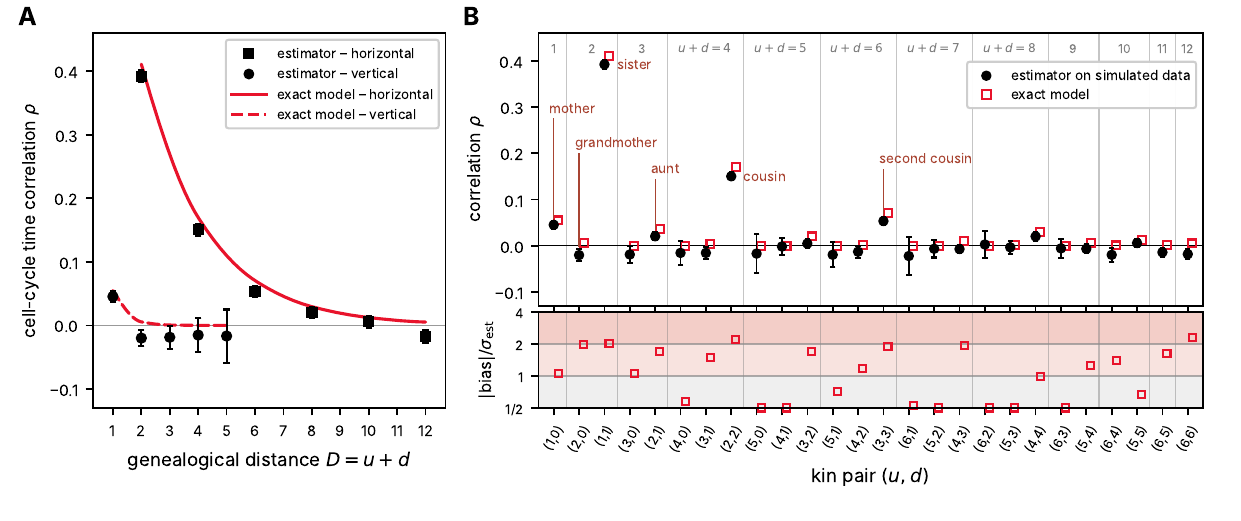}
  \caption{\textbf{Bias of the correlation estimator at 8 generations.}  Same format as Fig.~3, main text. Lines and open squares: exact correlations of the high-dimensional model at the best-fit parameters. Black points: mean $\pm$ error (computed as in  Sec.~\ref{sec:intra-colony-errors}) of our estimator applied to synthetic data generated with the same model (at the fitted parameters) on 100 full trees 8 generations deep.  The estimator underestimates the correlations by a nearly uniform amount, $-0.014$ on average.  Lower strip of (B): absolute bias in units of the experimental error of each pair; it is below $ 2.3\sigma$ for all pairs.} 
  \label{fig:bias-8gen}
\end{figure}

We show in Fig.~\ref{fig:bias-8gen} the bias introduced by the estimator using trees 8-generations deep in a situation where correlations are derived from the high-dimensional model that best describes the BMSC data (see main text),  at the best-fit parameters.  The exact result for the model is compared to the estimator applied to 100 trees generated numerically using the model's dynamical equations.  Errorbars were computed for the simulated data using the same procedure as in experimental data, and explained in Sec.\ref{sec:intra-colony-errors}.  The difference between the exact and estimated values is below $2\sigma$.

\subsubsection{Asymptotic estimator bias}
\label{sec:expr-estim-bias}

To see that $\rho(u,d)$ is asymptotically unbiased, we shall compute its ensemble average.  Let us call $\rho_\text{th}(D_{ij})=\langle (\tau_i - \mu) (\tau_j - \mu)\rangle /\sigma_\text{th}^2$ and $\mu = \langle \tau\rangle$ for convenience. Then we have that $\langle \tau_i \tau_j\rangle = \sigma_\text{th}^2 \rho_\text{th}(D_{ij}) + \mu^2$, and 
\begin{equation}
  \langle (\tau_i - \bar{\tau}) (\tau_j - \bar{\tau}) \rangle =
  \sigma_\text{th}^2 \rho_\text{th}(D_{ij}) - \frac{\sigma_\text{th}^2}{N} \sum_k \rho_\text{th}(D_{ik})
  - \frac{\sigma_\text{th}^2}{N} \sum_k \rho_\text{th}(D_{kj}) + \frac{\sigma_\text{th}^2}{N^2} \sum_{kl} \rho_\text{th}(D_{kl}).
\end{equation}
Using this result we find
\begin{equation}
  \begin{split}
    \langle \sigma^2\rho(u,d)\rangle &=
    \sigma_\text{th}^2\rho_\text{th}(u,d) -  \frac{\sigma_\text{th}^2}{N N(u,d)} \sum_{ijk} \delta[D_{ij}-(u,d)] \left[\rho_\text{th}(D_{ik}) +\rho_\text{th}(D_{jk})\right] + \frac{\sigma_\text{th}^2}{N^2}\sum_{kl}\rho_\text{th}(D_{kl}) \\ & =  \sigma_\text{th}^2\rho_\text{th}(u,d) - \sigma_\text{th}^2 R(u,d) - \sigma_\text{th}^2 R(d,u) + \sigma_\text{th}^2 R_0,
  \end{split}
\end{equation}
where we have defined
\begin{align}
  R_0 & = \frac{1}{N^2} \sum_{u,d} \rho_\text{th}(u,d) N(u,d), \\
  R(u,d) &= \frac{1}{N N(u,d)} \sum_{u',d'} \rho_\text{th}(u',d') \sum_i N_i(u,d) N_i(u',d'),
\end{align}
and where we have introduced the number of cells at distance $(u,d)$ from a given cell $i$, $N_i(u,d) = \sum_j \delta[D_{ij} -(u,d)]$.

Proceeding in the same way for the estimator of the variance $\sigma^2$ we get
\begin{equation}
  \langle\sigma^2\rangle =
  \sigma_\text{th}^2\rho_\text{th}(0,0) - \frac{\sigma_\text{th}^2}{N^2} \sum_{ij} \rho_\text{th}(D_{ij}) = 
  \sigma_\text{th}^2\rho_\text{th}(0,0) - \sigma_\text{th}^2 R_0.
\end{equation}

Making the approximation $\langle A/B\rangle \approx \langle A\rangle / \langle B\rangle$, valid when the fluctuations of the denominator around the mean are small\footnote{If $\delta B = B-\langle B\rangle$, then
$$
\left\langle \frac{A}{B}\right\rangle = \left\langle \frac{A}{\langle B \rangle} \left[ 1 + \frac{\delta B}{\langle B \rangle} \right]^{-1}\right\rangle = \frac{\langle A\rangle}{\langle B\rangle}  + O\left( \frac{\langle\delta B^2\rangle}{\langle B\rangle^2} \right).
$$
The approximation is justified in this case because $\sigma^2$ is self-averaging for short-range correlations and a regular enough distribution of the $\tau_i$ so that its fluctuations around the mean tend to zero for $N \to \infty$.} we get finally
\begin{equation}
  \langle \rho(u,d) \rangle \approx \frac{\rho_\text{th}(u,d) - R(u,d) -R(d,u) +R_0}{1 - R_0}.
  \label{eq:estimator-mean}
\end{equation}

If the $\tau_i$ are i.i.d., then $R(u,d) = R(d,u) =R_0 = 1/N$ and~\eqref{eq:estimator-mean} reduces to
\begin{equation}
  \langle\rho(u,d)\rangle \approx \frac{\rho_\text{th}(u,d) - 1/N}{1-1/N},
\end{equation}
i.e.\ $\rho(0,0)=1$ (by construction), and for $u,d>0$ there is a (negative) bias, that tends to zero for $N\to\infty$.

In the general case, we shall assume that $\rho_\text{th}(u,d)$ decays fast enough so that
\begin{equation}
  S = \frac{1}{N} \sum_{u,d} \lvert\rho_\text{th}(u,d)\rvert N(u,d)
\end{equation}
is finite for $N\to\infty$.  Then
\begin{align}
  \lvert R_0 \rvert &\le \frac{1}{N} S , \\
  \lvert R(u,d) \rvert & \le \frac{1}{N} \sum_{u',d'} \lvert\rho_\text{th}(u',d')\rvert \sum_i \frac{N_i(u,d)}{N(u,d)} N_i(u',d') \le \frac{1}{N} S,
\end{align}
where we used the fact that $\sum_i N_i(u,d) = N(u,d)$ by definition and that $N N_i(u,d)\le N(u,d)$ in the large $N$ limit.

Hence for $N\to\infty$ the bias tends to zero, i.e. $\langle\rho(u,d)\rangle \to \rho_\text{th}(u,d)$.  For finite $N$ and large $(u,d)$ we expect $N N_i(u,d)/N(u,d) \sim 1/N$, so that $\lvert R(u,d)\rvert \sim \lvert R_0\rvert$, which gives a negative bias.

\subsection{Error bars}
\label{sec:intra-colony-errors}

We assign an errorbar on each estimated correlation $\rho(u,d)$ by picking the largest of two independent uncertainties:  the dispersion across colonies and the error propagated from the colony-by-colony estimates.

The error on the estimate on a single colony is computed as follows: we compute the population variance of the estimator,
\begin{equation}
  \Sigma_\alpha^2(u,d) = \frac{1}{N_\alpha(u,d)} \sum_{i,j} \biggl[  \delta\tau_i \delta\tau_j  \delta\left[ D_{ij} -(u,d)\right ]/\sigma_\alpha^2  - \rho_\alpha(u,d) \biggr]^2,
\end{equation}
($\alpha$ labels a colony), and then the error as
\begin{equation}
  e_\alpha(u,d) = \frac{\Sigma_\alpha(u,d) } {\sqrt{N_{\alpha,\text{ind}}(u,d)} },
  \label{eq:error-intra}
\end{equation}
where $N_{\alpha,\text{ind}}(u,d)$ is the number of independent pairs entering the sum.  That is, we count a pair $(i,j)$ as contributing to $N_\text{ind}(u,d)$ only if neither $i$ nor $j$ have previously appeared in a pair in the same position.  E.g. for cousins ($u=2,d=2$), if pairs $(1,3)$, $(1,4)$, $(2,3)$, $(2,4)$ enter the sum, only 2 contribute to $N_\text{ind}(2,2)$.

To find an expression for $N_\text{ind}(u,d)$, let $\mathcal{A}$ be the set of active cells (those with descendants) and, for $c \in \mathcal{A}$ and
$k \geq 1$, let $n_c^L(k)$ ($n_c^R(k)$) be the number of active descendants of
$c$ located $k$ generations below it in its left (right) subtree, with
$n_c(k) = n_c^L(k) + n_c^R(k)$.  Since every common ancestor must be active, the number of pairs of active cells at distance $(u,d)$ is
\begin{equation}
    N(u,d) =
    \begin{cases}
        \displaystyle\sum_{c \in \mathcal{A}}
        \left[ n_c^L(u)\, n_c^R(d) + n_c^R(u)\, n_c^L(d) \right],
        & u, d \geq 1, \\
        \displaystyle\sum_{c \in \mathcal{A}} n_c(d), & u = 0, d \geq 1, \\
        \displaystyle\sum_{c \in \mathcal{A}} n_c(u), & u \geq 1, d = 0.
    \end{cases}
\end{equation}
The number of independent pairs is
\begin{equation}
  N_\text{ind}(u,d) =
    \begin{cases}
        \displaystyle\sum_{c \in \mathcal{A}}
        \left[ \min\!\big(n_c^L(u),\, n_c^R(d)\big)
             + \min\!\big(n_c^R(u),\, n_c^L(d)\big) \right],
        & u, d \geq 1, \\
        \displaystyle\sum_{c \in \mathcal{A}} \min\!\big(1, n_c(d)\big),
        & u = 0, d \geq 1, \\
        \displaystyle\sum_{c \in \mathcal{A}} \min\!\big(1, n_c(u)\big),
        & u \geq 1, d = 0,
    \end{cases}
\end{equation}
where all quantities are computed within a single colony and we omitted the subscript $\alpha$ for brevity.

The error on a single colony, $e_\alpha(u,d)$, computed with~\eqref{eq:error-intra} is then propagated to the average,
\begin{equation}
  e_\text{intra}(u,d) = \sqrt{ \frac{1}{N_c} \sum_\alpha e^2_\alpha(u,d) }.
\end{equation}

We also compute the standard error of the average over all colonies (which does not take into account the uncertainty of each colony),
\begin{equation}
  e_\text{inter}(u,d) = \frac{1}{N_c}
  \sqrt{ \sum_\alpha \left[ \rho_\alpha(u,d) - \rho(u,d) \right]^2 } .
\end{equation}

The final error is
\begin{equation}
  e(u,d) = \max [ e_\text{inter}(u,d), e_\text{intra}(u,d) ].
\end{equation}
In other words,  if the dispersion among the $\rho_\alpha$ is smaller than individual errorbars, we take $e(u,d)$ of the order of the latter, otherwise, $e(u,d)$ is the standard error of the mean of the individual colony estimates.

\subsection{Dealing with the division time bias of the first two generations}
\label{sec:detrending}

\begin{figure}
  \centering
  \includegraphics[width=\textwidth]{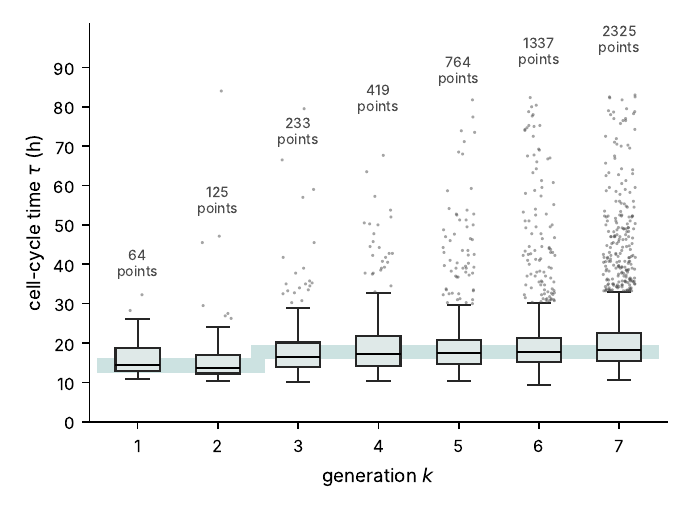}
  \caption{Box-and-whisker plot of division time vs.\ generation for all colonies.  The median of the times of the first 2 generations is $3.5\,$h less than the median of the rest.}
  \label{fig:detrending}
\end{figure}

As mentioned, both our theory and estimation procedure assume a stationary process.  Examination of actual division times vs.\ generation (Fig.~\ref{fig:detrending}) shows that their median is essentially constant for generations 3 to 7, while it is somewhat lower for the first two generations.  While we cannot pinpoint a specific mechanism for this effect, it is not unreasonable to expect some sort of non-uniformity due to the seeding procedure.

To avoid the effect of this bias on the computed correlation functions, a possibility is to ignore the first two generations, but this means refraining from computing $\rho(d,u)$ with $d-u\ge5$.  Instead, we have applied a shift to the times of the first two generations in the following way: we computed the median of the division times of generations 1 and 2, $\tau_l= 14.25\,$h, and the median of generations 3 to 7, $\tau_h=17.75\,$h using the pool of all cells from all colonies.  The difference is $\Delta\tau = \tau_h-\tau_l = 3.5\,$h.  Then, before computing the correlation function, we added $\Delta \tau$ to the division times of the first- and second- generation cells.  (If one chose to use the average instead of the median, the values would be $\overline{\tau_l} = 16.2\,$h and $\overline{\tau_h} = 20.5\,$h, i.e. a slightly larger difference).

The shift affects only $3.6\%$ of cells, and the effect on the correlation is only relevant for the case $u-d=5$.  For $u-d<5$, $\rho(u,d)$ is dominated by the contributions of later generations, and the shift changes the correlations within errorbars, compared to the correlation computed without the shift.  For $u-d=5$ all terms of the estimator involve cells from the first two generations and there is some noticeable change.  The difference in $\rho(5,0)$ and $\rho(6,1)$ is slightly larger than $\sigma$, and the effect is to lower the absolute value of the correlation.  Not applying the shift results in a larger $\chi^2$ for all models, but the conclusions on the relative validity of models are not affected.

\section{Scalar Inheritance Models}\label{sec_scalar_models}

\subsection{Simple Inheritance Model (SIM)}

SIM is the most basic inheritance model one could think of when trying to reproduce a bifurcating stochastic process such as cellular division. It is only natural, then, for this model to function as the stepping stone of a modelling process, a sort of gateway one has to go through in order to attempt any path which is more complicated.\\
As was discussed in the main text of this article the setup is quite simple: let $\tau$ be the phenotype we are interested in and let us call $x$ the fluctuation of the phenotype with respect to its mean $x = \tau - \langle \tau \rangle$. Now if $m$ is the mother cell, and $d_1$ and $d_2$ are the two daughter cells, we can write

\begin{equation}\label{eq: SIM0 rules}
    \begin{cases}
    x_{d_1} = qx_{m} + \xi_{d_1}\\
    x_{d_2} = qx_{m} + \xi_{d_2},
    \end{cases}
\end{equation}
where $0 < q < 1$ is a real number that indicates how accurately the trait $x$ is passed on  to the daughter cells ($q=1$ maximum accuracy, $q=0$ no accuracy whatsoever) and where $\xi$ is a Gaussian white noise with zero mean and  $\langle \xi_{i}\xi_{j} \rangle = \lambda^2 \delta_{i j}$, i.e. we are assuming for the time being that the noise is independent for every single cell.\\
In a stationary hereditary stochastic process the variance of the phenotype must not be generation-dependent, so we must have $\sigma_x^2 = \langle x_{m}^2\rangle = \langle x_{d_1}^2\rangle$. By imposing this constraint together with (\ref{eq: SIM0 rules}) we get the following relation between the noise variance $\lambda^2$ and the accuracy parameter $q$:

\begin{equation}
    \sigma_x^2 = \langle x_{d_1}^2\rangle = q^2\langle x_{m}^2\rangle + \langle \xi_{d_1}^2\rangle = q^2\sigma_x^2 + \lambda^2.
\end{equation}

Here we used the fact that $\langle x_{m} \xi_{d_1} \rangle = 0$ and this in turn leads to:
\begin{equation}\label{eq: stationarity SIM0}
    \sigma_x^2 = \frac{\lambda^2}{1-q^2}
\end{equation}

This relation shows that, once the stationary variance $\sigma_x^2$ is fixed  (e.g.\ by measurements), the model effectively has a single free parameter $q$. In other words, at each generation a fraction $q^2$ of the phenotypic variance is inherited from the mother, while the 
remaining fraction $1-q^2$ is renewed by the noise. A more faithful inheritance  ($q \to 1$) therefore requires a weaker noise ($\lambda^2 \to 0$), whereas in the absence of inheritance ($q = 0$) the noise alone accounts for the whole variance ($\lambda^2 = \sigma_x^2$). Conversely, for fixed $\lambda$, the stationary  variance diverges as $q \to 1$, which is why the condition $q<1$ is required.\\
Now let us compute the correlation between two generic cells (1 and 2) with fluctuations $x_1$ and $x_2$ respectively. The two cells are at a distance $D_{1,2}=(u,d)$ on the lineage tree, which means that we are able to reach the first common ancestor between the two cells (which we call $\alpha(1,2)$) by simply following the lineage tree upstream for a number of generations equal to $u$ for $x_1$ and equal to $d$ for $x_2$. Using (\ref{eq: SIM0 rules}) iteratively we get

\begin{equation}
    \begin{cases}
    x_1 = q^u x_{\alpha(1,2)} + \sum_{i=0}^{u-1} q^{i} \xi_{a_i(1)}\\[0.5em]
    x_2 = q^d x_{\alpha(1,2)} + \sum_{i=0}^{d-1} q^{i} \xi_{a_i(2)},
    \end{cases}
\end{equation}
where we defined $\xi_{a_i(1)}$ as the noise associated with the $i$-th ancestor $a_i$ of cell 1, and the same goes for cell 2. With this notation it is easy to see that $\xi_{a_0(1)} = \xi_1$ and $\xi_{a_u(1)} = \xi_{\alpha(1,2)}$. Now we can simply compute the correlation between the two phenotypes
\begin{equation}
    \langle x_1 x_2\rangle = \left\langle \left(q^u x_{\alpha(1,2)} + \sum_{i=0}^{u-1} q^{i} \xi_{a_i(1)}\right) \left(q^d x_{\alpha(1,2)} + \sum_{i=0}^{d-1} q^{i} \xi_{a_i(2)}\right)\right\rangle = q^{u+d}\langle x_{\alpha(1,2)}^2 \rangle,
\end{equation}
where we used the independence of the noise to set all other terms to zero. Because of stationarity we have $\langle x_{\alpha(1,2)}^2 \rangle = \sigma^2$, and therefore the Pearson correlation will be:

\begin{equation}\label{eq: SIM0 correlation function}
    \rho(u,d) = \frac{\langle x_1 x_2\rangle}{\sigma^2} = q^{u+d}
\end{equation}

This means that the correlation  between the phenotype of two generic cells on the lineage tree will only depend on their genealogical distance (i.e. the number of links separating them) which is $D$=$u$+$d$. These are the classic correlations found in the literature, as predicted by the model (mother-daughter, grandmother-granddaughter, sister-sister, cousin-cousin),
\beq
\rho_\mathrm{md}= q \quad , \quad \rho_\mathrm{GmGd}=q^2=\rho_\mathrm{md}^2 \quad , \quad  \rho_\mathrm{ss}=q^2=\rho_\mathrm{md}^2 \quad , \quad \rho_\mathrm{cc} = q^4 = \rho_\mathrm{md}^4
\eeq
More in general, \eqref{eq: SIM0 correlation function} implies that,
\beq
\rho_\mathrm{H}(D) = \rho_\mathrm{V}(D) = q^D = \rho_\mathrm{md}^D \ ,
\eeq
Hence, according to SIM horizontal and vertical correlations are the same (at the same distance $D$), meaning that this very simple model cannot correctly reproduce the results found in the experimental data.

\subsection{Correlated Sister Noise Model (CSN)}\label{sec_BAM}
CSN constitutes the first attempt to address the kin paradox and to go beyond SIM. 
The model does this in the most natural way possible, assuming that the noises from two sister cells are no longer independent, but rather correlated through an additional parameter $\varphi$, so to have $\langle\xi_{d_1} \xi_{d_2}\rangle = \lambda^2 \varphi \neq 0$. 
If we impose  stationarity in this new model we end up with an equation identical to (\ref{eq: stationarity SIM0}), but the same cannot be said for the correlation  $\rho(u,d)$ between two generic cells (1 and 2) in the lineage tree with distance $D_{1,2}=(u,d)$. Here we need to address two separate cases:
\begin{enumerate}
    \item $D_{1,2} = (u,d)$ with either $u=0$ or $d=0$ or both. This case is equivalent to saying that 1 must be an ancestor of 2, or viceversa. In this case we are going up/down the lineage tree in a straight line so the model behaves exactly like SIM, as no sister-sister correlation emerges.
    \item $D_{1,2} = (u,d)$ with $u \neq 0$ and $d \neq 0$. In this case we can write
\begin{equation}
    \begin{cases}
    x_1 = q^{u-1} x_{a_{u-1}(1)} + \sum_{i=0}^{u-2} q^{i} \xi_{a_i(1)}\\[0.5em]
    x_2 = q^{d-1} x_{a_{d-1}(2)} + \sum_{i=0}^{d-2} q^{i} \xi_{a_i(2)},
    \end{cases}
\end{equation}
where once again we used (\ref{eq: SIM0 rules}) iteratively, but this time we stopped right before reaching the common ancestor $\alpha(1,2)$. Naturally this means that $a_{u-1}(1)$ and $a_{d-1}(2)$ are sister cells as they both are daughters of $\alpha(1,2)$. This means the correlation between the two phenotypes will simply be
\begin{equation}
    \langle x_1 x_2\rangle = \langle \left(q^{u-1} x_{a_{u-1}(1)} + \sum_{i=0}^{u-2} q^{i} \xi_{a_i(1)}\right) \left(q^{d-1} x_{a_{d-1}(2)} + \sum_{i=0}^{d-2} q^{i} \xi_{a_i(2)}\right)\rangle = \frac{q^{u+d}}{q^2}\langle x_{a_{u-1}(1)} x_{a_{d-1}(2)}\rangle.
\end{equation}
Here we set the other terms to zero using the independence of the noise for all cells who are not sisters. The correlation function will be
\begin{equation}
    \rho(u,d) = \frac{q^{u+d}}{q^2}\frac{\langle x_{a_{u-1}(1)} x_{a_{d-1}(2)}\rangle}{\sigma^2} = \frac{q^{u+d}}{q^2} \rho_\mathrm{ss}.
\end{equation}
where the sister-sister correlation $\rho_\mathrm{ss}$ is given by:
\begin{equation}
    \rho_\mathrm{ss} = \frac{\langle x_{d1} x_{d2}\rangle}{\sigma^2} = \frac{\langle (qx_{m} + \xi_{d1}) (qx_{m} + \xi_{d2})\rangle}{\sigma^2} = \frac{q^2\langle x_{m}^2 \rangle  + \langle\xi_{d1}\xi_{d2}\rangle}{\sigma^2} = q^2 + \frac{\lambda^2\varphi}{\sigma^2}.
\end{equation}
The additional parameter $\varphi$ allows us to control the exact value of the sister-sister correlation, which is the same as saying that we are adding $\rho_\mathrm{ss}$ as a parameter of the model since it's easy to see that
\begin{equation}
    \varphi = \frac{\rho_\mathrm{ss} - q^2}{1-q^2} = \frac{\rho_\mathrm{ss} - \rho_\mathrm{md}^2}{1-\rho_\mathrm{md}^2}
\end{equation}
where we used (\ref{eq: stationarity SIM0}) and the fact that the mother-daughter correlation  is $\rho_\mathrm{md}=q$. 
\end{enumerate}
If we use $\rho_\mathrm{md}$ and $\rho_\mathrm{ss}$ as parameters of the model the general correlation  can be written as,
\begin{equation}    \rho(u,d) =
    \begin{cases}
    \rho_\mathrm{md}^{u+d} \quad & \text{either}\  u=0 \ \text{or} \ d=0 \ \text{or both} \\ \\
     \left(\frac{\rho_\mathrm{ss}}{\rho_\mathrm{md}^2}\right) \rho_\mathrm{md}^{u+d} \quad & \text{otherwise}
     \end{cases}
     \label{eq: SIM1 vs SIM0 equivalence}
\end{equation}
Of course, for $\rho_\mathrm{ss} = \rho_\mathrm{md}^2$, CSN is identical to SIM. From the general relation we obtain, 
\beq
\rho_\mathrm{GmGd}=\rho_\mathrm{md}^2 \quad , \quad \rho_\mathrm{cc} = \rho_\mathrm{ss}\, \rho_\mathrm{md}^2
\eeq
This model finally breaks the vertical-horizontal symmetry,  
\begin{equation}
    \rho_\mathrm{H}(D) = \rho_\mathrm{ss}\,  \rho_\mathrm{md}^{D-2}  = \left(\frac{\rho_\mathrm{ss}}{\rho_\mathrm{md}^{2}}\right) \rho_\mathrm{md}^{D}
    \quad , \quad  \rho_\mathrm{V}(D) = \rho_\mathrm{md}^{D} \ .
\end{equation}
We also see, however, that the difference between horizontal and vertical correlation functions caused by the correlated sisters' noise is merely a prefactor, while the decay rate of the two functions remains exactly the same, namely $\rho_\mathrm{md}^{D}$; this is the fundamental flaw of CSN and the reason why it cannot reproduce the experimental data.

\subsubsection{Fitting the CSN model}\label{sec: BAM_fit}

\begin{figure}[htbp]
    \centering
    \includegraphics[width=1.\textwidth]{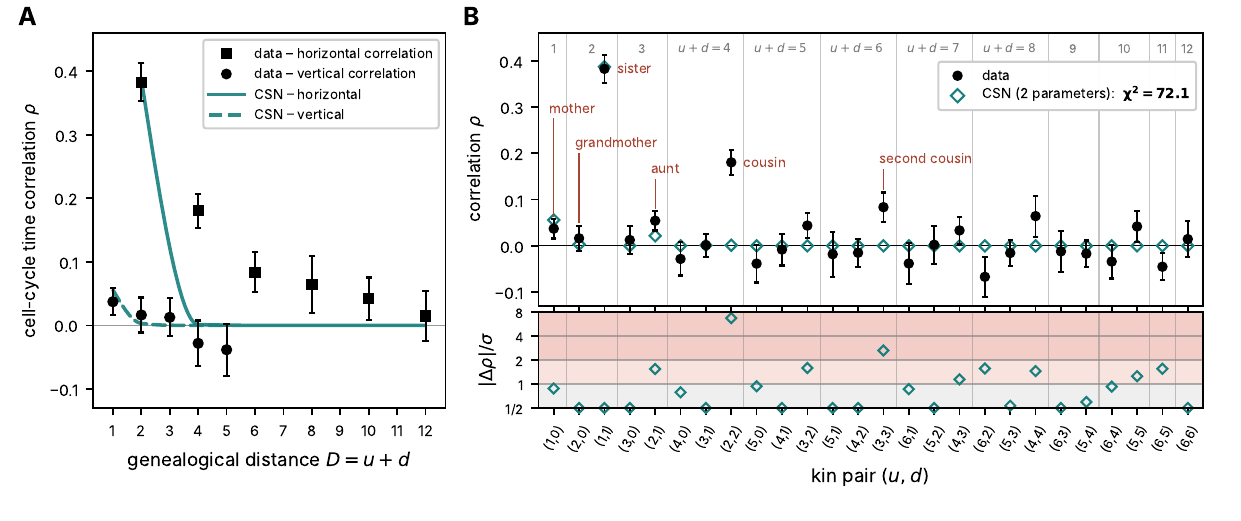}
    \caption{\textbf{Correlated Sister Noise model (CSN).}
        Fit CSN of the BMSC data. The fit gives $q=0.056$ and a sister correlation
        $\rho_\mathrm{ss}=0.387$ ($\chi^2=72.1$). To keep the vertical correlations small, the
        memory $q$ must be small; the sister correlation is then carried almost entirely by the
        correlated noise, which is not transmitted to the next generations, so that the horizontal
        correlations beyond sisters decay as $q^2$ per generation and are essentially zero: the
        cousin correlation is missed by $6.7\sigma$.
        \textbf{(A)} Horizontal and vertical correlations versus genealogical distance $D$.
        \textbf{(B)} All 26 kin pairs, with residuals in units of $\sigma$.}
    \label{fig: BAM fit}
\end{figure}

The CSN parameters $q$ and $\rho_\mathrm{ss}$ are estimated by fitting the model correlation $\rho_{\mathrm{CSN}}(u,d | q,\rho_\mathrm{ss})$ to the experimental correlations $\rho(u,d)$, weighted by their uncertainties $\sigma(u,d)$. 
Since the correlation is symmetric under $u \leftrightarrow d$, only the entries with $u \geq d$ are used, so that each independent pair is counted once; entries with undefined values or vanishing uncertainty are discarded. 
Denoting by $\mathcal{V}$ the resulting set of points, we minimise
\begin{equation}\label{eq: BAM chi2}
    \chi^2(q,\rho_\mathrm{ss}) = \sum_{(u,d)\in\mathcal{V}}
    \left[\frac{\rho(u,d) - \rho_{\mathrm{CSN}}(u,d;\,q,\rho_\mathrm{ss})}
    {\sigma(u,d)}\right]^2
\end{equation}
under the constraints $0 < q < 1$ and $0 \leq \rho_\mathrm{ss} \leq 1$, using a bounded nonlinear least-squares algorithm (\texttt{scipy.optimize.least\_squares}). To reduce the risk of ending in a 
local minimum, the optimisation is started from a grid of initial conditions, $q_0 \in \{0.1, 0.3, 0.5, 0.7, 0.9\}$ and $\rho_{ss,0} \in \{0, 0.5, 1\}$, and the solution with the lowest $\chi^2$ is retained as the best fit.
In this case the algorithm reaches the same exact point of minimum for each of the initial conditions in the grid.
The optimized parameters are:

\[
\renewcommand{\arraystretch}{1.5}
\begin{array}{cc}
q = 0.056 & \quad \quad \quad \rho_\mathrm{ss}= 0.387\\
\end{array}
\]
yielding a cost function value of $\chi^2 = 72.14$ (see Figure \ref{fig: BAM fit}).

\section{The kicked cell cycle model}
\label{sec_balaban}

In an attempt to solve the kin paradox, ref.~\cite{sandler2015lineage} proposed a non-linear model for the evolution of the division times, called the kicked cell cycle model.  In this model the cycle length of two daughter cells, $\tau_{d_1}$, $\tau_{d_2}$ is related to the cycle length of the mother $\tau_m$ by the following dynamical equations:
\begin{subequations}
  \begin{align}
    \tau_{d_1} &= (1-\alpha)\tau_0 + \alpha\tau_m + k \sin \left(\frac{2\pi}{T_\text{osc}}t_{d_1}\right) + \epsilon_{d_1},\\
    \tau_{d_2} &= (1-\alpha)\tau_0 + \alpha\tau_m + k \sin \left(\frac{2\pi}{T_\text{osc}}t_{d_2}\right) + \epsilon_{d_2}.
  \end{align}
  \label{eq: Balaban dynamical equations}
\end{subequations}
According to~(\ref{eq: Balaban dynamical equations}) the division time is determined by 4 (additive) contributions:
\begin{itemize}
\item A term directly inherited from the mother cell, $\alpha \tau_m$, where $-1\leq \alpha \leq 1$ is the inheritance strength.
\item A pull towards the mean cell cycle duration $\tau_0$, with strength $1-\alpha$.
\item An oscillating term with period $T_\text{osc}$ and amplitude $k$, which depends on the absolute time of birth, $t_{d_1} = t_{d_2} = t_m + \tau_m$. 
\item A deterministic but chaotic term that introduces a difference between sisters.  This is the only term that is different for every cell in the lineage, and is given by
\begin{subequations}
    \begin{align}
      \epsilon_{d_1} &= \beta(X_{d_1} - Y_{d_1}), \\
      \epsilon_{d_2} &= \beta(X_{d_2} - Y_{d_2}),
    \end{align}
\end{subequations}
where $\beta$ is the strength of the effect of the $X,Y$ factors on cell cycle duration and $X$ and $Y$ evolve according to the chaotic map
\begin{subequations}
  \begin{align}
    \begin{pmatrix}
      X_{d_1}\\
      Y_{d_1}
    \end{pmatrix} & = 
                    \begin{pmatrix}
                      2 & 1\\
                      1 & 1
                    \end{pmatrix}
                    \begin{pmatrix}
                      X_m + \delta\\
                      Y_m + \delta
                    \end{pmatrix} \mod 1,\\
    \begin{pmatrix}
      X_{d_2}\\
      Y_{d_2}
    \end{pmatrix} & = 
                    \begin{pmatrix}
                      2 & 1\\
                      1 & 1
                    \end{pmatrix}
                    \begin{pmatrix}
                      X_m - \delta\\
                      Y_m - \delta
                    \end{pmatrix} \mod 1,
  \end{align}
\end{subequations}
with $\delta$ expressing the strength of the asymmetry between sisters.
\end{itemize}

Setting $\beta=0$ and $k=0$, the model reduces to a deterministic SIM model, while $\beta=0$ and $\alpha = 0$ render it a pure oscillatory model around the mean value $\tau_0$.  With the right parameters, this model can solve the kin paradox (i.e.\ one can easily obtain $\rho_v(D) \leq \rho_h(D)$ for small values of $D$): all one needs is a small $\delta$ and an oscillator phases $\phi_m = 2\pi t_m / T_\text{osc}$, $\phi_d=2\pi t_d/T_\text{osc}$ for mother and daughter such that
\begin{equation}
    \phi_d \not\simeq  \phi_m \mod 2\pi.
\end{equation}
However, we need more than that from any model, i.e.\ we want it to explain the correlations $\rho(u,d)$ for all the experimental values of $u,d$ (26 independent data points in all).

\subsection{Fitting the kicked cell cycle model}

Fitting the model to the experimental data is hard because we do not have an explicit analytical expression for $\rho(u,d)$, so we must resort to generating it numerically for each set of parameter values.  Also, it turns out that the $\chi^2$ landscape is very rough, with many local minima, so that minimisation typically gets stuck in a local minimum, not far from the parameters used to start the minimisation.

To obtain the fit shown in the main text, we have proceeded as follows.  We use a standard Levenberg-Marquardt algorithm for least-squares fitting (from the Julia package \text{LsqFit.jl} \cite{LsqFIT}).  Each time the package calls the model function with a given set of parameters, we generate a simulated tree (of the same depth as the experimental ones) using the kicked model equations \eqref{eq: Balaban dynamical equations} (the root of the tree is obtained starting from some $\tau$ and doing 100 iterations of one of the dynamical equations).  Then, $\rho(u,d)$ is computed numerically from the tree, using the same routines employed to obtain the experimental correlations.

The least-square procedure typically finishes without changing the starting parameters very much, due to the large number of local minima of $\chi^2$.  To overcome this problem, we repeat the fit $8\cdot10^5$ times, picking the starting value of each parameter randomly from a uniform distribution in a reasonable range.  The result of each minimisation is stored and finally the $\chi^2$ are inspected to choose the lowest.

\begin{figure}
  \centering
  \includegraphics[width=\textwidth]{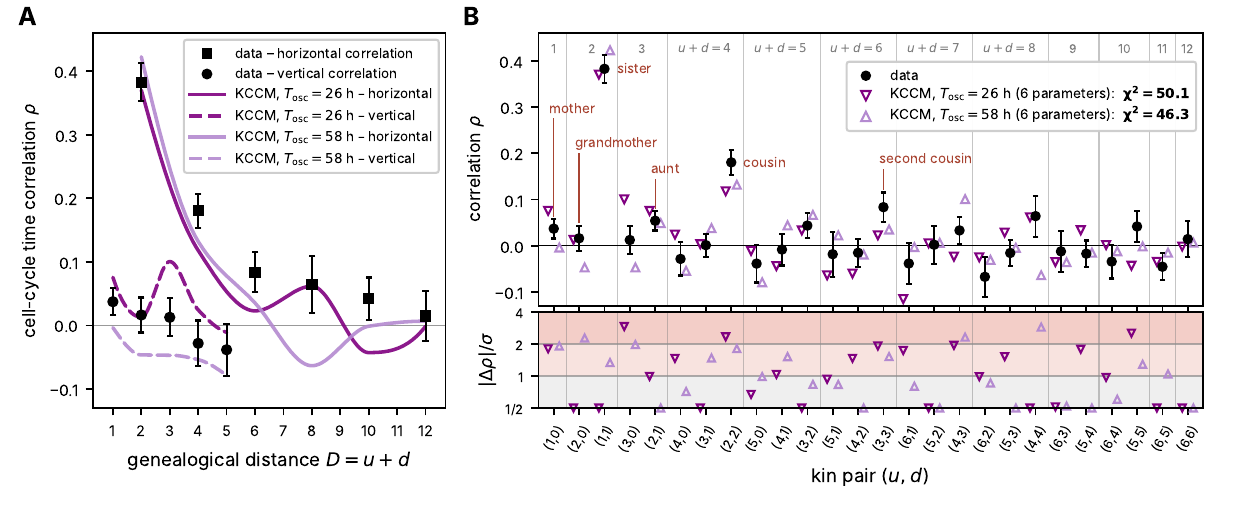}
  \caption{\textbf{Kicked cell-cycle model (KCCM): constrained versus free oscillator period.}  Both fits have 6 parameters. Dark purple: fit with the oscillator period constrained to the circadian range, $22\,\mathrm{h} \le T_\mathrm{osc} \le 26\,\mathrm{h}$; the best fit lies at the upper bound, $T_\mathrm{osc}=26\,$h, with $\chi^2=50.1$. The parameter $\tau_0$ (the mean cycle time) obtained from the fit is $\tau_0=21.75\,$h, consistent with the observed mean cycle time of active cells, $20.3\,$h.  Light purple: fit with $T_\mathrm{osc}$ in a wider range, $[2,240$, which converges to a non-circadian period, $T_\mathrm{osc}=58.28\,$h, with $\chi^2=46.3$ and $\tau_0=6.5\,$h, shorter than any observed cycle.  \textbf{(A)} Horizontal and vertical correlations versus genealogical distance $D$.  \textbf{(B)} All 26 kin pairs, residuals in units of $\sigma$.}
  \label{fig:kicked-best-fits}  
\end{figure}

The starting range for the parameter $T_\text{osc}$ deserves some comment.  This parameter represents the circadian oscillation, so it's value is expected to be around $24\,$h.  When exploring starting values in the range $[22,26]$ (and constraining the fit within the same bounds), the best fit we obtained yields $T_\text{osc}$ at the upper edge of the range, i.e.\ $26\,$h, and $\tau_0=21.75\,$h, i.e.\ a reasonable circadian period and a mean cycle time close to the actual measured value of $20.3\,$h (Fig.~\ref{fig:kicked-best-fits}).  However, the fact that the best fit is right at the boundary of the range makes one wonder whether a lower $\chi^2$ might be found outside the range.  Indeed, widening the interval to $[2,240]$ one can obtain a slightly better fit (Fig.~\ref{fig:kicked-best-fits}), but with an unphysical $T_\text{osc} = 58.28\,$h and $\tau_0=6.52\,$h, far from the actual mean cycle time, and shorter than any observed cycle (the shortest is $9.33\,$h).  Releasing the period thus lowers $\chi^2$ by only $4$ units, at the price of an unphysical circadian period and too short mean cycle.  The fit with the wider range also predicts a negative horizontal correlation at $D=8$.

\begin{figure}
  \centering
  \includegraphics[width=\textwidth]{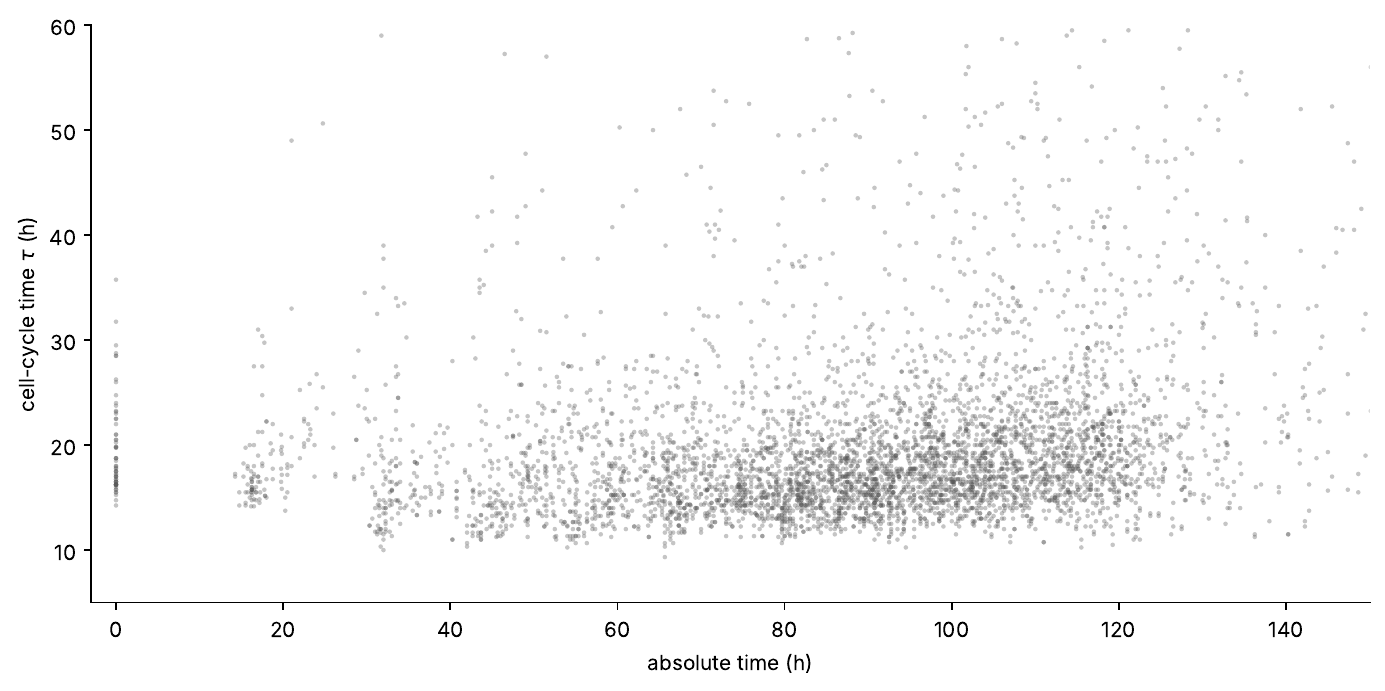}
  \caption{\textbf{Cell-cycle time versus absolute time.} Cell-cycle time $\tau$ of all active cells ($N=5267$, from 32 colonies (unbiased using the procedure of Sec.~\ref{sec:detrending}) as a function of their absolute time of birth, measured in each colony from the first division of the root cell.  No periodic modulation of $\tau$ is visible on the time scale of a day. For readability the vertical axis is truncated at $60\,$h ($71$ cells with longer cycles are not shown).}
  \label{fig:periodogram}
\end{figure}

Finally, in Fig.~\ref{fig:periodogram} we show the cell-cycle time for our experimental data as a function of their birth time (measured from the first observed division of each colony).  A central assumption of the kicked cell-cycle model is that the cycle time is modulated with a circadian oscillation; however no modulation is clearly visible in our data.

\section{The General Linear Inheritance Model - GLIM}
\label{sec_GLIM}
The $General$ $Linear$ $Inheritance$ $Model$ - GLIM- is a multidimensional generalization of the linear model discussed in Sec.~\ref{sec_scalar_models} and originally introduced in \cite{kuchen2020hidden,hughes2022patterns}. Given its central role in our work, we devote this section to properly define the model and discuss its general mathematical properties. 

\subsection{Setup of the model}\label{sec:glim-model}
Given a cell, let us introduce the state vector $\textbf{y} = \{y_1,...,y_M\}$, representing the relevant  factors determining the cell-cycle. For the time being we do not assume anything about the size $M$ of this vector, keeping the framework completely general as a result.  Broadly speaking, we can say that $\textbf{y}$ provides a description of  the cell state, which is more fine-grained the larger its dimension.

Vector \textbf{y} evolves along the lineage tree following a linear hereditary dynamics (similar to the SIM and CSN models) and the dynamic equations are:
\begin{equation}\label{eq: GLIM dynamic equations}
    \begin{cases}
        \textbf{y}_{d_1} =  \mathbb{Q} \textbf{y}_{m} + \boldsymbol{\xi}_{d_1}\\[0.5em]
        \textbf{y}_{d_2} =  \mathbb{Q} \textbf{y}_{m} + \boldsymbol{\xi}_{d_2}
    \end{cases}
\end{equation}
where $\mathbb{Q}$ is the {\it inheritance} matrix  and $\boldsymbol{\xi}$ is a white noise vector such that $\langle \boldsymbol{\xi}\rangle  =0$ and  $\langle \boldsymbol{\xi}_{d_1}\boldsymbol{\xi}^\intercal_{d_2}\rangle = \lambda^2 \delta_{d_1 d_2}\mathbb{I}$. For the time being, we do not consider noise correlations between sisters, but this case will be discussed in a later section. 
The inheritance matrix is responsible for making the single component $y_i$ of the daughter cell into a linear combination of the factors of the mother cell, to which a noise term is added as follows:
\begin{equation}
    (y_{d_1})_i =  \sum_{j=1}^M Q_{ij} (y_{m})_j + (\xi_{d_1})_i
\end{equation}

To keep things as simple as possible the phenotype $\tau$ of the cell is obtained as a linear combination of the factors $y_i$, plus a real positive number $\mu$:
\begin{equation}
    \tau = \mu + \mathbf{f}^\intercal  \textbf{y} = \mu + \sum_{i=1}^M f_i y_i
    \label{pheno}
\end{equation}
where vector $\textbf{f} = \{f_1,..., f_M\}$ is normalized to 1 and determines the linear connection between the cell state vector \textbf{y} and the phenotype $\tau$. 
 Using the notation of the previous sections we define the fluctuation of the phenotype as $x = \tau - \langle\tau \rangle$. So, to summarize, the inheritance matrix $\mathbb{Q}$, the noise strength $\lambda^2$ and the projector vector \textbf{f} are the parameters of the model.

\subsection{Stationarity}
Now we can try to impose stationarity for the hereditary process, which means that neither the mean $\langle\textbf{y}\rangle$ nor the correlation matrix $ \mathbb{C}=\langle\textbf{y}\textbf{y}^\intercal\rangle$ must vary as the process goes on. Let us start with the mean, imposing $\langle \textbf{y}_d\rangle= \langle \textbf{y}_m\rangle$ for any daughter-mother pair. Averaging over the noise in the dynamical equation (\ref{eq: GLIM dynamic equations}), we get
\begin{equation}
   \langle \textbf{y}\rangle=0 \quad \quad \rightarrow \quad \quad \langle \tau \rangle = \mu  \ ; \ \   \langle x\rangle=0 
\end{equation}
where we have used Eq.~\eqref{pheno} and, we remind, $x$ represents the phenotype fluctuation. We note that within this description  $\textbf{y}$ more properly represents the fluctuations of the epigenetic factors, and their mean effect on the cell-cycle has been incorporated in the parameter $\mu$.

Now we impose stationarity on the correlation matrix. We first compute the average of the correlation matrix of a daughter cell as a function of the one of the mother. From Eq.~\eqref{eq: GLIM dynamic equations} we get 
\begin{equation}
  \langle \textbf{y}_{d}\textbf{y}^\intercal_{d} \rangle =\langle 
  \left (\mathbb{Q} \textbf{y}_{m} + \boldsymbol{\xi}_{d}) (\mathbb{Q}\textbf{y}_{m} + \boldsymbol{\xi}_{d} \right )^\intercal \rangle = \mathbb{Q}\ \langle \textbf{y}_{m}\textbf{y}^\intercal_{m} \rangle\ \mathbb{Q}^\intercal + \langle \boldsymbol{\xi}_{d}\boldsymbol{\xi}_{d}^\intercal\rangle
\end{equation}
where we are only looking at the correlation of a daughter cell state with itself because the noise is uncorrelated between different daughters (and different cells in general). 
Now we impose stationarity through the condition $\langle \textbf{y}_{d}\textbf{y}^\intercal_{d} \rangle$ = $\langle \textbf{y}_{m}\textbf{y}^\intercal_{m} \rangle = \mathbb{C}$, obtaining the following discrete Lyapunov equation:
\begin{equation}\label{eq: Lyapunov equation}
\mathbb{C} = \mathbb{Q} \mathbb{C} \mathbb{Q}^\intercal + \lambda^2 \mathbb{I}.
\end{equation}
This equation is known to have a symmetric, positive definite, convergent solution only if  $\mathcal{R}(\mathbb{Q}) < 1 $  \cite{hamilton1994time}, where  $\mathcal{R}(\mathbb{Q})$ represents the $spectral$ $radius$ of the matrix $\mathbb{Q}$, meaning the largest absolute value of its eigenvalues. If this is the case, finding the solution analytically is indeed possible \cite{hamilton1994time,godreche2019characterising}. A simple way to proceed is the following 

Let us consider the dynamical equations in (\ref{eq: GLIM dynamic equations}), forgetting for a moment about bifurcation and just focusing on a straight line down the lineage tree:
\begin{equation}
    \textbf{y}_{l+1} = \mathbb{Q}\ \textbf{y}_l + \boldsymbol{\xi}_{l} \ ,
\end{equation}
where $l$ represents a generation index. This process can be iterated $n$ times so to have:
\begin{equation}
    \textbf{y}_{n} = \mathbb{Q}^n\textbf{y}_0 + \sum_{l=1}^{n}\mathbb{Q}^{n-l}\boldsymbol{\xi}_{l}.
    \label{eq:ysolution}
\end{equation}
The correlation matrix is simply given by:
\begin{equation}\label{eq: general shape of the correlation}
    \begin{aligned}
 \mathbb{C}_n = \langle\textbf{y}_n\textbf{y}_n^\intercal\rangle & = \left \langle\left[\mathbb{Q}^n\textbf{y}_0 + \sum_{l=1}^{n}\mathbb{Q}^{n-l}\boldsymbol{\xi}_{l}\right]\left[\mathbb{Q}^n\textbf{y}_0 + \sum_{l'=1}^{n}\mathbb{Q}^{n-l'}\boldsymbol{\xi}_{l'}\right]^\intercal \right \rangle = \\
        & =  \mathbb{Q}^n \langle\textbf{y}_0\textbf{y}_0^\intercal \rangle(\mathbb{Q}^{\intercal})^n + \sum_{l=1}^{n}\sum_{l'=1}^{n} \mathbb{Q}^{n-l}\langle\boldsymbol{\xi}_l\boldsymbol{\xi}_{l'}^\intercal \rangle(\mathbb{Q}^\intercal)^{n-l'} = \\
        & =  \mathbb{Q}^n \langle\textbf{y}_0\textbf{y}_0^\intercal \rangle(\mathbb{Q}^{\intercal})^n + \lambda^2\sum_{l=1}^{n} \mathbb{Q}^{n-l}(\mathbb{Q}^\intercal)^{n-l} =\\
        & =\mathbb{Q}^n \mathbb{C}_0(\mathbb{Q}^{\intercal})^n + \lambda^2\sum_{k=0}^{n-1} \mathbb{Q}^{k}(\mathbb{Q}^\intercal)^{k}\\
    \end{aligned}
\end{equation}
where we used $\langle\boldsymbol{\xi}_l\boldsymbol{\xi}_{l'}^\intercal \rangle = \lambda^2 \delta_{ll'} \mathbb{I}$ and, in the last line, we chose $k = n-l$ for the change of variable.
If stationarity holds, for $n\rightarrow +\infty$ the correlation in the l.h.s reaches its stationary value. In the r.h.s the first term, representing the memory of the initial condition, decays to zero (thanks to the $\mathcal{R}(\mathbb{Q}) < 1$ condition), and we get \ 
\begin{equation}\label{eq: Lyapunov solution}
 \mathbb{C} = \lambda^2\sum_{k=0}^{+\infty} \mathbb{Q}^{k}(\mathbb{Q}^\intercal)^{k}.
\end{equation}

The correlation matrix  $\mathbb{C}$ is directly connected to the variance of the phenotype. Remembering that we called $x=\tau-\langle \tau\rangle$, we have,
\begin{equation}\label{eq: phenotype variance}
    \sigma_x^2 = \langle x^2\rangle = \langle(\mathbf{f}^\intercal  \textbf{y} )^2\rangle = \langle(\mathbf{f}^\intercal  \textbf{y})(\mathbf{f}^\intercal  \textbf{y})^\intercal\rangle = \mathbf{f}^\intercal \langle \textbf{y} \textbf{y}^\intercal\rangle \mathbf{f}= \mathbf{f}^\intercal \mathbb{C} \mathbf{f}
\end{equation}
where we used the scalar nature of $\mathbf{f}^\intercal  \textbf{y}$ to say that $\mathbf{f}^\intercal  \textbf{y} = (\mathbf{f}^\intercal  \textbf{y})^\intercal$.

\subsection{Correlation functions}
Once we have imposed stationarity,  we can also compute the correlation matrix   $\langle\textbf{y}_1\textbf{y}_2^\intercal\rangle$ between two generic cells (cell 1 and cell 2) with a distance $D_{1,2} = (u,d)$ on the lineage tree. Iterating the dynamical equations (\ref{eq: GLIM dynamic equations}) (just like we did for SIM) we can write the two vectors as follows:
\begin{equation}\label{eq: ancestry expansion for the y vector}
    \begin{cases}
        \textbf{y}_1 = \mathbb{Q}^u\textbf{y}_{\alpha(1,2)} + \sum_{i=0}^{u-1}\mathbb{Q}^i\boldsymbol{\xi}_{a_i(1)}\\
        \textbf{y}_2 = \mathbb{Q}^d\textbf{y}_{\alpha(1,2)} + \sum_{i=0}^{d-1}\mathbb{Q}^i\boldsymbol{\xi}_{a_i(2)}
    \end{cases}
\end{equation}
where, once again, $\alpha(1,2)$ is the common ancestor closest to cells 1 and 2, going upstream along the lineage tree. In order to get to $\alpha(1,2)$ by definition one must go up by $u$ and $d$ steps respectively, depending on whether we start from cell 1 or 2. 
We use $a_i(1)$ to indicate the $i$-th ancestor of cell 1, meaning that $a_0(1) = 1$ and $a_u(1) = \alpha(1,2)$. The same, of course, goes for cell 2. With this notation it's easy to see that
\begin{equation}
\label{eq:correy}
    \langle\textbf{y}_1\textbf{y}_2^\intercal\rangle = \mathbb{Q}^u\langle \textbf{y}_{\alpha(1,2)}\textbf{y}_{\alpha(1,2)}^\intercal\rangle(\mathbb{Q}^\intercal)^d = \mathbb{Q}^u\mathbb{C}(\mathbb{Q}^\intercal)^d
\end{equation}
where all the other terms are zero on average because of the independence of the noise. It is now possible to compute the Pearson correlation  coefficient of the phenotypes of two cells, as a function of their distance $D_{ij}=(u,d)$ on the lineage tree,
\begin{equation}\label{eq: GLIM correlation function 1}
    \rho(u,d) = \frac{\langle x_1 x_2 \rangle}{\sigma_x^2} = \frac{\langle(\mathbf{f}^\intercal  \textbf{y}_1)(\mathbf{f}^\intercal  \textbf{y}_2)^\intercal\rangle}{ \mathbf{f}^\intercal \mathbb{C}\mathbf{f}} = \frac{\mathbf{f}^\intercal\langle\textbf{y}_1\textbf{y}_2^\intercal\rangle\mathbf{f} }{ \mathbf{f}^\intercal \mathbb{C}\mathbf{f}}
\end{equation}
where we used Eq.~(\ref{eq: phenotype variance}), and  $x_2 = \mathbf{f}^\intercal  \textbf{y}_2 = (\mathbf{f}^\intercal  \textbf{y}_2)^\intercal$ because of the scalar nature of the phenotype. Finally, using Eq.~\eqref{eq:correy}, we get 
\begin{equation}\label{eq: GLIM correlation function 2}
    \rho(u,d) =  \frac{\mathbf{f}^\intercal\mathbb{Q}^u\mathbb{C}(\mathbb{Q}^\intercal)^d\mathbf{f} }{\mathbf{f}^\intercal \mathbb{C}\mathbf{f}} \ ,
\end{equation}
which is the expression reported in the main text. From (\ref{eq: GLIM correlation function 2}) we can also get the shape of the horizontal and vertical correlation functions

\begin{equation}
        \rho_H(D)  = \rho\left(\frac{D}{2},\frac{D}{2}\right) =  \frac{\mathbf{f}^\intercal\mathbb{Q}^{D/2}\mathbb{C}(\mathbb{Q}^\intercal)^{D/2}\mathbf{f} }{\mathbf{f}^\intercal \mathbb{C}\mathbf{f}}
\end{equation}
\begin{equation}
         \rho_V(D) = \rho(0, D) = \rho(D,0) =  \frac{\mathbf{f}^\intercal \mathbb{C}(\mathbb{Q}^\intercal)^{D}\mathbf{f} }{\mathbf{f}^\intercal \mathbb{C}\mathbf{f}}.
\end{equation}

Unlike what we found in the SIM, this time it is quite clear that we can have $\rho_H(D) \neq \rho_V(D)$. More generally, the r.h.s. of Eq.~(\ref{eq: GLIM correlation function 2})  will depend on the distance $D = (u,d)$ in a highly non trivial manner, depending on the choice of the inheritance matrix $\mathbb{Q}$. More simply put,  the correlation function is no longer a simple function $\rho(u,d) = f(u+d) = f(D)$, but rather it can have a dependence on the single values of $u$ and $d$.

Finally, it is worth noting that  expression (\ref{eq: GLIM correlation function 2}) is invariant under a simultaneous orthogonal transformation of $\mathbf{f}$ and $\mathbb{Q}$. Indeed, let $\mathbb{S} \in O(M)$, i.e.\ $\mathbb{S}^\intercal\mathbb{S} = \mathbb{S}\mathbb{S}^\intercal = \mathbb{I}$, and consider the transformation
\begin{equation}\label{eq: orthogonal transformation}
    \mathbf{f} \to \mathbb{S}\mathbf{f} \ , \qquad \mathbb{Q} \to \mathbb{S}\mathbb{Q}\mathbb{S}^\intercal \ .
\end{equation}
The transformed matrix has the same eigenvalues as $\mathbb{Q}$, so the stationarity condition is preserved. Moreover, since the noise covariance is proportional to the identity, $\mathbb{S}\mathbb{C}\mathbb{S}^\intercal$ solves the transformed Lyapunov equation,
\begin{equation}
    (\mathbb{S}\mathbb{Q}\mathbb{S}^\intercal)(\mathbb{S}\mathbb{C}\mathbb{S}^\intercal)(\mathbb{S}\mathbb{Q}\mathbb{S}^\intercal)^\intercal + \lambda^2\mathbb{I}
    = \mathbb{S}\left(\mathbb{Q}\mathbb{C}\mathbb{Q}^\intercal + \lambda^2\mathbb{I}\right)\mathbb{S}^\intercal
    = \mathbb{S}\mathbb{C}\mathbb{S}^\intercal \ ,
\end{equation}
and, the solution being unique, $\mathbb{C} \to \mathbb{S}\mathbb{C}\mathbb{S}^\intercal$. Since $(\mathbb{S}\mathbb{Q}\mathbb{S}^\intercal)^u = \mathbb{S}\mathbb{Q}^u\mathbb{S}^\intercal$, all the factors $\mathbb{S}^\intercal\mathbb{S}$ appearing in the numerator and in the denominator of (\ref{eq: GLIM correlation function 2}) cancel out, and we obtain
\begin{equation}\label{eq: rho invariance}
    \rho(u,d;\, \mathbb{S}\mathbf{f},\, \mathbb{S}\mathbb{Q}\mathbb{S}^\intercal) = \rho(u,d;\, \mathbf{f},\, \mathbb{Q}) \qquad \forall\, \mathbb{S} \in O(M) \ .
\end{equation}

\subsubsection{Recovering SIM from GLIM}
Since GLIM is a multidimensional generalization of the SIM we should be able to recover the SIM results for some specific parameter choices.
This is indeed true and can be easily seen by putting:
\begin{enumerate}
    \item $\mathbf{f} = \{1,0,0,....\}$
    \item $\mathbb{Q} = q \mathbb{I}$
\end{enumerate}
where the second condition turns each of the components in vector \textbf{y} into independently evolving SIM processes, while the first condition projects vector \textbf{y} along one of the directions (we chose the first component for simplicity but it really makes no difference).\\
In this setup, using Eq.~\eqref{eq: Lyapunov solution}, the variance of the phenotype becomes
\begin{equation}
    \sigma_x^2 =  \mathbf{f}^\intercal (\mathbb{C}) \mathbf{f} = (\mathbb{C})_{11} = \lambda^2 \sum_{k=0}^{+\infty} \left[\mathbb{Q}^k (\mathbb{Q}^\intercal)^k\right]_{11} =  \lambda^2 \sum_{k=0}^{+\infty} q^{2k} = \frac{\lambda^2}{1-q^2}
\end{equation}
which is the same result as (\ref{eq: stationarity SIM0}). If we take a look at the correlation function we get
\begin{align}
    \rho(u,d) & =  \frac{\mathbf{f}^\intercal\mathbb{Q}^u\mathbb{C}(\mathbb{Q}^\intercal)^d\mathbf{f} }{\mathbf{f}^\intercal \mathbb{C}\mathbf{f}} = \frac{\left[\mathbb{Q}^u\mathbb{C}(\mathbb{Q}^\intercal)^d\right]_{11}}{(\mathbb{C})_{11}} 
   = \frac{\lambda^2 \sum_{k=0}^{+\infty} \left[\mathbb{Q}^{k+u} (\mathbb{Q}^\intercal)^{k+d}\right]_{11}}{\lambda^2 \sum_{k=0}^{+\infty}  \left[\mathbb{Q}^k (\mathbb{Q}^\intercal)^k\right]_{11}}  \nonumber \\ 
   &=
 \frac{\lambda^2 \sum_{k=0}^{+\infty} q^{2k+u+d}}{\lambda^2 \sum_{k=0}^{+\infty} q^{2k}}= q^{u+d} \  ,
\end{align}
which is the same result as in (\ref{eq: SIM0 correlation function}).

\subsection{GLIM model with sister-sister noise correlation}
A different version of the GLIM model can be introduced if we consider a non-zero correlation between the noise vectors of two sister cells, meaning $\langle \boldsymbol{\xi}_{\alpha} \boldsymbol{\xi}^\intercal_{\beta}\rangle = \lambda^2 \gamma_{\alpha, \beta}\mathbb{I}$, where
\begin{equation}
    \gamma_{\alpha, \beta} = 
    \begin{cases}
        1 & D_{\alpha, \beta} = (0,0)\\
        \gamma & D_{\alpha, \beta} = (1,1)\\
        0 & D_{\alpha, \beta} \neq [(0,0), (1,1)].
    \end{cases}
\end{equation}

This means that by varying $\gamma$ in $[-1,1]$ we can choose how strong the sister-sister noise correlation is, while leaving all other noise correlations unchanged. This model is a generalization of the standard GLIM one described in Sec.~ \ref{sec_GLIM}, which can be easily recovered by simply setting $\gamma = 0$. 
The correlation function is now going to be different from the standard case and we can compute it for two generic cells 1 and 2 whose distance on the lineage tree is $D_{1,2} = (u,d)$ with $u,d \neq 0$. Starting from Eq.~(\ref{eq: ancestry expansion for the y vector}) we  find,
\begin{equation}
    \langle\textbf{y}_1\textbf{y}_2^\intercal\rangle = \mathbb{Q}^u\langle \textbf{y}_{\alpha(1,2)}\textbf{y}_{\alpha(1,2)}^\intercal\rangle(\mathbb{Q}^\intercal)^d + \mathbb{Q}^{u-1}\langle \boldsymbol{\xi}_{a_{u-1}(1)} \boldsymbol{\xi}^\intercal_{a_{d-1}(2)}\rangle(\mathbb{Q}^\intercal)^{d-1}= \mathbb{Q}^u\mathbb{C}(\mathbb{Q}^\intercal)^d + \gamma\lambda^2\mathbb{Q}^{u-1}(\mathbb{Q}^\intercal)^{d-1}
\end{equation}
where all the other terms are zero on average because of noise independence, and the second contribution is only present if neither $u$ nor $d$ are zero (i.e. if no sisters are encountered when going from cell 1 to cell 2 in the lineage). It's easy to see that $\sigma_x^2$ is exactly the same as in the standard case and therefore the correlation function becomes
\begin{equation}\label{eq: correlation function for the GLIM1 model}
    \rho(u,d) = \frac{\mathbf{f}^\intercal\mathbb{Q}^u\mathbb{C}(\mathbb{Q}^\intercal)^d\mathbf{f} }{\mathbf{f}^\intercal \mathbb{C}\mathbf{f}} + \gamma \lambda^2 \frac{\mathbf{f}^\intercal\mathbb{Q}^{u-1}(\mathbb{Q}^\intercal)^{d-1}\mathbf{f} }{\mathbf{f}^\intercal \mathbb{C}\mathbf{f}} \Theta(u-1)\Theta(d-1) = \rho_0(u,d) + \gamma\rho_1(u,d) \ ,
\end{equation}
where $\rho_0$ is the correlation coefficient for the standard GLIM case and $\Theta(x)$ is the right-handed Heaviside function.\\ 
From here we can also get the shape of the horizontal and vertical correlation functions

\begin{align}
        \rho_H(D) &= \rho\left(\frac{D}{2},\frac{D}{2}\right) = \frac{\mathbf{f}^\intercal\mathbb{Q}^{D/2}\mathbb{C}(\mathbb{Q}^\intercal)^{D/2}\mathbf{f} }{\mathbf{f}^\intercal \mathbb{C}\mathbf{f}} + \gamma \lambda^2 \frac{\mathbf{f}^\intercal\mathbb{Q}^{D/2-1}(\mathbb{Q}^\intercal)^{D/2-1}\mathbf{f} }{\mathbf{f}^\intercal \mathbb{C}\mathbf{f}}\\\nonumber \\
        \rho_V(D) & = \rho(0, D) = \rho(D,0) = \frac{\mathbf{f}^\intercal \mathbb{C}(\mathbb{Q}^\intercal)^{D}\mathbf{f} }{\mathbf{f}^\intercal \mathbb{C}\mathbf{f}}.
\end{align}

\subsubsection{Recovering the CSN model}
Just like the standard GLIM is a multidimensional generalization of the SIM, this GLIM version with correlated sister noise is the multidimensional version of the CSN model, which we can promptly recover by choosing once again
\begin{enumerate}
    \item $\mathbf{f} = \{1,0,0,....\}$
    \item $\mathbb{Q} = q\mathbb{I}$.
\end{enumerate}
Once more the choice of the recombination matrix allows each individual components of \textbf{y} to follow a CSN dynamics without ever interacting with the others, and the choice of the projector vector \textbf{f} reduces the space from an M-dimensional to a one-dimensional one (the choice of the first component is once again completely arbitrary).
With these choices the correlation function for $u,d \neq 0$ becomes
\begin{equation}\label{eq: GLIM1 to SIM1 corr func}
    \begin{aligned}
        \rho(u,d)  & = \frac{\left[\mathbb{Q}^u\mathbb{C}(\mathbb{Q}^\intercal)^d\right]_{11}}{\mathbb{C}_{11}} +  \gamma \lambda^2\frac{\left[\mathbb{Q}^{u-1}(\mathbb{Q}^\intercal)^{d-1}\right]_{11}}{\mathbb{C}_{11}} = \\
                   & = \frac{\lambda^2 \sum_{k=0}^{+\infty} \left[\mathbb{Q}^{k+u} (\mathbb{Q}^\intercal)^{k+d}\right]_{11}}{\lambda^2 \sum_{k=0}^{+\infty} \left[\mathbb{Q}^k (\mathbb{Q}^\intercal)^k\right]_{11}} + \gamma\frac{\lambda^2 [\mathbb{Q}^{u-1}(\mathbb{Q}^\intercal)^{d-1}]_{11}}{\lambda^2 \sum_{k=0}^{+\infty} \left[\mathbb{Q}^k (\mathbb{Q}^\intercal)^k\right]_{11}} = \\
                   & = q^{u + d} + \gamma q^{u+d -2 }(1-q^2).
    \end{aligned}
\end{equation}
Now by taking $\rho_{ss} = \rho(1,1) = q^2 + \gamma(1-q^2)$ as a parameter we can compute 
\begin{equation}
    \gamma = \frac{\rho_{ss} - q^2}{1 - q^2}
\end{equation}
and substitute it in (\ref{eq: GLIM1 to SIM1 corr func}) to get
\begin{equation}
    \rho(u,d) = \left(\frac{\rho_{ss}}{q^2}\right) q^{u+d} = \left(\frac{\rho_{ss}}{\rho_{md}^2}\right) \rho_{md}^{u+d}
\end{equation}
where we used the fact that $\rho_{md} = \rho_V(1) = q$ to obtain an expression which is completely equivalent to the one in (\ref{eq: SIM1 vs SIM0 equivalence}).

\subsection{Reversibility vs. irreversibility in the GLIM}
A process such as the one defined in Eq.~(\ref{eq: GLIM dynamic equations}) can easily be interpreted as a discrete time Markov process when we are looking at a single branch of the tree as if it were a straight line. The stochastic Markov variable $\mathbf{Y}_t$ is precisely the state vector of the cell at generation $t$, where the discrete ``time'' index $t$ counts the steps of the process along the branch, starting from the root and going towards the leaves of the lineage tree. We denote by $\mathbf{y}$ and $\mathbf{y}'$ two generic values that the state vector can take, and by
\begin{equation}\label{eq:jump}
   W(\mathbf{y}\rightarrow \mathbf{y}') \equiv P(\mathbf{Y}_{t+1}=\mathbf{y}' \,|\, \mathbf{Y}_{t}=\mathbf{y})
\end{equation}
the transition probability, i.e.\ the probability (density) that a mother in state $\mathbf{y}$ has a daughter in state $\mathbf{y}'$.

A stationary Markov chain is said to be {\it reversible} if it satisfies the detailed balance condition \cite{norris1998markov,gardiner1985handbook}
\begin{equation}
P_s(\mathbf{y})\, W(\mathbf{y}\rightarrow \mathbf{y}') = P_s(\mathbf{y}')\, W(\mathbf{y}'\rightarrow \mathbf{y}) \qquad \forall\, \mathbf{y},\mathbf{y}' \ ,
\label{eq:db}
\end{equation}
where $P_s(\mathbf{y}) = P(\mathbf{Y}_t=\mathbf{y})$ is the stationary distribution, which does not depend on $t$. Note that both sides of Eq.~\eqref{eq:db} refer to the same pair of consecutive generations, $t$ and $t+1$: it is only the states that are exchanged. Introducing the joint probability of finding the state $\mathbf{y}$ in the mother and the state $\mathbf{y}'$ in the daughter,
\begin{equation}\label{eq:joint}
P(\mathbf{y},\mathbf{y}') \equiv P(\mathbf{Y}_{t}=\mathbf{y},\, \mathbf{Y}_{t+1}=\mathbf{y}') = P_s(\mathbf{y})\, W(\mathbf{y}\rightarrow \mathbf{y}') \ ,
\end{equation}
the detailed balance condition can be rephrased as $P(\mathbf{y},\mathbf{y}')=P(\mathbf{y}',\mathbf{y})$, i.e.\ the probability of observing two states at two consecutive steps is independent of their time ordering. In the context of our process, this means that if we are only given the states of two cells connected by a division, there is no way (probabilistically) to decide which one is the mother and which is the daughter.

For our model, all the quantities appearing in Eq.~\eqref{eq:db} can be computed explicitly. From Eq.~\eqref{eq:ysolution} we see that at stationarity the state vector is distributed with a Gaussian probability density,
\begin{equation}
        P_s(\mathbf{y}) = \frac{1}{\sqrt{(2\pi)^M \det( \mathbb{C})}} \mathrm{exp}\left(-\frac{1}{2}\mathbf{y}^\intercal \mathbb{C}^{-1}\mathbf{y}\right) \ .
        \end{equation}
Besides, from Eq.~\eqref{eq: GLIM dynamic equations} we can derive the transition probability,
\begin{equation}
W(\mathbf{y}\rightarrow \mathbf{y}') = \int d \boldsymbol{\xi} \ {\cal P}(\boldsymbol{\xi})\, \boldsymbol{\delta}\left ( \mathbf{y}'-\mathbb{Q}\mathbf{y} -\boldsymbol{\xi} \right ) =  \frac{1}{\sqrt{(2\pi)^{M} \det({\mathbb E})}} \mathrm{exp}\left[-\frac{1}{2}(\mathbf{y}' - \mathbb{Q}\mathbf{y})^\intercal { \mathbb E}^{-1}(\mathbf{y}'- \mathbb{Q}\mathbf{y})\right]
\label{eq:Wgauss}
 \end{equation}
where ${\cal P}(\boldsymbol{\xi})$ is the probability density of the noise and, to remain as general as possible, we have assumed for the moment a noise with covariance matrix $ \langle\boldsymbol{\xi}\boldsymbol{\xi}^\intercal \rangle= { \mathbb E}$. Substituting  these expressions in Eq.~\eqref{eq:db}, we can write the reversibility condition in terms of the matrices characterizing the linear autoregressive process. Since Eq.~\eqref{eq:db} must hold for any pair $(\mathbf{y},\mathbf{y}')$, with a little algebra one finds
\begin{equation}
    \mathbb{Q} \mathbb{E} =  \mathbb{E}\mathbb{Q}^\intercal
    \quad \quad \quad \quad \text{Reversibility condition}
\end{equation}
 or, equivalently (using the Lyapunov equation $\mathbb{C} = \mathbb{E}+ \mathbb{Q}\mathbb{C} \mathbb{Q}^\intercal$)
\begin{equation}
    \quad\quad\quad\quad\quad \ \
    \mathbb{Q} \mathbb{C} =  \mathbb{C}\mathbb{Q}^\intercal
    \quad \quad \quad \quad \text{Reversibility condition (other form)}
\end{equation}
 Finally, in the case that we are considering in this paper, in which the noise is isotropic and $\mathbb{E} = \lambda^2 \mathbb{I}$, we find
\begin{equation}
    \quad\quad\quad\quad\quad \quad \quad
    \ \ \mathbb{Q} = \mathbb{Q}^\intercal \ \
    \quad \quad \quad \quad \text{Reversibility condition (isotropic noise)}
\end{equation}
 On the contrary, if the inheritance matrix $\mathbb{Q}$ is {\it not} symmetric, the process is irreversible.

\subsubsection{Entropy production rate}\label{sec:epr}
Entropy production is a fundamental quantity in non-equilibrium thermodynamics that quantifies the degree of irreversibility of a stochastic process by measuring the asymmetry between the process and its time-reversed dynamics \cite{seifert2012stochastic,peliti2021stochastic}.
It is a very useful quantity to compute when studying a stochastic process such as (\ref{eq: GLIM dynamic equations}), so let us define it properly. Let $\omega = (\mathbf{y}_0, \mathbf{y}_1,\dots,\mathbf{y}_T)$ be a trajectory of the process from time $0$ to time $T$, i.e.\ a specific sequence of values taken by $\mathbf{Y}_0, \mathbf{Y}_1,\dots,\mathbf{Y}_T$, and let $P[\omega]$ be the probability (density) to observe it. Consider now the reversed trajectory $\tilde{\omega} = (\mathbf{y}_T, \mathbf{y}_{T-1},\dots, \mathbf{y}_0)$, and let $P^{\mathrm{R}}[\tilde{\omega}]$ be the probability to observe it \emph{under the same forward dynamics}, i.e.\ the probability that the process visits the same states in reversed order. We can then define the entropy production between times $0$ and $T$ as the Kullback-Leibler divergence between the probabilities of the forward and of the reversed trajectories \cite{roldan2010estimating,roldan2012entropy,cover1991elements}, i.e.
\begin{equation}\label{eq: entropy production definition}
    \Sigma_T = \int d\omega \ P[\omega]  \ln \left [ \frac{P[\omega]}{P^{\mathrm{R}}[\tilde{\omega}]} \right ]= \left \langle \ln \left [ \frac{P[\omega]}{P^{\mathrm{R}}[\tilde{\omega}]} \right ] \right \rangle \ ,
\end{equation}
where $d\omega = d\mathbf{y}_0\cdots d\mathbf{y}_T$ and $\langle \cdots \rangle$ indicates an average over the distribution of the forward trajectories. For a Markov chain, the probabilities of the trajectories can be decomposed as follows
\begin{equation}\label{eq: path probabilities}
    \begin{cases}
        P[\omega] = P_0(\mathbf{y}_0)\prod_{t=0}^{T-1}W(\mathbf{y}_{t}\rightarrow \mathbf{y}_{t+1})\\[0.5em]
        P^{\mathrm{R}}[\tilde{\omega}] = P_T(\mathbf{y}_T)\prod_{t=0}^{T-1}W(\mathbf{y}_{t+1}\rightarrow \mathbf{y}_{t})
    \end{cases}
\end{equation}
where $P_t(\mathbf{y}) = P(\mathbf{Y}_t=\mathbf{y})$ is the distribution of the state at time $t$. Note that the reversed trajectory is weighted with the same transition probability $W$ as the forward one, each step being taken from $\mathbf{y}_{t+1}$ to $\mathbf{y}_t$. Substituting in (\ref{eq: entropy production definition}) we get
\begin{equation}\label{eq: entropy production developed}
    \Sigma_T  =  \left \langle \ln \left [\frac{P_0(\mathbf{y}_0)}{P_T(\mathbf{y}_T)} \right ] \right \rangle + \sum_{t=0}^{T-1}\left \langle  \ln \left [\frac{W(\mathbf{y}_{t}\rightarrow \mathbf{y}_{t+1})}{W(\mathbf{y}_{t+1}\rightarrow \mathbf{y}_{t})} \right ] \right \rangle
=  \sum_{t=0}^{T-1} \left \langle  \ln \left [\frac{P_t(\mathbf{y}_t)\, W(\mathbf{y}_{t}\rightarrow \mathbf{y}_{t+1})}{P_{t+1}(\mathbf{y}_{t+1})\, W(\mathbf{y}_{t+1}\rightarrow \mathbf{y}_{t})} \right ] \right  \rangle \ ,
 \end{equation}
where the second equality can be derived by simple algebra. If the process is stationary, $P_0=P_T=P_s$ and the boundary term disappears: the entropy production only depends on the transition probabilities. Besides, the second equality shows that if the detailed balance condition holds, then the entropy production is automatically zero by construction.  By looking at (\ref{eq: entropy production developed}) one can also see that $\Sigma_T$ is extensive in time. However, at stationarity each time step in the sum is on average the same. It is therefore convenient to introduce the {\it entropy production rate}, or entropy production per time-step, defined as
\begin{equation}\label{eq: entropy production rate definition}
    \Sigma = \lim_{T \to \infty} \frac{1}{T} \Sigma_T = \left \langle  \ln \left [\frac{W(\mathbf{y}\rightarrow \mathbf{y}')}{W(\mathbf{y}'\rightarrow \mathbf{y})} \right ] \right  \rangle = \left \langle  \ln \left [\frac{P_s(\mathbf{y})\, W(\mathbf{y}\rightarrow \mathbf{y}')}{P_s(\mathbf{y}')\, W(\mathbf{y}'\rightarrow \mathbf{y})} \right ] \right  \rangle = \left \langle  \ln \left [\frac{P(\mathbf{y},\mathbf{y}')}{P(\mathbf{y}',\mathbf{y})} \right ] \right  \rangle \ ,
\end{equation}
where now the average is over the joint distribution $P(\mathbf{y},\mathbf{y}')$ of two consecutive states at stationarity, Eq.~\eqref{eq:joint}. Up to the normalization by the number of degrees of freedom introduced below, this is the expression appearing in the main text, and it measures how much entropy is produced, on average, per unit time.

Let us now compute the entropy production rate for the stochastic process presented in (\ref{eq: GLIM dynamic equations}). In the averages below we denote by $\mathbf{y}_m \equiv \mathbf{Y}_t$ and $\mathbf{y}_d \equiv \mathbf{Y}_{t+1}$ the (random) state vectors of a mother and of her daughter, as in Eq.~\eqref{eq:correy}, so that Eq.~\eqref{eq: entropy production rate definition} reads $\Sigma = \langle \ln [W(\mathbf{y}_m\rightarrow \mathbf{y}_d)/W(\mathbf{y}_d\rightarrow \mathbf{y}_m)] \rangle$. Using the expression \eqref{eq:Wgauss} for $W$, we get
\begin{equation}\label{eq: entropy rate part 1}
    \begin{aligned}
        \Sigma
            & = -\frac{1}{2}\langle \textbf{y}_{d}^\intercal \mathbb{E}^{-1}\textbf{y}_{d} + \textbf{y}_{m}^\intercal\mathbb{Q}^\intercal \mathbb{E}^{-1} \mathbb{Q}\textbf{y}_{m} - \textbf{y}_{d}^\intercal \mathbb{E}^{-1}\mathbb{Q}\textbf{y}_{m} -  \textbf{y}_{m}^\intercal\mathbb{Q}^\intercal\mathbb{E}^{-1}\textbf{y}_{d}\rangle + \\
        & \quad \quad + \frac{1}{2}\langle \textbf{y}_{m}^\intercal \mathbb{E}^{-1}\textbf{y}_{m} + \textbf{y}_{d}^\intercal\mathbb{Q}^\intercal\mathbb{E}^{-1}\mathbb{Q}\textbf{y}_{d} - \textbf{y}_{m}^\intercal \mathbb{E}^{-1}\mathbb{Q}\textbf{y}_{d} -  \textbf{y}_{d}^\intercal\mathbb{Q}^\intercal \mathbb{E}^{-1}\textbf{y}_{m}\rangle.
    \end{aligned}
\end{equation}
Eq.~\eqref{eq: entropy rate part 1} can be rewritten in a simpler form by noticing that for two generic random vectors $\mathbf{v}_1$, $\mathbf{v}_2 \in \mathbb{R}^M$ it holds $\langle \mathbf{v}_1^\intercal \mathbf{X} \mathbf{v}_2\rangle = \tr(\mathbf{X}\langle \mathbf{v}_2\mathbf{v}_1^\intercal\rangle)$. Besides, using stationarity and Eq.~\eqref{eq:correy} we have
\begin{equation}
    \begin{cases}
        \langle \textbf{y}_{m} \textbf{y}_{m}^\intercal \rangle =  \langle \textbf{y}_{d} \textbf{y}_{d}^\intercal \rangle = \mathbb{C}\\
        \langle \textbf{y}_{d} \textbf{y}_{m}^\intercal \rangle = \mathbb{QC}\\
        \langle \textbf{y}_{m} \textbf{y}_{d}^\intercal \rangle = \mathbb{CQ}^\intercal,
    \end{cases}
\end{equation}
Using these expressions  we get
\begin{equation}
    \begin{aligned}
        \Sigma & = -\frac{1}{2} \left[\tr\left(\left[ \mathbb{E}^{-1}\mathbb{Q} - \mathbb{Q}^\intercal \mathbb{E}^{-1}\right]\mathbb{QC}\right) + \tr\left(\left[\mathbb{Q}^\intercal \mathbb{E}^{-1} -\mathbb{E}^{-1}\mathbb{Q}\right]\mathbb{CQ}^\intercal\right)\right] = \\
        & 
         = \tr\left(\mathbb{E}^{-1} \mathbb{Q} \left[\mathbb{CQ}^\intercal - \mathbb{QC}\right]\right)
    \end{aligned}
\end{equation}
where we used the cyclicity of the trace of a matrix, the fact that $\tr(A) = \tr(A^\intercal)$ and the fact that all the terms in (\ref{eq: entropy rate part 1}) that are quadratic in a single state vector, $\langle\textbf{y}_m^\intercal \mathbf{X} \textbf{y}_m\rangle$ and $\langle\textbf{y}_d^\intercal \mathbf{X} \textbf{y}_d\rangle$, cancel out.
Finally, in the case of diagonal noise, substituting $ \mathbb{E}=\lambda^2  \mathbb{I}$ and considering the entropy production rate per degree of freedom, we get
\begin{equation}
    \sigma=\frac{\Sigma}{M} = \frac{1}{\lambda^2 M}  \tr\left(\mathbb{Q} \left[\mathbb{CQ}^\intercal - \mathbb{QC}\right]\right) \ ,
    \label{eq:eprfinal}
\end{equation}
which is the expression reported in the main text.

To conclude this section, we would like to comment on the interpretation of the entropy production rate. First of all, we notice that Eq.~\eqref{eq:eprfinal} refers by construction to the entropy production connected to the dynamics in the full cell state vector space. The larger the dimension $M$ of this space, the more detailed is the description of the cell dynamics, the larger will be the associated entropy production \cite{esposito2012stochastic}. When $M\to \infty$, as we explicitly discuss in Sec.~\ref{bubu}, the expression in  Eq.~\eqref{eq:eprfinal} can be rewritten only in terms  of phenotype correlations, i.e.
\begin{equation}
    \sigma = \frac{\rho_H(2) - \rho_V(2)}{1 - \rho_H(2)} \ .
\end{equation}
This means that for large $M$, not only \eqref{eq:eprfinal} is a more faithful quantification of irreversibility in the cell state dynamics, but it also becomes an experimentally measurable quantity. This is quite surprising, as it is usually difficult to access the properties of  hidden dynamical variables.
As a second comment, we note that in our analysis - even at large $M$ - we are not considering the full space of the cell degrees of freedom, which evolve also during the cell cycle and include all sort of  thermodynamically relevant processes. Rather, we are focusing on the epigenetic recombination dynamics occurring at cell division. Therefore the entropy production that we computed is not the full thermodynamic entropy production (for which it only provides a lower bound).  On the other hand, there is a natural interpretation that we can give for the entropy production \eqref{eq: entropy production definition} in the context of information theory \cite{cover1991elements}. Being a Kullback-Leibler divergence, by definition it measures the distinguishability between the probability $P$ of the forward trajectories and the probability of the time-reversed ones, $P^{\mathrm{R}}$: the larger the entropy production, the smaller is the probability of incorrectly guessing for a given state sequence whether it occurred in one time direction or the other \cite{cover1991elements,roldan2012entropy}.  Let's say that we have the states $\mathbf{y}$ and $\mathbf{y}'$ of two cells separated by a division, but we do not know which one is the mother. According to Eq.~\eqref{eq:joint}, $P(\mathbf{y},\mathbf{y}')$ is the probability that $\mathbf{y}$ is the state of the mother and $\mathbf{y}'$ the state of the daughter, and $P( \mathbf{y}',\mathbf{y})$ the probability of the opposite order. The log-likelihood ratio $\ln[P( \mathbf{y},\mathbf{y}')/P( \mathbf{y}',\mathbf{y})]$ indicates what is the most probable correct assignment: if it is positive then $\mathbf{y}$ is the mother, otherwise it is the daughter. If we now average this log-likelihood ratio over all pairs of mother-daughter cells, what we get is precisely the entropy production rate $\Sigma$ of Eq.~\eqref{eq: entropy production rate definition}, while $\sigma=\Sigma/M$ is its value per degree of freedom. $\Sigma$ therefore quantifies the mean information available in the states of two cells linked by a division about their order along the tree, i.e.\ the mean evidence that one  mother-daughter pair provides about the order of time, and $\sigma$ the same evidence per degree of freedom (both expressed in bits, if we divide them by $\ln(2)$).


\section{Details of the 2x2 case}
\subsection{Rotational invariance in the 2x2 case}\label{sec: rot invariance in 2x2}
In this section we analyze the GLIM  with $M=2$, which is the smallest possible value for $M$ without collapsing back to SIM and the scalar case. The dynamical equations remain the same
\begin{equation}\label{eq: dynamic equation 2x2}
    \begin{cases}
        \textbf{y}_{d1} = \mathbb{Q}\textbf{y}_{m} + \boldsymbol{\xi}_{d1}\\
        \textbf{y}_{d2} = \mathbb{Q}\textbf{y}_{m} + \boldsymbol{\xi}_{d2}.
    \end{cases}
\end{equation}
In this specific case the model has 6 independent parameters:
\begin{itemize}
    \item 4 parameters from the inheritance matrix 
    \begin{equation}
        \mathbb{Q} = 
        \begin{pmatrix}
            q_{11} & q_{12}\\
            q_{21} & q_{22}\\
        \end{pmatrix}
    \end{equation}
    \item 1 parameter from the projector vector $\mathbf{f}$. Normally this vector would need a parameter for each component, but the norm contraint $||\mathbf{f}|| = 1$ reduces the parameter space to only $f$ such that $\mathbf{f} = \{f_1, f_2\} = \{f_1, \sqrt{1-f_1^2}\}$
    \item 1 parameter from the white noise variance $\lambda^2$
\end{itemize}
However it is possible to show that the correlation function found in (\ref{eq: GLIM correlation function 2}) only depends on four of these six parameters. 
Indeed, the variance of the noise $\lambda^2$ appears both at the numerator and the denominator once we substitute the explicit expression for the correlation matrix $\mathbb{C}$ found in (\ref{eq: Lyapunov solution}).
So right away we get
\begin{equation}\label{eq: correlation parameter dependence 1}
    \rho(u,d | \mathbb{Q}, \mathbf{f}) = \rho(u,d | q_{11}, q_{12}, q_{21}, q_{22}, f_1).
\end{equation}
Furthermore, because of the rotational invariance described in Sec.\ref{sec_GLIM}, we can get rid of one more parameter. Let us show why this is the case: consider the same stochastic process as in (\ref{eq: dynamic equation 2x2}) but rotated by the orthogonal matrix $\mathbb{U}$ that we need to transform $\textbf{f} = \{f_1, \sqrt{1-f_1^2}\}$ into $\textbf{f} ^{\prime} = \frac{1}{\sqrt{2}}\{1, 1\}$:
\begin{equation}
    \begin{cases}
        \textbf{z}_{d1} = \mathbb{U}\textbf{y}_{d1}\\
        \boldsymbol{\eta}_{d1} = \mathbb{U}\boldsymbol{\xi}_{d1}\\
        \mathbb{Q}_z = \mathbb{UQU}^\intercal.
    \end{cases}
\end{equation}
The dynamical equations for this new rotated process are
\begin{equation}
    \textbf{z}_{d1} = \mathbb{U}\textbf{y}_{d1} = \mathbb{U}\mathbb{Q}\textbf{y}_{m} + \mathbb{U}\boldsymbol{\xi}_{d1} = \mathbb{U}\mathbb{Q}\mathbb{U}^\intercal\textbf{z}_{m} + \boldsymbol{\eta}_{d1} = \mathbb{Q}_z\textbf{z}_{m} + \boldsymbol{\eta}_{d1},
\end{equation}
For this new rotated process we also have
\begin{equation}
    \begin{cases}
        \langle\boldsymbol{\eta}_{d1}\boldsymbol{\eta}_{d1}^\intercal \rangle = \mathbb{U}\langle\boldsymbol{\xi}_{d1}\boldsymbol{\xi}_{d1}^\intercal \rangle\mathbb{U}^\intercal = \lambda^2 \mathbb{UU}^\intercal = \lambda^2\mathbb{I}\\[0.5em]
        \mathbb{C}_z = \langle\textbf{z}_{d1}\textbf{z}_{d1}^\intercal \rangle = \mathbb{U}\langle \textbf{y}_{d1}\textbf{y}_{d1}^\intercal\rangle\mathbb{U}^\intercal = \mathbb{U}\mathbb{C}\mathbb{U}^\intercal.
    \end{cases}
\end{equation}
Now, if we notice that $\mathbb{U}\mathbb{Q}^k\mathbb{U}^\intercal = \mathbb{U}\mathbb{Q}\underbrace{\mathbb{U}^\intercal\mathbb{U}}_{\mathbb{I}}\mathbb{Q}\mathbb{U}^\intercal.... = \mathbb{Q}_z^k$, we can substitute the rotated elements into the correlation to get
\begin{equation}\label{eq: correlation equivalence 2x2}
    \rho(u,d) = \frac{\mathbf{f}^\intercal\mathbb{Q}^u\mathbb{C}(\mathbb{Q}^\intercal)^d\mathbf{f}}{\mathbf{f}^\intercal \mathbb{C}\mathbf{f}}=\frac{(\mathbf{f}^\prime)^\intercal\mathbb{Q}_z^u\mathbb{C}_z(\mathbb{Q}_z^\intercal)^d\mathbf{f}^\prime}{(\mathbf{f}^\prime)^\intercal \mathbb{C}_z\mathbf{f}^\prime} = \rho_z(u,d).
\end{equation}
From (\ref{eq: correlation equivalence 2x2}) we can see that the correlation function actually only depends on four parameters, since one of the parameters (the component of the projector vector \textbf{f}) vanishes once we choose the right rotation $\mathbb{U}$ to make it constant:
\begin{equation}\label{eq: correlation parameter dependence 2}
    \rho_z(u,d|\mathbb{Q}_z) = \rho_z(u,d| q^{\prime}_{11}, q^{\prime}_{12}, q^{\prime}_{21}, q^{\prime}_{22}) 
\end{equation}
where $q^{\prime}_{ij}$ is an element of the rotated matrix $\mathbb{Q}_z$. Because the correlation function is invariant under rotations, any inheritance matrix \emph{orthogonally similar} to $\mathbb{Q}$ yields the same correlations. The result above is therefore 
independent of the particular rotation $\mathbb{U}$: any other rotation $\mathbb{S}$ would have led to the same correlation function. Our choice of $\mathbb{U}$ was simply a convenient way to remove one parameter, namely a 
component of the projector vector. Alternatively, we could have chosen $\mathbb{S}$ so as to diagonalise the symmetric part of $\mathbb{Q}$, thereby removing one of the independent entries of the inheritance matrix instead.\\

This observation may seem pedantic at first, but it becomes relevant when considering that the correlation function is the primary experimentally accessible observable of the process. Consequently, the model must ultimately be fitted to the observed correlations, making it crucial to understand the physical meaning of each parameter being fitted. 
However the parameters in (\ref{eq: correlation parameter dependence 1}) are not uniquely identifiable from the correlation functions alone and, as a result, lack a straightforward physical interpretation. Indeed, the fit landscape is completely flat along the manifold of orthogonally similar matrices, implying that the individual parameter values are not uniquely determined and may therefore appear essentially arbitrary. 
It is also worth noticing that this degeneracy is not limited to the correlation functions alone, but it extends to several other observables such as the entropy production rate defined in (\ref{eq:eprfinal}).

\subsection{Fitting the 2x2 model}

The GLIM 2x2 model is fitted to the experimental correlations $\rho(u,d)$ with the same weighted least-squares procedure used for the CSN in Section (\ref{sec: BAM_fit}): we minimise the $\chi^2$ of (\ref{eq: BAM chi2}), with $\rho_{\mathrm{CSN}}$ replaced by the model correlation $\rho_{\mathrm{2x2}}(u,d)$ and computed on the same set $\mathcal{V}$ of valid points.
The free parameters are the four entries $q_{11}, q_{12}, q_{21}, q_{22}$ of the inheritance matrix $\mathbb{Q}$. The remaining parameters can be fixed without loss of generality (see section \ref{sec: rot invariance in 2x2} for further detail).
Each evaluation of $\rho_{\mathrm{2x2}}(u,d)$ requires the stationary covariance matrix of the process, which is the solution of the discrete Lyapunov equation (see Section \ref{sec_GLIM}); we solve it numerically with \texttt{scipy.linalg.solve\_discrete\_lyapunov}.
The only constraint on $\mathbb{Q}$ is that the stationary state exists, i.e.\ that its spectral radius satisfies $\mathcal{R}(\mathbb{Q}) < 1$. Rather than imposing bounds on the individual entries, which are left unconstrained, we enforce this 
condition through a penalty: whenever $\mathcal{R}(\mathbb{Q}) \geq 1$ every residual is set to $10^3\,\mathcal{R}(\mathbb{Q})$, which pushes the optimiser back into the stable region. The minimisation is performed with 
\texttt{scipy.optimize.least\_squares}, starting from a grid of 20 initial 
conditions of the form
\begin{equation}
    \mathbb{Q}_0 = \begin{pmatrix} s & \epsilon_1 \\ \epsilon_2 & s \end{pmatrix},
    \qquad s \in \{0.2, 0.4, 0.6, 0.8\},
\end{equation}
with $(\epsilon_1, \epsilon_2) \in \{(0,0), (0.1,-0.1), (-0.1,0.1), (0.1,0.1), (-0.1,-0.1)\}$. Of all the runs that converge to a stable matrix, we retain the one with the lowest $\chi^2$ as the best fit.
In practice, the runs starting from this grid end up in two distinct points of the parameter space. These two points are, however, related by the exchange $q_{11} \leftrightarrow q_{22}$, $q_{12} \leftrightarrow q_{21}$, which simply amounts to relabelling the two components: they therefore yield the same correlation function $\rho_{\mathrm{2x2}}(u,d)$, the same value of $\chi^2$ and the same physical interpretation. To all intents and purposes, the algorithm thus converges to a single minimum, and we report one of the two equivalent minima.
The obtained parameters are:
\[
\renewcommand{\arraystretch}{1.5}
\begin{array}{cc}
q_{11} = -0.1940 & \quad \quad q_{12} = 0.1495\\
q_{21} = -0.6338 & \quad \quad q_{22} = 0.4743
\end{array}
\]
yielding a cost function value of $\chi^2 = 61.77$ (see Figure \ref{fig: 2x2 fit}).

\subsection{Rotational invariance in the 2x2-CSN case}
The same arguments made in Section (\ref{sec: rot invariance in 2x2}) are valid in the case of the 2x2-CSN model as well, as the rotational invariance holds both for $\rho_0(u,d)$ and $\rho_1(u,d)$ in (\ref{eq: correlation function for the GLIM1 model}). While obvious for $\rho_0(u,d)$, the invariance is also easily verifiable for $\rho_1(u,d)$ as
\begin{equation}
    \rho_1(u,d) = \lambda^2\frac{\textbf{f}^\intercal \mathbb{Q}^{u-1}(\mathbb{Q}^\intercal)^{d-1}\textbf{f}}{\textbf{f}^\intercal\mathbb{C}\textbf{f}} = \lambda^2\frac{(\textbf{f}^\prime)^\intercal \mathbb{Q}_z^{u-1}(\mathbb{Q}_z^\intercal)^{d-1}\textbf{f}^\prime}{(\textbf{f}^\prime)^\intercal\mathbb{C}\textbf{f}^\prime} = \rho_1^{(z)}(u,d),
\end{equation}
where once again we used $\mathbb{Q}_z = \mathbb{U}\mathbb{Q}\mathbb{U}^\intercal$ and $\textbf{f}^\prime = \mathbb{U}\textbf{f}$ to indicate the elements of the dynamics rotated by an orthogonal matrix $\mathbb{U}$, such that $\textbf{f}^\prime = \frac{1}{\sqrt{2}}\{1,1\}$.\\
This means that the complete correlation function is also rotationally invariant and depends only on five parameters:
\begin{equation}
    \rho(u,d| \mathbb{Q}_z, \gamma) = \rho_0(u,d| \mathbb{Q}_z) + \gamma \rho_1(u,d| \mathbb{Q}_z) = \rho(u,d|q^{\prime}_{11}, q^{\prime}_{12},q^{\prime}_{21},q^{\prime}_{22},\gamma) .
\end{equation}

\subsection{Fitting the 2x2-CSN model}
\begin{figure}[htbp]
    \centering
    \includegraphics[width=1.\textwidth]{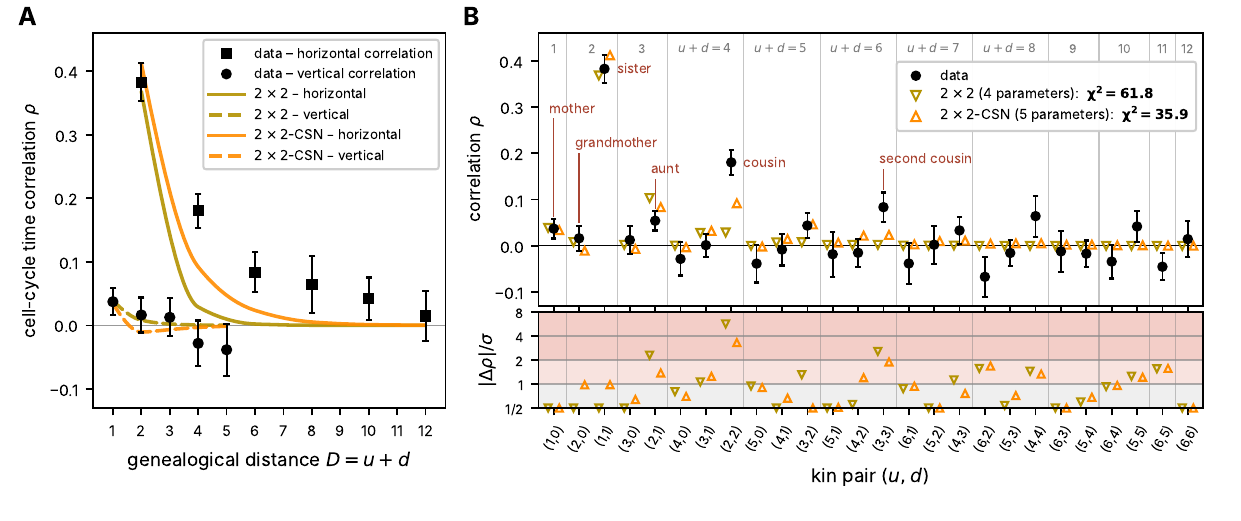}
    \caption{\textbf{The $2\times2$ and $2\times2$-CSN models.}
        Ochre (downward triangles):
        $2\times2$ model, i.e.\ a two-component linear inheritance with isotropic noise and the
        cycle time read from one component (4 independent parameters, $\chi^2=61.8$). Orange (upward triangles):
        $2\times2$-CSN model, with the noises of the two sisters correlated (5 parameters,
        $\chi^2=35.9$), as in Kuchen et al. \cite{kuchen2020hidden}. The sister correlation improves the fit considerably, but in two
        dimensions horizontal correlations still decay too fast once the vertical ones are kept
        small: the cousin correlation is missed by $5.7\sigma$ by the $2\times2$ model and by
        $3.3\sigma$ by the $2\times2$-CSN.
        \textbf{(A)} Horizontal and vertical correlations versus genealogical distance $D$.
        \textbf{(B)} All 26 kin pairs, with residuals in units of $\sigma$.}
    \label{fig: 2x2 fit}
\end{figure}

The 2x2-CSN model is fitted following exactly the procedure described for the 2x2 standard model: same cost function, same choice $f_1^2 = 1/2$ and unit noise covariance, same way of calculating the stationary covariance matrix and same penalty enforcing $\mathcal{R}(\mathbb{Q}) < 1$. The only difference is the additional parameter $\gamma$, which brings the number of free parameters to 
five, $(q_{11}, q_{12}, q_{21}, q_{22}, \gamma)$. The grid of initial conditions is extended accordingly: each of the 20 starting matrices $\mathbb{Q}_0$ of the standard 2x2 fit is combined with $\gamma_0 \in \{-1, -0.5, 0, 0.5, 1\}$, for a total of 100 starting points.
Just like in the standard 2x2 case the runs starting from this grid end up in two formally distinct, but practically equal, points of the parameter space. It is in fact possible to move from one point to the other through a simple relabelling of the components $q_{11} \leftrightarrow q_{22}$, $q_{12} \leftrightarrow q_{21}$ and therefore they can be considered the same minimum as neither the correlation (or $\chi^2$) value, nor the physical interpretation of the parameters is affected.
As before, the best fit is the stable solution with the lowest $\chi^2$, and the obtained values for the parameters of one of the two equivalent minima are:

\[
\renewcommand{\arraystretch}{1.5}
\begin{array}{cc}
q_{11} = 0.1586 & \quad \quad q_{12} = -0.0465\\
q_{21} = -0.6511 & \quad \quad q_{22} = 0.3706\\
\multicolumn{2}{c}{\gamma = 0.2701}
\end{array}
\]
yielding a cost function value of $\chi^2 = 35.90$ (see Figure \ref{fig: 2x2 fit}).

\section{Random Matrix Theory}
\subsection{Advantages of the infinite-dimensional case}
In the infinite-dimensional version of the GLIM, the dimension $M$ of the factor vector $\mathbf{y}$, and hence of the inheritance matrix $\mathbb{Q}$, is sent to infinity. At first sight this limit seems 
impractical, since the number of parameters in $\mathbb{Q}$ grows as $M^2$. However, if $\mathbb{Q}$ is drawn from a suitable random matrix ensemble, random matrix theory shows that the average behaviour of the model is governed by only a handful of parameters, namely those that define the ensemble.

\subsubsection{From quadratic forms to normalised traces}
\label{sec: traces}
Indeed many of the observables we are interested in are in quadratic forms $\textbf{v}^\intercal \mathbb{X} \textbf{v}$, where $\mathbb{X}$ is built from products of $\mathbb{Q}$, $\mathbb{Q}^\intercal$ and the stationary covariance $\mathbb{C}$. We show that, for $M \gg 1$ and under some other relatively mild assumptions, they reduce to normalised traces of $\mathbb{X}$.\\

Let us imagine that both vector $\textbf{v}$ and matrix $\mathbb{X}$ are random, extracted from a joint probability distribution $P(\textbf{v}, \mathbb{X})$. The first assumption we make is that $\textbf{v}$ is statistically independent of $\mathbb{Q}$, and hence of $\mathbb{X}$, so that the joint distribution factorises:
\begin{equation}\label{eq: factorisation of probability}
    P(\textbf{v}, \mathbb{X}) = P(\textbf{v})\, P(\mathbb{X}).
\end{equation}
We further assume that the system as a whole has no privileged direction in factor space, which means that for every orthogonal transformation $\mathbb{S} \in O(M)$
\begin{equation}
    P(\textbf{v}, \mathbb{X}) = P(\mathbb{S}\textbf{v},\; \mathbb{S} \mathbb{X} \mathbb{S}^\intercal).
\end{equation}
This entails no loss of generality: since the correlation function is invariant under the same transformation (see (\ref{eq: rho invariance})), any distribution $P$ and its average over $O(M)$ yields identical statistics of $\rho(u,d)$.
This assumption, combined with (\ref{eq: factorisation of probability}),  implies that each factor is separately isotropic. That is because if we integrate over $\mathbb{X}$ we get
\begin{equation}
    P(\textbf{v}) = \int P(\textbf{v},\mathbb{X}) dX = \int P(\textbf{v})P(\mathbb{X}) d\mathbb{X} = \int P(\mathbb{S}\textbf{v})P(\mathbb{S}\mathbb{X}\mathbb{S}^\intercal) d\mathbb{X} = P(\mathbb{S}\textbf{v}),
\end{equation}
where we used the notion that the change of variables $\mathbb{X} \to \mathbb{S} \mathbb{X} \mathbb{S}^\intercal$ is a linear map of unit determinant in $\mathbb{X}$, and therefore has unit Jacobian.
Writing $\textbf{v}= |\textbf{v}|\, \hat n$ with 
$|\hat n| = 1$, the observable becomes
\begin{equation}
    \textbf{v}^\intercal \mathbb{X} \textbf{v} = |\textbf{v}|^2\; \hat n^\intercal \mathbb{X} \hat n .
\end{equation}
Since $P(\textbf{v})$ is isotropic, the direction $\hat n$ is uniformly distributed on the unit sphere $S^{M-1}$, and it is therefore sufficient to study $\hat n^\intercal \mathbb{X} \hat n$. 
The components of $\hat n$ are not independent, since they satisfy $\sum_i \hat n_i^2 = 1$. However, isotropy fixes their first two moments exactly,
\begin{equation}
    \langle \hat n_i \rangle = 0, \qquad 
    \langle \hat n_i \hat n_j \rangle = \frac{\delta_{ij}}{M},
\end{equation}
where these conditions comes from parity considerations and from simply taking the average of the constraint.
Furthermore for $M \gg 1$ the constraint becomes irrelevant: any finite set of components of $\hat n$ behaves as a set of independent random variables with zero mean and variance $1/M$.\\
Using these results and the independence of $\hat n$ and $\mathbb{X}$,
\begin{equation}
    \big\langle \hat n^{T} \mathbb{X} \hat n \big\rangle_{\hat n}
    = \sum_{i,j} \mathbb{X}_{ij}\, \langle \hat n_i \hat n_j \rangle
    = \frac{1}{M}\mathrm{Tr}\, \mathbb{X} .
\end{equation}
For $M \gg 1$, the fluctuations of $\hat n^\intercal \mathbb{X} \hat n$ around this value vanish, provided the spectrum of $\mathbb{X}$ is not dominated by a few eigenvalues. 
A single realisation therefore satisfies
\begin{equation}
    \textbf{v} ^\intercal \mathbb{X} \textbf{v} \simeq \frac{|\textbf{v}|^2}{M}\, \mathrm{Tr}\, \mathbb{X}.
\end{equation}

\subsubsection{Self-Averaging}\label{sec: self-averaging}
In the large-M limit many observables of interest are \emph{self-averaging}: their fluctuations across realisations of the random matrix vanish as $M$ grows. This is the case, in particular, for normalised traces of the form
\begin{equation}\label{eq: normalised trace}
    O(\mathbb{Q}_M) = \frac{1}{M}\,\mathrm{Tr}\, h(\mathbb{Q}_M),
\end{equation}
with $h$ a generic function, whose self-averaging property is a well-established result of random matrix theory for the
classical Gaussian ensembles. For the ensembles considered in this work we do not need to
rely on general results: we will show explicitly in Section ~\ref{sec: Self-Cross computation}
that, for $h$ a polynomial in $\mathbb{Q}$ and $\mathbb{Q}^\intercal$, the variance of
(\ref{eq: normalised trace}) vanishes as $M^{-2}$, so for the moment we take this property
for granted. So for such observables we have
\begin{equation}
    \mathrm{Var}\big[O(\mathbb{Q}_M)\big]
    = \mathbf{E}\Big[\big(O(\mathbb{Q}_M) - \mathbf{E}[O(\mathbb{Q}_M)]\big)^2\Big]
    \xrightarrow[M \to \infty]{} 0 ,
\end{equation}
and through Chebyshev's inequality,
\begin{equation}
    P\Big(\big|O(\mathbb{Q}_M) - \mathbf{E}[O(\mathbb{Q}_M)]\big| > \epsilon\Big)
    \leq \frac{\mathrm{Var}\big[O(\mathbb{Q}_M)\big]}{\epsilon^2},
\end{equation}
then implies that, for any $\epsilon > 0$, the probability of a deviation larger than $\epsilon$ vanishes as $M \to \infty$. In other words, for $M \gg 1$ a single realisation of the model is, with high probability, representative of the ensemble average:
\begin{equation}
    O(\mathbb{Q}_M) \simeq \mathbf{E}\big[O(\mathbb{Q}_M)\big].
\end{equation}
This allows us to compute observables as averages over the ensemble, rather than for a specific realisation of $\mathbb{Q}$.

\subsubsection{Effect on correlation functions: \textbf{f} drops out of the equation}
The results of the previous sections, obtained for $M \to \infty$, can be used to simplify the correlation function of the GLIM,
\begin{equation}
    \rho(u,d) = \frac{\mathbf{f}^\intercal \mathbb{X}_{u,d}\,\mathbf{f}}
                     {\mathbf{f}^\intercal \mathbb{X}_{0,0}\,\mathbf{f}},
    \qquad \mathbb{X}_{u,d} = \mathbb{Q}^{u}\,\mathbb{C}\,(\mathbb{Q}^\intercal)^{d}.
\end{equation}
Since the same vector $\mathbf{f}$ appears in the numerator and in the denominator, its norm cancels out, and we can set $|\mathbf{f}| = 1$ without loss of generality. 
The results of Section~\ref{sec: traces} then state that, under the assumptions discussed there, each quadratic form concentrates around the normalised trace of the corresponding operator. Since the denominator is bounded away from zero, 
$\frac{1}{M}\mathrm{Tr}\,\mathbb{C} \geq \frac{\lambda^2}{M}\mathrm{Tr}\,\mathbb{I} > 0$ (this is true because $\mathbb{C} - \lambda^2\mathbb{I} = \mathbb{Q}\mathbb{C}\mathbb{Q}^\intercal$ is a quadratic form and therefore positive semi-definite), the same holds for their ratio:
\begin{equation}\label{eq: correlation with traces}
    \rho(u,d) \simeq 
    \frac{\langle \mathbf{f}^\intercal \mathbb{X}_{u,d}\,\mathbf{f}\rangle_{\mathbf{f}}}
         {\langle \mathbf{f}^\intercal \mathbb{X}_{0,0}\,\mathbf{f}\rangle_{\mathbf{f}}}
    = \frac{\frac{1}{M}\mathrm{Tr}\big[\mathbb{Q}^{u}\,\mathbb{C}\,
            (\mathbb{Q}^\intercal)^{d}\big]}
           {\frac{1}{M}\mathrm{Tr}\,\mathbb{C}} .
\end{equation}
This holds for any given realisation of $\mathbb{Q}$ whose spectrum is not dominated by a few eigenvalues. Moreover, since both traces are normalised traces of functions of $\mathbb{Q}$ and $\mathbb{Q}^\intercal$, the results 
of Section~\ref{sec: self-averaging} allow us to go one step further and replace them with their ensemble averages:
\begin{equation}\label{eq: correlation with averages}
    \rho(u,d) \simeq 
    \frac{\big\langle \frac{1}{M}\mathrm{Tr}\big[\mathbb{Q}^{u}\,\mathbb{C}\,
          (\mathbb{Q}^\intercal)^{d}\big]\big\rangle_{\mathbb{Q}}}
         {\big\langle \frac{1}{M}\mathrm{Tr}\,\mathbb{C}\big\rangle_{\mathbb{Q}}} .
\end{equation}
By substituting the Lyapunov solution in (\ref{eq: Lyapunov solution}) and assuming that $\lim_{M \to \infty}$ can pass through the infinite sum we can write
\begin{equation}\label{eq: correlation with averages with sums}
    \rho(u,d) \simeq 
    \frac{ \sum^{\infty}_{k=0}\big\langle\frac{1}{M}\mathrm{Tr}\big[\mathbb{Q}^{k+u}\,(\mathbb{Q}^\intercal)^{k + d}\big]\big\rangle_{\mathbb{Q}}}
         {\sum^{\infty}_{k=0}\big\langle \frac{1}{M}\mathrm{Tr}\,\big[\mathbb{Q}^{k}\,(\mathbb{Q}^\intercal)^{k}\big]\big\rangle_{\mathbb{Q}}} .
\end{equation}
This exchange is not proven here, but it is well motivated. Each term of the series is the normalised trace of a polynomial in $\mathbb{Q}$ and $\mathbb{Q}^\intercal$ and is therefore self-averaging, while, under the stability condition $\mathcal{R}(\mathbb{Q})<1$, the terms decay geometrically as $\mathcal{R}(\mathbb{Q})^{2k}$ (up to power-law corrections). The
series is thus dominated by its first terms, and the contribution of the tail, where the self-averaging estimates are less controlled, becomes negligible. We therefore assume that self-averaging extends to the whole series, an assumption that is confirmed by our numerical simulations.

\subsubsection{Effect on entropy production rate: $\sigma$ as a function of the correlations}
\label{bubu}
For the GLIM model we have already shown in Sec.\ref{sec:epr} that in the general case the entropy production rate per degree of freedom is given by
\begin{equation}
    \sigma = \frac{1}{\lambda^2 M}\mathrm{Tr}\left[\mathbb{Q}(\mathbb{C}\mathbb{Q}^\intercal - \mathbb{Q}\mathbb{C})\right].
\end{equation}
In the $M \rightarrow \infty$ limit we get 
\begin{equation}
    \sigma = \frac{1}{\lambda^2 M}\left[\mathrm{Tr}(\mathbb{Q}\mathbb{C}\mathbb{Q}^\intercal) - \mathrm{Tr}(\mathbb{Q}^2\mathbb{C})\right] = \frac{\mathrm{Tr}\mathbb{C}}{\lambda^2 M }\left[\rho_H(2) - \rho_V(2)\right],
\end{equation}
where we used (\ref{eq: correlation with traces}) to reconstruct the expressions for the correlations
$\rho_H(2) = \rho(1,1) $ and $\rho_V(2) = \rho(2,0)$. 
It is easy to see that, thanks to (\ref{eq: Lyapunov equation}) and (\ref{eq: correlation with traces}), we have
\begin{equation}
    \frac{M\lambda^2}{\mathrm{Tr}\mathbb{C}} =\frac{\mathrm{Tr}\mathbb{C} - \mathrm{Tr}(\mathbb{Q}\mathbb{C}\mathbb{Q}^\intercal)}{\mathrm{Tr}\mathbb{C}} = 1 - \rho_H(2).
\end{equation}
 Therefore we finally get,
\begin{equation}
    \sigma = \frac{\rho_H(2) - \rho_V(2)}{1 - \rho_H(2)} \ ,
    \label{eq:eprlast}
\end{equation}
which is the expression appearing in the main text, and anticipated in Sec.~\ref{sec:epr}. As already noticed, given that $\sigma\ge 0$ by construction  (it is a Kullback-Leibler divergence)
Eq.~\eqref{eq:eprlast}  tells us that $\rho_H(2) \geq \rho_V(2)$. Specifically, $\rho_H(2) = \rho_V(2)$ if and only if the process is reversible and $\sigma=0$. As soon as irreversibility kicks in, we get $\rho_H(2) > \rho_V(2)$ strictly.\\

\subsection{The Self-Cross ensemble}
In this model our choice for the inheritance matrix is
\begin{equation}
        \mathbb{Q} = q_{\mathrm{self}}~\mathbb{I} + q_{\mathrm{cross}}~\mathbb{K},\quad \quad \quad \mathbb{K} = \sqrt{\frac{1+r}{2}}\mathbb{S} +  \sqrt{\frac{1-r}{2}}\mathbb{A},
\end{equation}
where $\mathbb{I}$ is the identity matrix, and $\mathbb{S}$ and $\mathbb{A}$ are symmetric and antisymmetric Gaussian random matrices respectively, with zero mean and variance $1/M$ for all off diagonal entries (the diagonal entries of $\mathbb{S}$ have variance $2/M$ since $\mathbb{S}\in GOE$ and those of $\mathbb{A}$ are identically zero). The matrix $\mathbb{K}$ therefore belongs to the so-called elliptic Ginibre ensemble. 
In order to perform most computations it is useful to rewrite the parameters of the model as follows:
\begin{equation}
        \mathbb{Q} = q\left(\alpha~\mathbb{I} + \mathbb{K}\right),
\end{equation}
so that $q = q_{\mathrm{cross}}$ and $\alpha = q_{\mathrm{self}}/q_{\mathrm{cross}}$. In this way,  the model is specified by $\{q, \alpha, r\}$.

\subsubsection{Spectral radius of a Self-Cross matrix}
Stationarity requires the spectral radius $\mathcal{R}(\mathbb{Q})$ to be 
smaller than one. Since $\mathcal{R}(\mathbb{Q}) = 
q\,\mathcal{R}(\alpha\mathbb{I} + \mathbb{K})$, we focus on the matrix 
$\alpha\mathbb{I} + \mathbb{K}$. For $M \to \infty$, the eigenvalues of the elliptic Ginibre matrix 
$\mathbb{K}$ are uniformly distributed inside an ellipse in the complex 
plane~\cite{girko1986elliptic, sommers1988spectrum}, and the spectral 
radius converges to the farthest point of its boundary~\cite{orourke2014low}. Said boundary can be parametrised as
\begin{equation}
    \begin{cases}
        x(\theta) = (1+r)\cos\theta,\\
        y(\theta) = (1-r)\sin\theta.
    \end{cases}
\end{equation}
The term $\alpha\mathbb{I}$ shifts the ellipse by $\alpha$ along the real axis. Since the ellipse is symmetric under $z \to -z$, the spectral radius depends only on $|\alpha|$. Let us derive explicitly the spectral radius in the case $\alpha \geq 0$. The point of the support farthest from the origin lies on its boundary, 
\begin{equation}
    z(\theta) = \alpha + (1+r)\cos\theta + i\,(1-r)\sin\theta ,
\end{equation}
so the spectral radius is found by maximising
\begin{equation}
    |z|^2 = \alpha^2 + (1-r)^2 + 2\alpha(1+r)\,c + 4r\,c^2
\end{equation}
over $c = \cos\theta \in [-1,1]$. Two cases arise:
\begin{enumerate}
    \item $\boldsymbol{r \geq 0}$. $|z|^2$ is a convex parabola in $c$, and 
    for $\alpha \geq 0$ its maximum on $[-1,1]$ is reached at $c = 1$, 
    giving $\mathcal{R}(\mathbb{Q}) = q\,(\alpha + 1 + r)$.
    \item $\boldsymbol{r < 0}$. $|z|^2$ is a concave parabola with vertex 
    at $c^* = \frac{\alpha(1+r)}{4|r|} \geq 0$. If $c^* \geq 1$, the 
    maximum is again at $c=1$ and $\mathcal{R}(\mathbb{Q}) = 
    q\,(\alpha + 1 + r)$. If $c^* < 1$, the maximum is at the vertex, and $  \mathcal{R}(\mathbb{Q}) = q\sqrt{\alpha^2 + (1-r)^2 + (\alpha^2(1+r)^2)/(4|r|)}$.
 \end{enumerate}
 Following a similar derivation for $\alpha<0$, one finds the same results but with $-\alpha$ instead of $\alpha$. Overall, the result is therefore 
    \begin{align}
    \mathcal{R}(\mathbb{Q}) & =  q\,(|\alpha | + 1 + r) \quad\quad\quad\quad\quad\quad\quad\quad\quad\quad\quad\quad r\geq 0 \nonumber \\[0.5em]
    \mathcal{R}(\mathbb{Q}) & =  q\,(|\alpha | + 1 + r) \quad\quad\quad\quad\quad\quad\quad\quad\quad\quad\quad\quad r< 0, \quad\frac{|\alpha |(1+r)}{4|r|} \geq 1\nonumber \\
        \mathcal{R}(\mathbb{Q}) &= q\sqrt{\alpha^2  + (1-r)^2 + \frac{\alpha^2(1+r)^2}{4|r|}} \quad\quad\quad\quad\quad r< 0, \quad\frac{|\alpha |(1+r)}{4|r|} < 1
    \end{align}
 In particular, for $r = 0$ the spectral radius is
\begin{equation}
    \mathcal{R}(\mathbb{Q}) = q\,(|\alpha| + 1) = 
    |q_{\mathrm{self}}| + q_{\mathrm{cross}} ,
\end{equation}
where in the last step we switched back to the original parameters of the model.

\subsubsection{Computing the Self-Cross correlation function}\label{sec: Self-Cross computation}

The derivation of the exact correlation function presented in this section was carried out
with the assistance of the AI model Claude Opus 5.5 (Anthropic). All the steps of the derivation
have been independently redone and checked by the authors, and the final expression has
been verified against direct numerical solutions.\\

In order to compute the correlation function in (\ref{eq: correlation with averages with sums}) for the Self-Cross model, we need to calculate the normalised trace moments of a generic mixed \emph{word} $W$ (i.e. a sequence) of $\mathbb{Q}$ and $\mathbb{Q}^\intercal$
\begin{equation}
    \mu = \frac{1}{M}\langle \mathrm{Tr}(W\left(\mathbb{Q},\mathbb{Q}^\intercal\right))\rangle.
\end{equation}
Given the shape of the Self-Cross inheritance matrix, it is useful to compute this same quantity for the sole elliptic part $\mathbb{K}$ first. Let us adopt the following notation:
\begin{equation}
    \begin{cases}
        \mathbb{K} = \mathbb{K}^{(+)}\\
        \mathbb{K}^\intercal = \mathbb{K}^{(-)},
    \end{cases}
\end{equation}
so that $\theta = (\theta_1,\theta_2...)$ with $\theta_r = \{+,-\}$ represent a specific word. 
Also we define as $P_2(n)$ the set of all possible pair partitions in a dataset of length $n$ and as $NC_2(n)$ the set of all non-crossing pairings on the same set.

For the time being we shall keep $M$ finite and compute the moment for a generic word $\theta$ of length $n$ as
\begin{equation}\label{eq: elliptic moment 1}
    m_M(\theta) =  \frac{1}{M}\sum_{i_1,...,i_n} \sum_{\pi \in P_2(n)} \prod_{(r,s) \in \pi}\left\langle \left(\mathbb{K}^{\theta_r}\right)_{i_r,i_{r+1}} \left(\mathbb{K}^{\theta_s}\right)_{i_s,i_{s+1}}\right\rangle,
\end{equation}
where we used Wick's theorem for Gaussian variables to separate the word into a product of pair averages~\cite{wick1950evaluation}. In particular, if $n$ is odd no complete pairing exists, and the result vanishes.
For Ginibre elliptic matrices we have
\begin{equation}\label{eq: elliptic momenta 2}
    \langle \mathbb{K}^{(\alpha)}_{ij}\mathbb{K}^{(\beta)}_{kl}\rangle = \frac{1}{M}(c_{\alpha \beta}\delta_{il}\delta_{jk} + c^{\prime}_{\alpha \beta}\delta_{ik}\delta_{jl})
\end{equation}
where
\[
\renewcommand{\arraystretch}{1.5}
\begin{array}{cc}
    c_{++} = c_{--} = r & \quad \quad c^{\prime}_{++} = c^{\prime}_{--} = 1\\
    c_{+-} = c_{-+} = 1 & \quad \quad c^{\prime}_{+-} = c^{\prime}_{-+} = r
\end{array}
\]
where $r$ is one of the parameters of our Self-Cross model. The first term in (\ref{eq: elliptic momenta 2}) is called a \emph{untwisted ribbon} as opposed to the second term which is indicated as a \emph{twisted} one.
This means in (\ref{eq: elliptic moment 1}) we have a product of $n/2$ binomials which we can develop into a sum of all possible twisted (T)/untwisted (U) combinations. 
A specific realisation of a combination is referred to as $\sigma = \{U,T,T,U....\}$. This yields
\begin{equation}\label{eq: elliptic moment 2}
    m_M(\theta) =  M^{-1-n/2}\sum_{\pi \in P_2(n)} \sum_{\sigma} w(\pi, \sigma) N(\pi,\sigma),
\end{equation}
where $N(\pi, \sigma)$ is the number of paths $(i_1,...i_n) \in\{1,...M\}^n$ which satisfy the constraints of the specific pair partition $\pi$ and combination $\sigma$, while $w(\pi, \sigma)$ is the product of all the relative coefficients $c$ and $c^{\prime}$.
It is easy to see that $N(\pi,\sigma)$ depends on the number of equivalence classes of the indices $F(\pi, \sigma)$ as $N(\pi,\sigma) = M^{F(\pi, \sigma)}$. For the normalised moments this means
\begin{equation}\label{eq: elliptic moment 3}
    m_M(\theta) = \sum_{\pi \in P_2(n)} \sum_{\sigma} w(\pi, \sigma) M^{F(\pi,\sigma)-1-n/2}.
\end{equation}
This result is exact for every word $\theta$ of length $n$.\\

The number of equivalence classes $F(\pi,\sigma)$ depends only on the pairing $\pi$ and on the choice $\sigma$ of twisted and untwisted contractions, and not on the weights $c$ and $c'$: the counting is therefore the same as for real symmetric Gaussian matrices, for
which each term of the Wick expansion corresponds to gluing the sides of an $n$-gon into a closed, possibly non-orientable surface, with twisted contractions corresponding to
twisted ribbons, and with one vertex, $n/2$ edges and $F(\pi,\sigma)$ faces
\cite{goulden1997maps}. Such a surface is orientable if and only if $\sigma=\textbf{U}$, and its Euler characteristic $\chi = 1-\frac{n}{2}+F(\pi,\sigma)$
satisfies $\chi\le 2$, with equality if and only if the surface is a sphere; for a single vertex this happens if and only if $\pi\in NC_2(n)$ and $\sigma=\textbf{U}$
\cite{mingo2017free}. Hence $F(\pi,\sigma)\le \frac{n}{2}+1$, with equality if and only
if $\pi\in NC_2(n)$ and $\sigma=\textbf{U}$.
This allows us to take the large $M$ limit of the moments 
\begin{equation}\label{eq: elliptic moments 3}
    m_M(\theta) \xrightarrow{M\to\infty} m(\theta) = \sum_{\pi \in NC_2(n)} \prod_{(r,s)\in \pi} c_{\theta_r\theta_s}
\end{equation}
where we used the fact that for every other $\pi$ and $\sigma$ we have $w(\pi, \sigma)/M^p \rightarrow 0$ since $p\geq 1$ and $|w(\pi,\sigma)| \leq 1$. This limit holds not only on average: the normalised traces are also self-averaging.
Consider two words $w_1$ and $w_2$ of lengths $n_1$ and $n_2$ (for the variance,
$w_1=w_2=w$). Applying Wick's theorem to the product of the two traces, the pairings that do not connect the two words reproduce exactly the product of their averages, so the covariance
only receives contributions from the pairings connecting them. Each such term carries the prefactor $M^{-2-(n_1+n_2)/2}$, from the normalisation of the two traces and from the
$(n_1+n_2)/2$ pairs, and corresponds to a connected surface with two vertices, $(n_1+n_2)/2$ edges and $F(\pi,\sigma)$ faces, whose Euler characteristic
$\chi = 2-\frac{n_1+n_2}{2}+F(\pi,\sigma)\le 2$ gives $F(\pi,\sigma)\le\frac{n_1+n_2}{2}$. Every connected term is therefore at most of order $M^{-2}$, and
\begin{equation}
    \mathrm{Cov}\left[\frac{1}{M}\mathrm{Tr}\,w_1,\frac{1}{M}\mathrm{Tr}\,w_2\right] = O\!\left(M^{-2}\right),
\end{equation}
so that the fluctuations around the mean are of order $1/M$ and vanish for $M\to\infty$.
The same property holds for words in $\mathbb{Q}$ and $\mathbb{Q}^\intercal$: since $\alpha\mathbb{I}$ commutes with every matrix, a word of length $n$ in $\mathbb{Q}$ and
$\mathbb{Q}^\intercal$ is a linear combination of $2^n$ words in $\mathbb{K}$ and $\mathbb{K}^\intercal$
with deterministic coefficients, so its normalised trace also has fluctuations of order $1/M$.\\

Up to now we have considered completely generic words for the normalised moments, but the truth is we are only really interested in words such as $\theta = \{\theta_1,...\theta_m, \theta_{m+1},...\theta_{m+n}\}$ with $\theta_i = (+)$ for $1\leq i\leq m$ and $\theta_i = (-)$ for the remaining ones (see \ref{eq: correlation with averages with sums}).
In such words the mixed pairs $c_{+-}=c_{-+} = 1$ are nested to avoid any crossings since $\pi \in NC_2(n)$. Also the internal pairs $c_{++}=c_{--} = r$ never cross the edges of the mixed pairs, meaning that within the bigger $(+)$ and $(-)$ blocks of the word $\theta$, we will get smaller blocks confined by the edges of a mixed pair. 
The number of sub-blocks is therefore determined by the total number of mixed pairs $k$ in a specific pair partition $\pi$.\\
If we define the normalised moment of such a word as $\mu_{m,n}$ we can say that 
\begin{equation}\label{eq: elliptic moments final}
    \mu_{m,n} = \sum_{k\geq 0} \sum_{p_0,...,p_k} \sum_{q_0,...,q_k}\left(\prod^k_{i=0} C_{p_i} r^{p_i}\right) \left(\prod^k_{i=0} C_{q_i} r^{q_i}\right)
\end{equation}
where $p_i$ and $q_i$ are the number of pairs relative to each of the $k+1$ sub-blocks of the bigger $(+)$ and $(-)$ blocks respectively, and where we used the fact that the number of non-crossing pair partitons in a set elements of size $2p$ is given by the Catalan numbers $|NC_2(2p)| = C_p = \binom{2p}{p}/(p+1)$.
Of course the indices must satisfy $k + 2\sum_i p_i = m$ and $k + 2\sum_i q_i = n$ because the number of elements in each bigger block is fixed.\\

Let us introduce two new quantities:
\begin{enumerate}
    \item The resolvent function $g_0(z) = \sum_{p\geq 0} C_p r^p ~ z^{-2p-1}$. This function has 3 properties which can be promptly demonstrated if we consider $|z| \geq 3$:
         \begin{itemize}
            \item The series is convergent and therefore $|g_0(z)|<1$ remains finite.
            \item The function is never zero, meaning $|g_0(z)| > 0$.
            \item Through the properties of the Catalan numbers and their generating function one can easily show that
            \begin{equation}\label{eq: iterative eq resolvent function}
                z = \frac{1}{g_0(z)} + r~g_0(z)
            \end{equation}
         \end{itemize}
    \item The two-point resolvent function of the elliptic moments
            \begin{equation}\label{eq: two point elliptic resolvent}
                H_0(z,w) = \sum_{m,n\geq 0}\mu_{m,n}z^{-m-1}w^{-n-1}.
            \end{equation}
            This quantity is also finite in $|z|,|w|\geq 3$ because the series is convergent. This is easily seen once we notice that, from (\ref{eq: elliptic moments 3}), we get $|\mu_{m,n}| \leq |NC_2(m+n)| = C_{(m+n)/2}\leq 2^{m+n}$.
            Now we can substitute (\ref{eq: elliptic moments final}) in (\ref{eq: two point elliptic resolvent}), and notice that summing over $m$ and $n$ with the constraints over the $p_i$ and $q_i$ is equivalent to removing both the sum and the constraints.
            This allows us to completely decouple the sum in the $p_i$ and the sum in the $q_i$, and we get
            \begin{equation}\label{eq: two point elliptic resolvent 2}
                H_0(z,w) = \sum_{k\geq 0} \left[z^{-1-k}\prod^k_{l=0}\left(\sum_{p\geq 0} C_{p} r^{p}z^{-2p}\right)\right] \left[w^{-1-k}\prod^k_{l^{\prime}=0}\left(\sum_{q\geq 0} C_{q} r^{q}z^{-2q}\right)\right] = \sum_{k\geq 0} [g_0(z)g_0(w)]^{k+1}
            \end{equation}
\end{enumerate}

Up to now we have only considered the elliptic matrix $\mathbb{K}$, but what we really need to compute the correlation function are the moments of the inheritance matrix $\mathbb{Q}$, which are
\begin{equation}\label{eq: total moments 1}
    P(m,n) = \lim_{M \to \infty}\frac{1}{M}\langle \mathrm{Tr}(\mathbb{Q}^m (\mathbb{Q}^\intercal)^m)\rangle.
\end{equation}
Fortunately these moments can be written as a function of the purely elliptic ones, since
\begin{equation}
    \begin{cases}
        \mathbb{Q}^m = q^m(\alpha\mathbb{I} + \mathbb{K})^m = q^m\sum^m_{a=0}\binom{m}{a}\alpha^{m-a}\mathbb{K}^a\\[1.5ex]
        (\mathbb{Q}^\intercal)^m = q^n(\alpha\mathbb{I} + \mathbb{K}^\intercal)^n = q^n\sum^n_{b=0}\binom{n}{b}\alpha^{n-b}\mathbb{K}^b,
    \end{cases}
\end{equation}
and substituting in (\ref{eq: total moments 1}) and using the linearity of the trace we get
\begin{equation}\label{eq: total moments 2}
    P(m,n) = q^{m+n}\sum^m_{a=0}\sum^n_{b=0}\binom{m}{a}\binom{n}{b}\alpha^{m+n-a-b}\mu_{a,b}.
\end{equation}
Now that we have the moments for the inheritance matrix we can also define the two-point resolvent function for $\mathbb{Q}$ just as we did with $\mathbb{K}$:
\begin{equation}\label{eq: two point total resolvent}
    H(z,w) = \sum_{m,n\geq 0}P(m,n)z^{-m-1}w^{-n-1}.
\end{equation}
By substituting (\ref{eq: total moments 2}) in (\ref{eq: two point total resolvent}) and exchanging the sums, through a couple of lines of algebra, we get
\begin{equation}
    H(z,w) = q^{m+n}\sum_{a,b} (z-\alpha)^{-a-1}(w-\alpha)^{-b-1}\mu_{a,b} = q^{m+n}H_0(z-\alpha, w-\alpha),
\end{equation}
which means that the two-point resolvent function of the complete inheritance matrix is equal to the translated two-point elliptic resolvent function, and that it remains finite for $|z| \geq R_0 = |\alpha| + 3$. 
Also if we define the single point resolvent function of the inheritance matrix as $g(z) = g_0(z-\alpha)$, we can write 
\begin{equation}\label{eq: two point total resolvent 2}
    H(z,w) = q^{m+n}\sum_{k\geq 0} [g(z)g(w)]^{k+1},
\end{equation} 
which is the same form as in (\ref{eq: two point elliptic resolvent 2}).
It is easy to see from (\ref{eq: iterative eq resolvent function}) that this new resolvent function satisfies
\begin{equation}\label{eq: iterative equation for g}
    z = \alpha + \frac{1}{g(z)} + r~g(z).
\end{equation}
For the next step we are going to perform a double closed integral on $H(z,w)$ over the curve $\Gamma$, where $\Gamma$ is the circle of radius $R_0$ centered at the origin, oriented counterclockwise. We get that
\begin{equation}
    \frac{1}{(2\pi i)^2}\oint_{\Gamma}\oint_{\Gamma}z^m w^n H(z,w)dzdw = \sum_{m^\prime, n^\prime} P(m^\prime, n^\prime) \left(\frac{1}{2\pi i}\oint_{\Gamma} z^{m-m^\prime-1}dz\right)\left(\frac{1}{2\pi i}\oint_{\Gamma}  w^{n-n^\prime-1}dw\right) = P(m,n)
\end{equation}
where we substituted (\ref{eq: two point total resolvent}) and we used the fact that $\oint_{\Gamma} z^{N-1}dz = 2\pi i ~\delta_{N,0}$. Through this integration we obtained a new expression for the moments of the inheritance matrix $P(m,n)$ which we can now use to go forward. We have
\begin{equation}
    P(m,n) = \frac{1}{(2\pi i)^2}\oint_{\Gamma}\oint_{\Gamma}z^m w^n H(z,w)dzdw = q^{m+n}\sum_{k\geq 0}\left(\frac{1}{2\pi i}\oint_\Gamma g(z)^{k+1}z^m dz\right)\left(\frac{1}{2\pi i}\oint_\Gamma g(w)^{k+1}w^n dw\right),
\end{equation}
where in the last passage we substituted (\ref{eq: two point total resolvent 2}) and then separated the integrals in $z$ and $w$. If we now define the integral functions as
\begin{equation}\label{eq: motzkin definition}
    a_k(m) = \frac{1}{2\pi i}\oint_\Gamma g(z)^{k+1}z^m dz,
\end{equation}
we can write the moments in the more compact form
\begin{equation}\label{eq: moments with motzkin}
    P(m,n) = q^{m+n}\sum_{k\geq 0} a_k(m)~a_k(n) = q^{m+n}~\boldsymbol{a(m)} \cdot \boldsymbol{a(n)}.
\end{equation}
This shows that whatever moment of the inheritance matrix can be written as the scalar product of two infinite dimensional vectors $\boldsymbol{a(n)} = (a_0(n), a_1(n), a_2(n), ...)$. Now we notice that the components of these new vectors present three distinct properties:
\begin{enumerate}
    \item Each component satisfies the iterative rule
        \begin{equation}\label{eq: Motzkin condition 1}
            a_k(m+1) = a_{k-1}(m)+ \alpha ~ a_{k}(m) + r ~ a_{k+1}(m),
        \end{equation}
        with $a_{-1}(m) = 0$ as a starting condition. To see this we just need to multiply both sides of (\ref{eq: iterative equation for g}) by the factor $z^m g(z)^{k+1}$, and then perform the usual closed integral $\frac{1}{2\pi i}\oint_\Gamma$.
    \item Every component except for the first one is zero if computed in zero, meaning 
        \begin{equation}\label{eq: Motzkin condition 2}
            a_k(0) = \delta_{k,0}\quad \quad \forall k\geq 0.
        \end{equation}
        To obtain this we notice that the closed integral of a generic function $f(z)$ with convergent Laurent expansion on the circle $f(z) = \sum_{n\geq 0} c_n z^{-n}$ is always equal to the coefficient $c_1$. Since $g_0(z)$ is already in the shape of a Laurent expansion by definition, we simply need to translate the expression to obtain $g(z) = g_0(z-\alpha)$ and then expand in powers of $1/z$ to get $g(z) =(1 + h(z))/z$,
        where $h(z)$ contains all other powers $(z^{-1}, z^{-2},...)$. In the case of $a_k(0)$ the integral is performed over
        \begin{equation}\label{eq: expansion for g^k+1}
            g^{k+1}(z) = \frac{1}{z^{k+1}}(1 + h(z))^{k+1} = \frac{1}{z^{k+1}}\left[1 + (k+1)h(z) + \binom{k+1}{2}h(z)^2 + ...\right],
        \end{equation}
        which means that the first coefficient of the Laurent expansion is $c_1 = \delta_{k,0}$, which gives us (\ref{eq: Motzkin condition 2}).
    \item Components $a_k(m)$ are zero if $m<k$. This one is easily derived substituting (\ref{eq: expansion for g^k+1}) in (\ref{eq: motzkin definition}), and using the fact that  $\oint_{\Gamma} z^{N-1}dz = 2\pi i ~\delta_{N,0}$.
\end{enumerate}
It is worth noting that the terms $a_k(m)$ have a known combinatorial interpretation: $a_k(m)$ is the weighted number of Motzkin path prefixes of length $m$ that start at height $0$ and end at height $k$, where up, 
horizontal and down steps carry weights $1$, $\alpha$ and $r$, respectively~\cite{flajolet1980combinatorial, sedgewick2009analytic}, and indicate a path of $m$ steps which starts from a height of zero and reaches a height $k$, without ever descending below zero.\\

Using these three properties we can make our notation more compact by defining the infinite dimensional, tridiagonal matrix
\[
\mathbb{T} =
\begin{pmatrix}
\alpha & r      & 0      & 0      & \cdots \\
1      & \alpha & r      & 0      & \cdots \\
0      & 1      & \alpha & r      & \ddots \\
0      & 0      & 1      & \alpha & \ddots \\
\vdots & \vdots & \ddots & \ddots & \ddots
\end{pmatrix}.
\]

The second property tells us that $\boldsymbol{a(0)} = \boldsymbol{e_0} = (1,0,0...)$, while the first property tells us that $\boldsymbol{a(m+1)} = \mathbb{T}\boldsymbol{a(m)} = \mathbb{T}^m \boldsymbol{e_0}$.
This allows us to rewrite the moments of the inheritance matrix in (\ref{eq: correlation with averages with sums}) as
\begin{equation}
    P(k+u, k+d) = q^{2k+u+d}\boldsymbol{a(k+u)}^\intercal ~ \boldsymbol{a(k+d)} = q^{2k+u+d}\left(\mathbb{T}^k\boldsymbol{a(u)}\right)^\intercal ~ \left(\mathbb{T}^k\boldsymbol{a(d)}\right) = q^{2k+u+d}\boldsymbol{a(u)}^\intercal (\mathbb{T}^k)^\intercal\mathbb{T}^k\boldsymbol{a(d)},
\end{equation}
and substituting back in the expression for the correlation function we get
\begin{equation}
    \rho(u,d) \simeq 
    \frac{ \sum^{\infty}_{k=0} P(k+u, k+d)}{\sum^{\infty}_{k=0}P(k,k)} = q^{u+d}\frac{ \boldsymbol{a(u)}^\intercal\left(\sum^{\infty}_{k=0} q^{2k}(\mathbb{T}^k)^\intercal\mathbb{T}^k\right)\boldsymbol{a(d)}}{\boldsymbol{a(0)}^\intercal\left(\sum^{\infty}_{k=0}q^{2k} (\mathbb{T}^k)^\intercal\mathbb{T}^k\right)\boldsymbol{a(0)}} = q^{u+d}\frac{ \boldsymbol{a(u)}^\intercal~\mathbb{W}~\boldsymbol{a(d)}}{\boldsymbol{a(0)}^\intercal~\mathbb{W}~\boldsymbol{a(0)}},
\end{equation}
where we defined $\mathbb{W} = \sum^{\infty}_{k=0} q^{2k}(\mathbb{T}^k)^\intercal\mathbb{T}^k$. It is worth noting that $\mathbb{W}$ has the shape of a Lyapunov solution, which means that it satisfies the Lyapunov discrete equation $\mathbb{W} = q^2\mathbb{T}^\intercal\mathbb{W}\mathbb{T} + \mathbb{I}$. It can be shown that $\mathcal{R}(\mathbb{Q}) = \mathcal{R}(q\mathbb{T})$, which means that this new Lyapunov equation is only solvable when the stationarity condition is satisfied. This yields a final expression for the correlation function of the Self-Cross model which is
\begin{equation}\label{eq: correlation self-cross}
    \rho(u,d) = q^{u+d}~\frac{\boldsymbol{a(u)}^\intercal~ \mathbb{W}~\boldsymbol{a(d)}}{\mathbb{W}_{00}}.
\end{equation}

The expression we derived is not a closed form in the strict sense, but it reduces the problem to a deterministic one that is very convenient to evaluate. All the dependence
on the Lyapunov series is contained in the matrix $\mathbb{W}$, which has to be computed only once for each set of parameters $(\alpha,r,q)$;
the correlation function at every distance $D_{ij}=(u,d)$ on the tree then follows from a single bilinear form, since $\boldsymbol{a}(m)$ has exactly $m+1$ non-zero components.
In practice $\mathbb{W}$ is obtained by truncating $\mathbb{T}$ to a finite dimension $J$ and solving the resulting Lyapunov equation with a standard solver. The truncation is
controlled as long as the stability condition $q\mathcal{R}(\mathbb{Q})<1$ holds: the neglected terms are then of order $[q\mathcal{R}(\mathbb{Q})]^{2J}$, so it suffices to choose $J\gg\max(u,d)$ and
$J\gg 1/|\ln(q\mathcal{R}(\mathbb{Q}))|$.

\subsubsection{Fitting the Self-Cross model}

The parameters $(\alpha, r, q)$ of the Self-Cross model are estimated by minimising the $\chi^2$ in (\ref{eq: BAM chi2}), with the same multi-start least-squares strategy used for the CSN and the GLIM.\\
Each normalised trace in (\ref{eq: correlation with averages with sums}) is computed exactly in the limit 
$M \to \infty$, both at the numerator and the denominator. The terms of both series decay as $\varrho^{2k}$, where $\varrho = q\,\mathcal{R}(\alpha, r)$ is the spectral radius  $\mathcal{R}(\mathbb{Q})$, so the process is stationary only for $\varrho < 1$. In practice, both series are truncated at the first $K$ such that $\varrho^{2K} < 10^{-14}$.

To impose the stability condition $\varrho < 1$ through simple bounds, the minimisation is performed in the variables $(\alpha, r, \varrho)$, with $\alpha, r \in [-1, 1]$ and $\varrho \in [10^{-3}, 0.999]$, starting from 
12 initial points. For each of these initial points the algorithm ends up in the same minimum. The best fit $(\hat\alpha, \hat r, \hat q)$ is then obtained from $\hat q = \hat\varrho / \mathcal{R}(\hat\alpha, \hat r)$.

The uncertainties on the best-fit parameters are estimated from the curvature of the $\chi^2$ at its minimum. Near the minimum, we approximate the model as linear in the parameters $\theta = (\alpha, r, q)$, so that 
the $\chi^2$ becomes a quadratic function of $\theta$. In this approximation the covariance matrix of the estimates is
\begin{equation}
    \mathrm{Cov}(\hat\theta) \simeq \left(J^\intercal J\right)^{-1},
    \qquad 
    J_{i a} = \frac{\partial}{\partial \theta_a}
    \left[\frac{\rho_{\mathrm{SC},i}(\theta) - \rho_i}{\sigma_i}\right]
    \bigg|_{\theta = \hat\theta},
\end{equation}
where $i$ runs over the fitted points $(u,d)$. The derivatives are evaluated numerically by finite differences, which are taken one-sided near the boundaries so as not to leave the stable region. The standard 
error of each parameter is the square root of the corresponding diagonal element of $\mathrm{Cov}(\hat\theta)$. Note that, although the minimisation is performed in the variables $(\alpha, r, \varrho)$, the 
uncertainties are computed directly on the physical parameters 
$(\alpha, r, q)$.\\
The inferred parameters are:
\[
\renewcommand{\arraystretch}{1.5}
\begin{array}{cc}
\alpha = 0.0505 \pm 0.0168 \\
r = 0.0036 \pm 0.0308\\
q = 0.6391 \pm 0.0162
\end{array}
\]

and propagating the standard error to the first set of parameters:

\[
\renewcommand{\arraystretch}{1.5}
\begin{array}{c}
q_{\mathrm{self}} = 0.0323 \pm 0.0108\\
r = 0.0036 \pm 0.0308\\
q_{\mathrm{cross}} = 0.6391 \pm 0.0162
\end{array}
\]

which yield a cost function value $\chi^2 = 15.67$.

\subsection{The Ginibre ensemble}
In the Ginibre ensemble we choose our inheritance matrix to be
\begin{equation}\label{eq: Ginibre matrix}
    \mathbb{Q} = q~\mathbb{N}, 
\end{equation}
where $\mathbb{N}$ is a matrix with Gaussian independent entries $n_{ij}$, such that $\langle n_{ij} \rangle = 0$ and $\langle n^2_{ij} \rangle = 1/M$.\\
Thanks to the results in (\ref{eq: correlation with averages with sums}) we can find the analytic expression for the correlation function by simply computing
\begin{equation}
    \lim_{M \to \infty} \frac{1}{M}\mathrm{Tr}\big[\mathbb{Q}^{m}\, (\mathbb{Q}^\intercal)^{n}\big] \simeq \left \langle\frac{1}{M}\mathrm{Tr}\big[\mathbb{Q}^{m}\, (\mathbb{Q}^\intercal)^{n}\big]\right\rangle
\end{equation}
and then substituting both at the numerator and denominator to get the final result. To find the values of the moments we can make use of one of the results we found in the previous section. 
Indeed the elliptic moments computed in (\ref{eq: elliptic moments final}) are a generalisation of the Gaussian moments we are trying to compute here.
The specific Gaussian case is recovered once we put the parameter $r=0$. The only non-zero terms of the sum in $k$ are the ones in which the exponents of $r$ are zero, and the constraints on the auxiliary variables $k + 2\sum_i p_i = m$ and $k + 2\sum_i q_i = n$ tell us that the only time this happens is when $k=m = n$.
In that case the moment becomes $\left(\prod^k_{i=0} C_{0} r^{0}\right) \left(\prod^k_{i=0} C_{0} r^{0}\right) = 1$.
So we get
\begin{equation}
    \mu^{(r=0)}_{m,n} = 
    \begin{cases}
        1 & \quad \quad m=n \\
        0 & \quad \quad m\neq n.
    \end{cases}
    \end{equation}

This means that for an inheritance matrix such as (\ref{eq: Ginibre matrix}), the normalised moments are
\begin{equation}
    \left \langle\frac{1}{M}\mathrm{Tr}\big[\mathbb{Q}^{m}\, (\mathbb{Q}^\intercal)^{n}\big]\right\rangle = q^{m+n}\delta_{m,n}.
\end{equation}
Now substituting back in (\ref{eq: correlation with averages with sums}) we get
\begin{equation}\label{eq: Ginibre correlation function}
    \rho(u,d) =\frac{ \sum^{\infty}_{k=0}q^{2k + u +d} \delta_{u,d}}
         {\sum^{\infty}_{k=0}q^{2k}}  = q^{u+d}\delta_{u,d}.
\end{equation}
This means that by choosing a Ginibre matrix as inheritance matrix one keeps an exponential correlation decay along the horizontal direction, but completely kills any correlation between cells at different generations (including the vertical correlation).

\subsection{Expansion of the Self-Cross model around the Ginibre case}

The analytical computations presented in this section were carried out with the
assistance of the AI model Claude (Anthropic). All the derivations, however, have been
independently redone and checked step by step by the author, and the final results have
been verified against numerical simulations.
\subsubsection{Expansion for $r\ll 1$}

In order to perform the expansion we first need to introduce some useful quantities:
\begin{enumerate}
    \item The Motzkin path generating function
            \begin{equation}
                A_j(t) = \sum_{m\geq 0} a_j(m)t^m,
            \end{equation}
            where $a_j(m)$ are the weighted Motzkin paths defined in (\ref{eq: motzkin definition}). Multiplying by $t^{m+1}$ and then summing over $m$ on both sides of (\ref{eq: Motzkin condition 1}) we get a recursive equation for $A_j$
            \begin{equation}\label{eq: iterative generating function Motzkin}
                A_j(t) - a_j(0) = t[A_{j-1}(t) + \alpha A_j(t) + rA_{j+1}(t)] \quad \quad \quad A_{-1} = 0,
            \end{equation}
            where we know that $a_j(0) = \delta_{j,0}$. 
            For $j\ge1$ the ansatz $A_j=A_0\,\nu^{\,j}$ requires 
            \begin{equation}\label{eq: nu e t link}
                t=\nu/(1+\alpha\nu+ r \nu^{2}),
            \end{equation}
            while the equation for $j=0$ gives $A_0=\nu/t$. This condition is quadratic in $\nu$ and has
            two roots: one vanishes as $\nu=t+O(t^{2})$ for $t\to0$, the other diverges as $1/(r t)$.
            Since a path needs at least $j$ steps to reach height $j$, $a_j(m)=0$ for $m<j$ (see section \ref{sec: Self-Cross computation}), so
            $A_j(t)=O(t^{\,j})$; this selects the vanishing root,
            \begin{equation}
            \nu(t)=\frac{2t}{(1-\alpha t)+\sqrt{(1-\alpha t)^{2}-4r t^{2}}}.
            \end{equation}
            The resulting solution is unique, since the system for the $A_j$ fixes their coefficients
            order by order in $t$ (it is equivalent to the recursion for the $a_j(m)$). Hence
            \begin{equation}
            A_j(t)=\frac{\nu(t)^{\,j+1}}{t}.
            \end{equation}
    \item The generating function for the Catalan numbers
                \begin{equation}\label{eq: generating Catalan}
                    c(x) = \sum_{p\geq 0} C_px^p
                \end{equation}
                which is absolutely convergent for $|x|<1/4$. Using the combinatorial properties of Catalan numbers it is easy to prove that 
                \begin{equation}\label{eq: generating Catalan relation}
                    c(x) = 1 + xc(x)^2.
                \end{equation}
\end{enumerate}

Once we have these tools at our disposal we can define the generating function of the moments
\begin{equation}
        \Phi(X,Y) = \sum_{m,n} P(m,n) X^m Y^n
\end{equation}
where the moments $P(m,n)$ are the ones defined in (\ref{eq: total moments 1}), but for the matrix $\mathbb{Q}/q$.
Now substituting the more compact form (\ref{eq: moments with motzkin}) for the moments and then swapping the sums we get
\begin{equation}\label{eq: moment generator}
        \Phi(X,Y) = \sum_j A_j(X)A_j(Y) = \sum_j\frac{\nu^{j+1}(X)}{X}\frac{\nu^{j+1}(Y)}{Y} = \frac{s_X s_Y}{1 - s_Xs_YXY},
\end{equation}
where we defined $s_X=\nu(X)/X$. Since $\|\mathbb{T}\|=\mathcal{R}(\mathbb{Q})/q$ (see Section \ref{sec: Self-Cross computation}), the series $\sum_j A_j(X)A_j(Y)$ converges absolutely for $|X|,|Y|<q/\mathcal{R}(\mathbb{Q})$, which
implies $|\nu_X\nu_Y|<1$; in particular, the geometric series can be summed on $|X|=|Y|=q$, where $\Phi$ is evaluated below, whenever $\mathcal{R}(\mathbb{Q})<1$. From (\ref{eq: nu e t link}) new variables $s_t = s(t)$ satisfy the equation
\begin{equation}
        s(t) = 1 + \alpha t ~ s(t) + r t^2s(t)^2 = s_0(t)\left(1 + rt^2 s(t)^2\right),
\end{equation}
where we defined $s_0(t) = 1/(1-\alpha t)$. Now, if we define $\hat s = s(t)/s_0(t)$, we notice, thanks to (\ref{eq: generating Catalan relation}), that $\hat s = 1 + rt^2s_0^2\hat s^2 = c(rt^2s_0^2)$, where $c(x)$ is the generating function for the Catalan numbers in (\ref{eq: generating Catalan}).
This means we automatically have the expansion in the parameter $r$ for the variable $s(t)$:
\begin{equation}
    s(t) = s_0(t)~ c(rt^2s_0^2) = s_0(t)~ \sum_{p\geq 0}C_p(rt^2s_0^2)^p = s_0(t)\left[1 + \frac{rt^2}{(1-\alpha t)^2} + \frac{2r^2t^4}{(1-\alpha t)^4 }+ ...\right].
\end{equation}
This allows us to expand the generating function of the moments to the first order in $r$. Let us first expand $s_Xs_Y$ using this last result:
\begin{equation}
    s_Xs_Y \simeq s_0(X)s_0(Y)\left[1 + r(X^2s^2_0(X) + Y^2s^2_0(Y))\right] = \mathfrak{p}(1 + r\epsilon),
\end{equation}
where we defined the two auxiliary variables $\mathfrak{p}$ and $\epsilon$ to make the notation more compact.
Substituting this in (\ref{eq: moment generator}) we get
\begin{equation}
    \Phi(X,Y) \simeq \frac{\mathfrak{p}(1 + r\epsilon)}{1 - XY\mathfrak{p}(1 + r\epsilon)}.
\end{equation}
Expanding further the denominator and keeping only the first order terms in $r$ we get
\begin{equation}\label{eq: expanded generative function}
    \Phi(X,Y) \simeq \Phi^{(0)}(X,Y) + r~\Phi^{(1)}(X,Y),
\end{equation}
where 
\begin{equation}\label{eq: pieces of Phi}
    \begin{cases}
        \displaystyle
        \Phi^{(0)}(X,Y) =
        \frac{\mathfrak{p}}{1-XY\mathfrak{p}}
        =
        \frac{1}{(1-\alpha X)(1-\alpha Y) - XY}
        \\[8pt]
        \displaystyle
        \Phi^{(1)}(X,Y) =
        \Phi^{(0)}(X,Y)^2 \frac{\epsilon}{\mathfrak{p}} = 
        \Phi^{(0)}(X,Y)^2
        \left[
        \frac{X^2(1-\alpha Y)}{1-\alpha X}
        +
        \frac{Y^2(1-\alpha X)}{1-\alpha Y}
        \right].
    \end{cases}
\end{equation}
Now we compute the generating function $\Phi$ in $(X,Y) \rightarrow (X,z/X)$. Since everything is symmetric, the choice is completely arbitrary.
In this case, from the definition, we get
\begin{equation}
    \Phi(X,z/X) = \sum_{\Delta \in \mathbb{Z}}X^\Delta \sum_n P(n+\Delta, n)z^n = \sum_{\Delta \in \mathbb{Z}}X^\Delta E_{\Delta}(z),
\end{equation}
where we defined $\Delta = m-n$ and $E_\Delta = \sum_n P(n+\Delta, n)z^n$. Since in the end we only need $E_\Delta$ at $z=q^2$, where
$E_\Delta=\sum_{k\geq0}q^{2k}P(k+\Delta,k)$ is exactly the combination entering (\ref{eq: correlation with averages with sums}), from now on we set $z=q^2$. On the circle $|X|=q$ we then also have $|Y|=|z/X|=q$, inside the convergence domain discussed above. 
Since $E_\Delta$ is the coefficient of the $X^\Delta$ term in the expansion we can compute it, as usual, with a closed integral on the circle:
\begin{equation}
    E_\Delta(z) = \frac{1}{2\pi i}\oint_{|X| = q} \Phi(X,z/X) X^{-\Delta - 1} dX,
\end{equation}
and substituting the first order expression of $\Phi$ found in (\ref{eq: expanded generative function}) we get
\begin{equation}\label{eq: expanded coefficient}
    E_\Delta(z) \simeq E^{(0)}_\Delta(z) + r~E^{(1)}_\Delta(z).
\end{equation}
To find $E_\Delta$, however, we need both terms in (\ref{eq: expanded coefficient}), and each of the terms comes from solving a complex integral with single or double poles.
To perform this computation it is convenient to choose $\alpha > 0$, but the final result will be easily generalized to a generic $\alpha$.
Let us compute them separately:
\begin{enumerate}
    \item \textbf{Computation of} $\boldsymbol{E^{(0)}_\Delta}$\\[0.5em]
            From (\ref{eq: pieces of Phi}) we get 
            \begin{equation}
                \Phi^{(0)}(x,z/x) = -\frac{x}{\alpha(x - x_{-})(x - x_{+})}
            \end{equation}
            where $x_\pm$ are the roots of $f(x) = \alpha x^2-Bx+\alpha z$,
            \begin{equation}\label{eq: soluzione eq di secondo grado}
                x_{\pm} = \frac{B \pm S}{2\alpha}, \qquad B=1+(\alpha^2-1)z, \qquad S=\sqrt{B^2-4\alpha^2 z}.
            \end{equation}
            For the discriminant we have
            \begin{equation}
                S^2 = [1-(1+\alpha)^2z][1-(1-\alpha)^2z]
            \end{equation}
            where both factors are positive when the stability condition $q(1+\alpha) < 1$ is satisfied, given we chose $z=q^2$.
            Since $x_+x_-=z>0$ and $x_++x_-=B/\alpha>0$, both roots are positive, and evaluating the
            polynomial $f(x)$ at $x=q$ gives $-q\left[(1-\alpha q)^2-q^2\right]<0$ under the stability
            condition, so that $0<x_-<q<x_+$: the pole $x_-$ lies inside the integration circle
            $|x|=q$, and $x_+$ outside.\\

            To perform the complex integral we need to look at the poles of the integrand
            \begin{equation}
                I^{(\Delta)}(x) = -\frac{x^{-\Delta}}{\alpha(x - x_{-})(x - x_{+})},
            \end{equation}
            which is a rational function with:
            \begin{itemize}
                \item one simple pole in $x_-$, inside the circle
                \item one simple pole in $x_+$, outside the circle
                \item a third pole which depends on the value of $\Delta$. We choose $\Delta \geq 0$, since for $\Delta < 0$ we have $E_{-\Delta} = z^\Delta E_\Delta$.
                        If $\Delta =0$ the pole does not exist, while if $\Delta \geq 1$ we get a pole of order $\Delta$ in $x=0$, inside the circle.
            \end{itemize}
            The residue at infinity is zero since $I^{(\Delta)}(x) \sim O(x^{-\Delta-2})$ for $x\rightarrow \infty$, so clearly it is easier to use the residue theorem outside the circle, so to only have one simple pole in $x_+$. 
            Thanks to the theorem we get
            \begin{equation}
                E^{(0)}_\Delta = - \operatorname{Res}_{x = x_+} \left[I^{(\Delta)}(x)\right] =  \frac{x_+^{-\Delta}}{S}
            \end{equation}
    \item \textbf{Computation of} $\boldsymbol{E^{(1)}_\Delta}$\\[0.5em]
            From (\ref{eq: pieces of Phi}) we get 
            \begin{equation}
                 \Phi^{(1)}(x,z/x) = \Phi^{(0)}(x,z/x)^2\left[\frac{x(x-\alpha z)}{1-\alpha x}+\frac{z^2(1-\alpha x)}{x(x-\alpha z)}\right] = \Phi^{(0)}(x,z/x)^2\left[u(x) + \frac{z^2}{u(x)}\right],
            \end{equation}
            where we defined $u(x) = x(x-\alpha z)/(1-\alpha x)$. In this case the integrand is a bit more complicated since we get:
            \begin{itemize}
                \item double poles in $x_{\pm}$ that come from the $(\Phi^{(0)})^2$ term; just like before one is inside and the other is outside the circle
                \item if $\Delta \geq 1$ we get a pole of order $\Delta$ in $x=0$, inside the circle, just like before
                \item one simple pole in $x = 1/\alpha$, outside the circle
                \item one simple pole in $x = \alpha z$, inside the circle.
            \end{itemize}
            The position of the last two poles with respect to the circle can be easily verified with simple considerations over the corresponding value of the polynomial $f(x)$. 
            Once again using the residues outside the circle is the correct choice, since the residue at infinity is once again zero. 
            We proceed by computing the residue of the integrand $I^{(\Delta)}(x) = \Phi^{(1)}(x,z/x)x^{-\Delta -1}$ in the simple pole $x=1/\alpha$
            \begin{equation}
                - \operatorname{Res}_{x = 1/\alpha}[I^{(\Delta)}(x)] = \frac{1-\alpha^2 z}{\alpha^2 z^2}\alpha^\Delta = \frac{k_2}{S}\alpha^{\Delta}
            \end{equation}
            where we defined the coefficient
            \begin{equation}\label{eq: coefficient k_2}
                k_2 = S\frac{1-\alpha^2 z}{\alpha^2 z^2}.
            \end{equation}
            For computing the residue in the double pole $x = x_+$ it may be useful to define the following quantities
            \begin{equation}
                \renewcommand{\arraystretch}{1.5}
                \begin{array}{ccc}
                w = 1/x_+  & \quad \quad \delta = w - \alpha &  \quad \quad \mathcal{B}(x) = u(x) + \frac{z^2}{u(x)}
                \end{array}
            \end{equation}
            to help us simplify the algebra. After a few lines of computation we get
            \begin{equation}
                - \operatorname{Res}_{x = x_+}[I^{(\Delta)}(x)] = \Delta w^\Delta \frac{\mathcal{B}(x_+)}{S^2} + \frac{w^{\Delta - 1}}{S^2}\left[\mathcal{B}(x_+)\left(\frac{2\alpha}{S} - w\right) - \mathcal{B}^\prime(x_+)\right] = \frac{k_1}{S}\Delta w^\Delta + \frac{k_0}{S}w^\Delta,
            \end{equation}
            where we defined the coefficients
            \begin{equation}\label{eq: coefficient k_0 and k_1}
                \begin{cases}
                    \displaystyle
                    k_1 = \frac{\mathcal{B}(x_+)}{S} = \frac{1+\delta^4}{\alpha\delta(1-\delta^2)}\\
                    \displaystyle
                    k_0 = \frac{1}{wS}\left[\mathcal{B}(x_+)\left(\frac{2\alpha}{S} - w\right) - \mathcal{B}^\prime(x_+)\right] = \frac{(1+\delta^4)(1 + 2\delta\alpha + \delta^2) - (1-\delta^2)(1-\delta^4)(2 + \alpha\delta + \alpha/\delta)}{\alpha\delta(1-\delta^2)^2}.
                \end{cases}
            \end{equation}
            Thanks to the coefficients in (\ref{eq: coefficient k_2}) and (\ref{eq: coefficient k_0 and k_1}) we are able to write the final result in the compact form 
            \begin{equation}
                E^{(1)}_\Delta = - [\operatorname{Res}_{ x_+}I^{(\Delta)} + \operatorname{Res}_{1/\alpha}I^{(\Delta)}] = \frac{1}{S}\left[(k_0 + k_1\Delta)w^\Delta + k_2\alpha^\Delta\right]
            \end{equation}
\end{enumerate}
Finally we can use these results to rewrite the correlation function in (\ref{eq: correlation with averages with sums}) as
\begin{equation}\label{eq:correlation function again}
    \rho(u,d) = q^{u+d}\frac{\sum_{k\geq 0} q^{2k} P(k+u, k+d)}{\sum_{k\geq 0} q^{2k} P(k, k)} = q^{\Delta}\frac{N(u,d)}{N(0,0)}
\end{equation}
where the moments $P(m,n)$ are once again the moments of the matrix $\mathbb{Q}/q$, and not those of $\mathbb{Q}$ like in section \ref{sec: Self-Cross computation}.
Substituting the results of the expansion we get
\begin{equation}\label{eq: substituting inside the correlation}
    \begin{cases}
        \displaystyle
        N(0,0) = E_0  \simeq  E^{(0)}_0 + r~E^{(1)}_0 \\[0.5em]
        \displaystyle
        N(u,d)  \simeq E^{(0)}_\Delta + r~E^{(1)}_\Delta - \sum_{n < \mathrm{min}(u,d)}q^{2n} P(n+\Delta, n).
    \end{cases}
\end{equation}
The last thing we need to do now is to expand the last part of $N(u,d)$ as well, since the complete moments $P(m,n)$ contain the parameter $r$.
In other words we want
\begin{equation}
    P(m,n) \simeq P^{(0)}(m,n) + r~P^{(1)}(m,n)
\end{equation}
in order to be able to separate all the terms with $r$ from the terms without it. To do so we start by expanding the weighted Motzkin paths defined in (\ref{eq: motzkin definition}) as
\begin{equation}
    a_j(m) \simeq a^{(0)}_j(m) + r~a^{(1)}_j(m)
\end{equation}

and substituting in $P(m,n) = \sum_j a_j(m)a_j(n)$ we get
\begin{equation}\label{eq: moment expansion in r}
    P^{(1)}(m,n) = \sum_j[a^{(0)}_j(m)a^{(1)}_j(n) + a^{(1)}_j(m)a^{(0)}_j(n)].
\end{equation}
The combinatorial interpretation of the weighted Motzkin paths $a_j(m)$ as paths comprised of $m$ steps that start from height zero and end on $j$ without ever dropping below zero allows us to say that 
\begin{equation}
    a_j(m) = \sum \alpha^{\# \mathrm{horizontal~steps}}~r^{\# \mathrm{downward~steps}},
\end{equation}
where the sum runs over all paths of $m$ steps from height $0$ to height $j$ that never go below zero. This means that, through simple combinatorial arguments, we obtain
\begin{equation}\label{eq: expanded motzkin coefficients}
    \begin{cases}
        a^{(0)}_j(m) = \binom{m}{j}\alpha^{m-j}\\[0.5em]
        a^{(1)}_j(m) = \frac{m!}{j!(m-j-2)!(j+2)}\alpha^{m-j-2},
    \end{cases}
\end{equation}
where the second expression is correct for $m \geq j+2$, while we have $a^{(1)}_j(m) = 0$ otherwise.
Now substituting in (\ref{eq: moment expansion in r}) we get the complete expression for $P^{(1)}(m,n)$. Going back to (\ref{eq: substituting inside the correlation}) now we can write
\begin{equation}
    N(u,d)\simeq N^{(0)}(u,d) + r~N^{(1)}(u,d),
\end{equation}
where 
\begin{equation}
    N^{(l)}(u,d) = E^{(l)}_\Delta - \sum_{n < \mathrm{min}(u,d)}q^{2n} P^{(l)}(n+\Delta, n).
\end{equation}
Finally we substitute in (\ref{eq:correlation function again}) and we expand the denominator to obtain the analytic expression of the correlation function for $r\ll 1$:
\begin{equation}
    \rho(u,d) \simeq \rho^{(r=0)}(u,d) + r~\rho_1(u,d),
\end{equation}
where 
\begin{equation}
    \begin{cases}
        \displaystyle
        \rho^{(r=0)}(u,d) = q^\Delta\frac{N^{(0)}(u,d)}{E^{(0)}_0} = (qw)^\Delta - Sq^\Delta\sum_{n < \mathrm{min}(u,d)}q^{2n} P^{(0)}(n+\Delta, n)\\[1.5em]
        \displaystyle
        \rho_1(u,d) = q^\Delta[(k_0 + k_1\Delta)w^\Delta + k_2\alpha^\Delta - S\sum_{n < \mathrm{min}(u,d)}q^{2n} P^{(1)}(n+\Delta, n)] - (k_0 + k_2)\rho^{(r=0)}(u,d).
    \end{cases}
\end{equation}
Everything we found so far is true for $\alpha > 0$ but, thanks to symmetry arguments on the distribution of the elliptic matrix $\mathbb{K}$ we can say that $\rho(u,d|-\alpha) = (-1)^{u+d}\rho(u,d|\alpha)$.

\subsubsection{Expansion for $\alpha \ll 1$}
The expansion for $\alpha \ll 1$ at first order is much easier since we only need to expand $\rho^{(r=0)}(u,d)$. First of all let us begin with some symmetry considerations.
We notice right away that for the discriminant defined in (\ref{eq: soluzione eq di secondo grado}) we have $S(\alpha) = S(-\alpha)$, which means it doesn't have a linear term. Therefore $S = (1-q^2) + O(\alpha^2)$.
For the term $qw$ the opposite is true, and we get $qw = \alpha q/(1-q^2) + O(\alpha^3)$.\\

Thanks to (\ref{eq: expanded motzkin coefficients}) we know that the moments $P^{(0)}(n+\Delta, n) \sim O(\alpha^\Delta)$, and therefore only for $\Delta \in \{0,1\}$ are relevant:
\begin{equation}
    \rho^{(r=0)}(d+\Delta, d) \simeq 0 \quad \quad \forall \Delta \geq 2.
\end{equation}
For $\Delta=0$, in particular, we get $P^{(0)}(n,n) \approx 1 $ and therefore 
\begin{equation}
    \rho^{(r=0)}(d, d) \simeq 1 - (1-q^2)\sum_{n < d}q^{2n} = q^{2d}.
\end{equation}
For $\Delta=1$ the moments are $P^{(0)}(n+1, n) \approx (n+1)\alpha$, and therefore the correlation is 
\begin{equation}
    \rho^{(r=0)}(d+1, d) \simeq \alpha q^{2d+1}\left(d + \frac{1}{1-q^2}\right).
\end{equation}
The final expression for the expanded correlation therefore is
\begin{equation}
    \rho^{(r=0)}(u, d) \simeq \rho_G(u,d) + \alpha~\rho_2(u,d),
\end{equation}
where $\rho_G(u,d)$ is the correlation for the purely Ginibre case we found in (\ref{eq: Ginibre correlation function}) and 
\begin{equation}
    \rho_2(u,d) = \delta_{|u-d|,1}~q^{u+d}\left(\mathrm{min}(u,d) + \frac{1}{1-q^2}\right),
\end{equation}
where the Kronecker delta enforces $|u-d| = 1$.

\subsubsection{Simultaneous expansion in $\alpha$ and $r$}
Since the moments $P(m,n)$ are polynomials in $\alpha$ and $r$ and the sums over $k$ in
(\ref{eq:correlation function again}) converge uniformly for $q<1$, the correlation function
is analytic in $(\alpha,r)$ around $(0,0)$, and at first order
\begin{equation}
    \rho(u,d) \simeq \rho_G(u,d) + \alpha~\rho_2(u,d) + r~\rho_3(u,d),
\end{equation}
where $\rho_2$ is the correction found above and $\rho_3=\partial_r\rho|_{\alpha=r=0}$.
In principle $\rho_3=\lim_{\alpha\to 0}\rho_1$, but the coefficients $k_0$, $k_1$ and $k_2$
diverge as $\alpha^{-2}$ in this limit; the divergences cancel between the terms of $\rho_1$,
so the limit is finite, but it is much simpler to compute $\rho_3$ directly at $\alpha=0$.

For $\alpha=0$ there are no horizontal steps, so from (\ref{eq: expanded motzkin coefficients})
\begin{equation}
    a^{(0)}_j(m) = \delta_{j,m}, \qquad a^{(1)}_j(m) = (j+1)\,\delta_{m,j+2},
\end{equation}
since a path with a single downward step reaches height $j$ in exactly $m=j+2$ steps, and the downward step cannot be the first one. Substituting in (\ref{eq: moment expansion in r})
we get
\begin{equation}
    P^{(0)}(m,n) = \delta_{m,n}, \qquad
    P^{(1)}(m,n) = (m+1)\,\delta_{n,m+2} + (n+1)\,\delta_{m,n+2}.
\end{equation}
The denominator of (\ref{eq:correlation function again}) therefore has no first-order
correction neither in $r$ nor in $\alpha$, $\sum_k q^{2k}P(k,k)\simeq 1/(1-q^2)$, while the numerator receives a contribution of order $r$ only for $|u-d|=2$. For $d=u+2$,
\begin{equation}
    \sum_{k\geq 0} q^{2k}P^{(1)}(k+u+2,k+u) = \sum_{k\geq 0} q^{2k}(k+u+1)
    = \frac{q^2}{(1-q^2)^2} + \frac{u+1}{1-q^2},
\end{equation}
so that
\begin{equation}
    \rho_3(u,d) = \delta_{|u-d|,2}~q^{u+d}\left(\mathrm{min}(u,d) + \frac{1}{1-q^2}\right).
\end{equation}
Collecting the three terms, the correlation function at first order in both parameters reads
\begin{equation}\label{eq: joint expansion}
    \rho(u,d) \simeq \delta_{u,d}\,q^{2u}
    + \left(\alpha~\delta_{|u-d|,1} + r~\delta_{|u-d|,2}\right)
      q^{u+d}\left(\mathrm{min}(u,d) + \frac{1}{1-q^2}\right).
\end{equation}
At this order $\alpha$ only populates the first off-diagonals, $|u-d|=1$, and $r$ only the
second ones, $|u-d|=2$, with the same prefactor: a horizontal step changes the difference
between the two powers of the moments by one, a downward step by two. The neglected terms
are of order $\alpha^2$, $\alpha r$ and $r^2$, and the expansion holds for
$|\alpha|,|r|\ll 1-q^2$.

\subsubsection{Easy estimation of the parameters for $\alpha\ll1$ and $r\ll1$}
The joint expansion (\ref{eq: joint expansion}) can be easily inverted to estimate the three
parameters from the three simplest and most robust experimental correlations,
$\rho_{ss}=\rho(1,1)$, $\rho_{md}=\rho(1,0)$ and $\rho_{Gmgd}=\rho(2,0)$.
Evaluating (\ref{eq: joint expansion}) at these points, and noticing that $\mathrm{min}(u,d)=0$
for the last two, we get
\begin{equation}
    \rho_{ss} \simeq q^2, \qquad
    \rho_{md} \simeq \frac{\alpha q}{1-q^2}, \qquad
    \rho_{Gmgd} \simeq \frac{r q^2}{1-q^2}.
\end{equation}
The diagonal correlation fixes $q$, and the other two give $\alpha$ and $r$:
\begin{equation}\label{eq: parameter estimates}
    q \approx \sqrt{\rho_{ss}}, \qquad
    \alpha \approx \rho_{md}\,\frac{1-\rho_{ss}}{\sqrt{\rho_{ss}}}, \qquad
    r \approx \left(\rho_{Gmgd}-\rho_{md}^2\right)\frac{1-\rho_{ss}}{\rho_{ss}}.
\end{equation}
In the estimate of $r$ we subtracted $\rho_{md}^2$, which is formally of second order. The
reason is that, setting $u=0$ in $\rho^{(r=0)}(u,d)$, the finite sum vanishes and
$\rho^{(r=0)}(0,d)=(qw)^d$, so that $\rho_{Gmgd}=\rho_{md}^2$ holds exactly for $r=0$ and any
$\alpha$. The difference $\rho_{Gmgd}-\rho_{md}^2$ is therefore of order $r$, free from the
contribution of order $\alpha^2$ that would otherwise dominate $\rho_{Gmgd}$ whenever
$\alpha^2\gtrsim r$, and it is the natural indicator of a non-zero $r$. Going back to the original parameters of the model we get 
\begin{equation}\label{eq: original parameter estimates}
    q_{\mathrm{cross}} \approx \sqrt{\rho_{ss}}, \qquad
    q_{\mathrm{self}} \approx \rho_{md}\,(1-\rho_{ss}), \qquad
    r \approx \left(\rho_{Gmgd}-\rho_{md}^2\right)\frac{1-\rho_{ss}}{\rho_{ss}}.
\end{equation}
The expansion at first order in $\alpha$ and $r$ also yields another remarkable result: from (\ref{eq: joint expansion}) it is easy to see that for the cousin-cousin correlation
$\rho_{cc} = \rho(2,2)$, the following relation holds
\begin{equation}
    \rho_{cc} \approx \rho_{ss}^2.
\end{equation}
This prediction can be tested on any lineage dataset, even with only three generations of cells, and it is very characteristic result of the RMT approach.
The regime of validity of this prediction has been tested numerically and it was shown that it holds very well up to $|\alpha|, |r|<0.2$.


\section{Counterexamples of the kin paradox: resonant matrices}

For $M\gg1$ the sister--grandmother gap is fixed by the entropy production rate,
Eq.~(10) of the main text (see Sec.~\ref{bubu}); since $\sigma>0$ for any irreversible dynamics, we
have $\rho_\mathrm{H}(2)>\rho_\mathrm{V}(2)$ for {\it every} high-dimensional
inheritance matrix $\mathbb Q$, so that at $D=2$ the sign of the kin paradox is a
theorem. For $D>2$ no such closed relation exists, and we must resort to numerics. An extensive survey of $2\cdot10^5$ random inheritance matrices of dimension $M=100$, drawn from four different ensembles (Ginibre, Self-Cross with $-1\le r<1$ and $|q_\mathrm{self}/q_\mathrm{cross}|\le0.6$, sparse with connectivity between 2 and 20, and strongly non-normal upper-triangular), with spectral radius uniformly distributed between $0.3$ and $0.99$, found {\it zero} counterexamples: $\rho_\mathrm{H}(D)>\rho_\mathrm{V}(D)$ held for every matrix and every $D=2,4,\dots,12$

Low-dimensional counterexamples, on the other hand, are easier to find and it is instructive to see what they look like.
Consider the $4\times4$ non-normal matrix (found by Claude),
\beq
\mathbb Q_4 =
\begin{pmatrix}
-0.033 & -0.079 & \phantom{-}0.512 & \phantom{-}0.089 \\
-2.781 & \phantom{-}1.698 & \phantom{-}0.332 & -0.764 \\
\phantom{-}0.517 & \phantom{-}0.299 & \phantom{-}0.220 & -0.381 \\
-5.333 & \phantom{-}4.264 & -0.550 & -1.925
\end{pmatrix} ,
\label{Qcounter}
\eeq
whose complex eigenvalues, $\lambda_k = r_k\, e^{i\theta_k}$, are,
\beq
\lambda_1 = 0.906 , \quad
\lambda_2 = -0.950 , \quad
\lambda_{3,4} = 0.694\, e^{\pm i \pi/2} \ .
\eeq
The matrix
$\mathbb Q_4$ has a very special feature, namely the phases of its eigenvalues, $\theta_k = \{0,\pi,\pm\pi/2\}$, are all commensurate, being
multiples of $\pi/2$; we call such
eigenvalues {\it resonant}.
To see why this matters, consider the vertical correlation,
\beq
\rho_\mathrm{V}(D) = \frac{\mathrm{Tr}\left(\mathbb Q_4^D \mathbb C\right)}{\mathrm{Tr}\left(\mathbb C\right)} \ .
\label{zundap}
\eeq
Since $\mathbb Q_4$ is non-normal, its right and left eigenvectors are different; using Dirac notation we can write,
$\mathbb Q_4|R_k\rangle = \lambda_k |R_k\rangle$ and
$\langle L_k|\mathbb Q_4 = \lambda_k \langle L_k|$, with,
\beq
\sum_k |R_k\rangle\langle L_k| = \mathbb I \ .
\eeq
Inserting this completeness in the trace at  the numerator of \eqref{zundap}, we obtain,
\beq
\rho_\mathrm{V}(D)
= \frac{1}{\mathrm{Tr}\left(\mathbb C\right)}\sum_k \langle L_k|\, \mathbb Q_4^D\, \mathbb C\, |R_k\rangle
= \frac{1}{\mathrm{Tr}\left(\mathbb C\right)}\sum_k r_k^D\, e^{iD\theta_k}\, c_k \ ,
\label{rhoV_eig}
\eeq
where $c_k = \langle L_k|\,\mathbb C\,|R_k\rangle$. For generic phases the factors $e^{iD\theta_k}$ point in different directions and the
terms of the sum largely cancel, which is why vertical correlations are typically small. For {\it this} specific 
$\mathbb Q_4$, instead, whenever $D$ is a multiple of $4$ all the phases realign at once,
$e^{iD\theta_k}=1$ for every $k$, and \eqref{rhoV_eig} becomes
\beq
\rho_\mathrm{V}(D) = \frac{1}{\mathrm{Tr}\left(\mathbb C\right)}\sum_k r_k^D\, c_k \ ,
\qquad D=4,8,12,\dots
\eeq
namely the phases disappear and the terms of the sum add coherently, making the vertical correlation resurrect.
The horizontal and vertical correlations of $\mathbb Q_4$ (with isotropic noise and
averaged over the direction of $\mathbf f$), are reported in
Table~\ref{zumino}. The kin paradox is reversed,
$\rho_\mathrm{H}(D)<\rho_\mathrm{V}(D)$, exactly at the resonant distances $D=4,8,12$. 

\begin{table}[h!]
\begin{ruledtabular}
\begin{tabular}{rcccc}
 & \multicolumn{4}{c}{$\rho_\mathrm{H}(D)-\rho_\mathrm{V}(D)$} \\
\cline{2-5}
$D$ & $\epsilon=0$ & $\epsilon=0.01$ & $\epsilon=0.1$ & $\epsilon=0.2$ \\
\hline
2 & $+0.853$ & $+0.784$ & $+0.395$ & $+0.242$ \\
4 & $\mathbf{-0.061}$ & $\mathbf{-0.061}$ & $\mathbf{-0.027}$ & $+0.002$ \\
6 & $+0.107$ & $+0.055$ & $+0.001$ & $+0.050$ \\
8 & $\mathbf{-0.009}$ & $\mathbf{-0.011}$ & $\mathbf{-0.015}$ & $+0.001$ \\
10 & $+0.051$ & $+0.029$ & $+0.005$ & $+0.027$ \\
12 & $\mathbf{-0.019}$ & $\mathbf{-0.018}$ & $\mathbf{-0.010}$ & $+0.002$ \\
\end{tabular}
\end{ruledtabular}
\caption{{\bf A counterexample to the kin paradox and its weak stability.}
The difference $\rho_\mathrm{H}(D)-\rho_\mathrm{V}(D)$ for the $4\times4$ inheritance matrix
$\mathbb Q_4$ of Eq.~\eqref{Qcounter}. Negative sign, i.e.\ reversed paradox, in bold.
Different columns correspond to different strength of the perturbation $\epsilon$ (see text). }
\label{zumino}
\end{table}

To probe the stability of this resonance we add a perturbation to the matrix, i.e.
as $(\tilde Q_4)_{ij}=(Q_4)_{ij}+\epsilon \eta_{ij}$, where $\eta_{ij}$ are 
independent Gaussian numbers with zero mean and unit variance, extracted once and for
all, and we rescale the perturbed matrix so that its spectral radius is the same as that
of $\mathbb Q_4$. 
Table~\ref{zumino} reports the sign of the paradox, $\rho_\mathrm{H}(D)-\rho_\mathrm{V}(D)$,
as $\epsilon$ grows: the reversal at $D=4,8,12$ survives up to $\epsilon=0.1$, but
already at $\epsilon=0.2$, namely a perturbation of $10\%$, the coherent sum in \eqref{rhoV_eig} is destroyed,
and the paradox is restored at all distances. Perturbations within $10\%$ of a resonant matrix is what 
we call {\it quasi-resonant} in the main text.

But $\mathbb Q_4$ is a $4\times4$ matrix,
while our theory, and our claim about how typical is the kin paradox, concerns $M\gg1$. However, we can use  $\mathbb Q_4$ to build an arbitrarily large matrix  by
artificially repeating $\mathbb Q_4$ it along the diagonal,
\beq
\mathbb Q =
\begin{pmatrix}
\mathbb Q_4 & 0 & \cdots & 0 \\
0 & \mathbb Q_4 & \cdots & 0 \\
\vdots & \vdots & \ddots & \vdots \\
0 & 0 & \cdots & \mathbb Q_4
\end{pmatrix} \ ,
\eeq
an $M\times M$ matrix with $M/4$ blocks. The 
correlations, being ratios of traces, are identical to those of
$\mathbb Q_4$, for any $M$. Hence $\mathbb Q$ is a high-dimensional
counterexample, albeit a biologically irrelevant and very trivial one: each eigenvalue of $\mathbb Q_4$ appears $M/4$
times in $\mathbb Q$, so that the resonant eigenvalues are extensive by construction. 
Without
block structure things only get harder, since an extensive fraction of the $M$ eigenvalues
must be quasi-resonant, whereas in a typical matrix of a random ensemble the phases are
spread over the whole circle and the sum \eqref{rhoV_eig} cancels. This is why such
matrices are never found in the numerical survey, and why we called them ``extremely untypical''
in the main text.



\section{How ``high'' is high-dimensional?}
\label{sec_largeM}

\begin{figure}
  \centering
  \includegraphics[width=\textwidth]{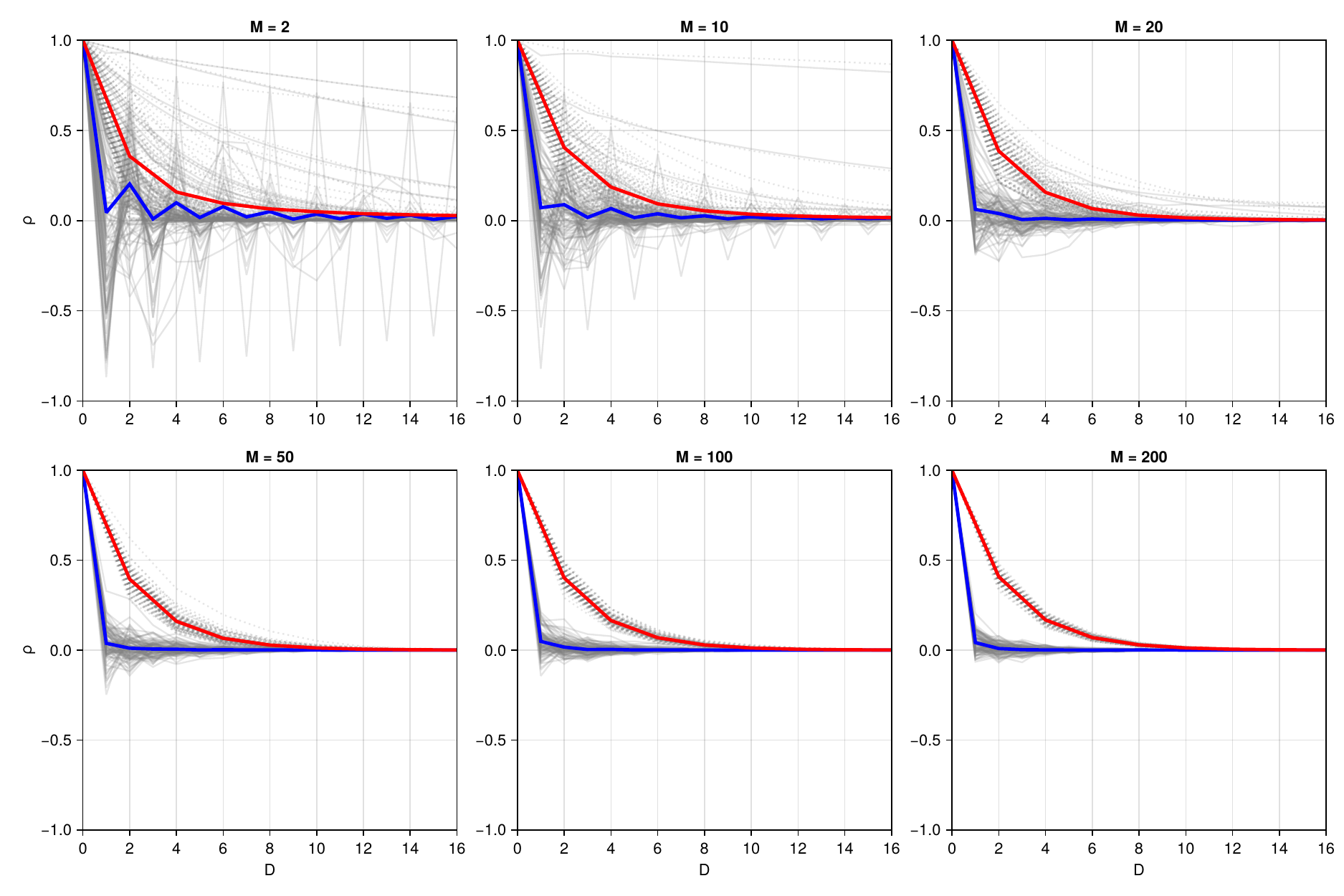}
  \caption{\textbf{Correlations for the Self-Cross Model at various $M$.}  Horizontal (red) and vertical (blue) correlations vs.\ topological distance for the Self-Cross Model for cell-state space of several dimensions $M$.  At each $M$, 100 samples of the random matrix $\mathbb Q$ where generated, using the best-fit parameters ($q_\text{self} = 0.032$, $q_\text{cross} = 0.639$, $r =0.004$), and $\rho_H(D)$ and $\rho_V(D)$ were computed from the analytical expression~(\ref{eq: GLIM correlation function 2}).  Light gray lines are the correlations computed for the single samples, colored lines are the averages.  For $M<50$, samples fluctuate a lot around the average, but for $M$ larger than about 100, single realizations of $\mathbb Q$ produce correlations quite close to the mean value, showing that self-averaging is achieved for large but moderate values of $M$.}
  \label{fig:M-dependence}
\end{figure}

In our theory the kin paradox is a consequence of irreversibility in a high-dimensional cell state.  The random matrix model is solved exactly in the asymptotic limit $M\to\infty$, but for finite $M$ we can numerically generate $M\times M$ inheritance matrices $\mathbb Q$, and compare their correlations with the asymptotic ones (Fig.~\ref{fig:M-dependence}): for $M \gtrsim 100$ the results are indistinguishable from the infinite-dimensional ones, and this holds for almost {\it any} matrix of the ensemble, so that $M\sim 100$ is a self-averaging threshold. For smaller $M$ the asymptotic solution is no longer accurate: the vertical correlations show realization-dependent fluctuations and, for very small $M$, the recurrent behaviour of Fig.~4 (main text) appears for some realizations of $\mathbb Q$.

The self-averaging threshold concerns random-matrix models, in which we give up determining all elements of $\mathbb Q$ and describe it with a few biological parameters (self-talk, cross-talk and reciprocity).  If instead all the elements $Q_{ij}$ were treated as fit parameters, much smaller dimensions could probably reproduce the data.  In the $M\times M$ model, the number of parameters is $M^2$ (due to the invariance of $\rho(u,d)$ under combined rotations of $\mathbb{Q}$ and $\mathbf{f}$), or $M^2 +1$ if correlated sister noise is used.  Thus for $M=6$ the number of independent parameters exceeds the number of kin pairs in our dataset. Such fits, however, would be severely penalized by any model-selection criterion that accounts for the number of parameters.  More importantly, they would defeat the purpose of a low-dimensional description, which is to identify and interpret a few effective mechanisms: it would be hard to assign a biological meaning to {\it all} 36 fitted elements of a $6\times 6$ inheritance matrix.


\section{Testing the RMT model on TET21N data}
\label{sec_Kuchen}

\begin{figure}[t]
\centering
\includegraphics[width=\textwidth]{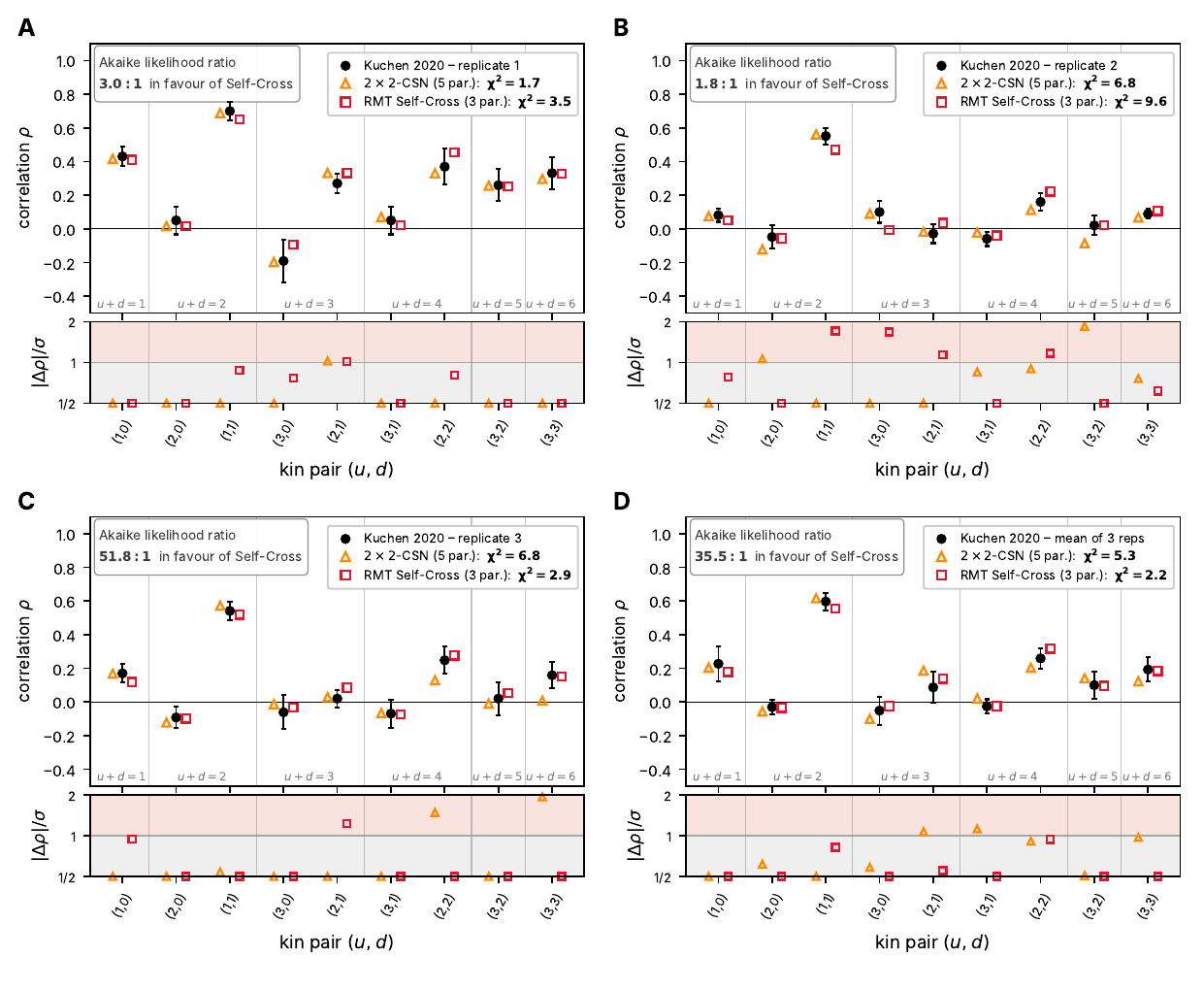}
\caption{\textbf{The RMT Self-Cross and $2\times2$-CSN models on the TET21N
data of Kuchen \emph{et al.}} (A--C) the three replicates; (D) their mean.
Black: the nine measured Spearman correlations, with one-standard-deviation
bars. Orange: the $2\times2$-CSN fit, five parameters. Red: the RMT Self-Cross
fit, three parameters. Upper strip: the absolute residuals in units of the
experimental error. The box in each panel gives the Akaike likelihood ratio
between the two models.}
\label{fig:superkuchen}
\end{figure}

To test the RMT Self-Cross model on data other than our own, we turn to the
TET21N neuroblastoma lineage trees of Kuchen \emph{et al.}~\cite{kuchen2020hidden},
the richest published set of kin-pair correlations we are aware of, before our BMSC dataset. The
experiment of \cite{kuchen2020hidden} gives nine kin pairs, out to second cousins, in three independent
replicates. The correlations are not tabulated in the paper, and we read them
off Fig.~1E of \cite{kuchen2020hidden}; they are Spearman rank correlations, and we use them as
such, without converting to any other estimator. Kuchen \emph{et al.} report bootstrap $95\%$ confidence intervals; 
we convert them to one-standard-deviation error bars by dividing the half-width by $1.96$, 
so that they are homogeneous with the error bars used in this work. Alongside the
three replicates we also fit their unweighted mean, with an error bar given by
the largest of the scatter among replicates and the propagated bootstrap error.
The result of the RMT Self-Cross fit is good, results are reported in Fig.~\ref{fig:superkuchen};
the fitted parameters for the mean over the three replicate are,
\beqa
q_\mathrm{self} &=& 0.091\pm0.048
\nonumber
\\  
q_\mathrm{cross}&=&0.727 \pm 0.032
\label{kuchenfit}
 \\  
 r&=&-0.058 \pm0.042
 \ .
\nonumber
\eeqa
In TET21N the scenario is qualitatively the same as in BMSC: strong and non-reciprocal cross-talk, weak self-talk. The reciprocity in TET21N is slightly negative, indicating a more irreversible mechanism than in BMSC, even though even in this case the value of $r$ is almost compatible with zero. The real difference between the two systems is a significantly stronger cross-talk in TET21N than in BMSC; this is related to the larger EPR found in TET21N compared to BMSC.

We compare the fit given on this dataset by the Self-Cross model with the $2\times2$-CSN model used in 
\cite{kuchen2020hidden}, a two-component linear inheritance model with correlated
sister noise, which has five parameters. Both fits are shown in
Fig.~\ref{fig:superkuchen}. Because the two models do not have the same number of parameters, we compare
them with the Akaike information criterion,
\begin{equation}
{\rm AIC}=\chi^2+2p\ ,
\qquad
\mathcal{R}=\exp\!\left(\tfrac{1}{2}\,\Delta{\rm AIC}\right)\ ,
\label{eq:aic}
\end{equation}
with $p$ the number of free parameters.\footnote{In the main text we compare models with the small-sample corrected
criterion, ${\rm AICc}={\rm AIC}+2k(k+1)/(n-k-1)$, with $n=26$ for the
BMSC pairs. Here $n=9$, and that correction would amount to $20$
units of AIC for the five-parameter model against $4.8$ for the
three-parameter one, more than the $\chi^2$ of either fit: it would
carry the comparison by itself. We therefore prefer to quote the uncorrected AIC,
which on this data set is the more conservative of the two (with
AICc the ratios $\mathcal R$ would range from
$4\cdot 10^{3}$ to $1\cdot 10^{5}$ in favour of the RMT
Self-Cross model, which seems excessive).}

The quantity $\mathcal{R}$ reported in
each panel is the Akaike likelihood ratio, the relative likelihood that one
model rather than the other is the closer of the two to the process that
generated the data. A ratio $\mathcal{R}\approx 1$ means the data cannot tell them
apart. With $p=5$ against $p=3$, the RMT Self-Cross model starts two units of AIC
ahead, and the comparison reads,
\begin{align}
\text{replicate 1:}\quad
 &\chi^2_{2\times2\text{-CSN}}=1.7\ , &&\chi^2_{\text{Self-Cross}}=3.5\ ,
 &&\mathcal{R}=3 \ ,\nonumber\\
\text{replicate 2:}\quad
 &\chi^2_{2\times2\text{-CSN}}=6.8\ , &&\chi^2_{\text{Self-Cross}}=9.6\ ,
 &&\mathcal{R}=2 \ ,\nonumber\\
\text{replicate 3:}\quad
 &\chi^2_{2\times2\text{-CSN}}=6.8\ , &&\chi^2_{\text{Self-Cross}}=2.9\ ,
 &&\mathcal{R}=52\ ,\nonumber\\
\text{mean:}\quad
 &\chi^2_{2\times2\text{-CSN}}=5.3\ , &&\chi^2_{\text{Self-Cross}}=2.2\ ,
 &&\mathcal{R}=35\ ,
\label{eq:kuchen_numbers}
\end{align}
where $\mathcal{R}$ is in all four cases in favour of the RMT Self-Cross
model. On replicate~1 and replicate~2 the margin is small, and we should not read much
into it: with nine points and error bars of this width, neither model is in
difficulty. On replicate~3 and on the mean the margin is larger, and there the
RMT Self-Cross model has the lower $\chi^2$ as well, before any penalty for the
number of parameters. 

Hence, overall the RMT Self-Cross model fares better than the $2\times2$-CSN model also
on the TET21N dataset. What this comparison shows most clearly, however, is how demanding model selection is on the data: nine kin pairs reaching D = 6, with error bars two to three times wider than ours, are barely enough to tell apart two models of very different structure, and on two of the four data sets they do not. Discriminating among candidate mechanisms of cellular memory needs lineage trees that are at once deep and precise, as the BMSC data are, with twenty-six kin pairs up to D = 12.

\section{BMSC dataset and experimental kin correlations}

We report in the following table a summary of our experimental dataset.  Cell cultures were established with primary human BMSC. All  colonies are clonal and single-cell derived, and grow in isolation from others.  More information on the time-lapse can be found in the Methods section of the main text and in \cite{allegrezza2026lineage}. The table reports values for individual lineages obtained, for the first time, by tracking the cells up to the $8^{\rm th}$ generation.

\begin{table}[H]
\label{tab:colonies}
\begin{ruledtabular}
\begin{tabular}{llllllllll}
experiment & DT (min) & donor & age & sex & passage & colony & $N_{\rm inactive}$ & $N_{k=8}$ & $N$ \\
\hline
20230113 & 20 & 5 & 35 & M & 0 & 01 & 21 & 202 & 445 \\
 &  &  &  &  &  & 07 & 1 & 254 & 509 \\
 &  &  &  &  &  & 08 & 19 & 200 & 437 \\
 &  &  &  &  &  & 09 & 22 & 40 & 123 \\
\hline
20230503 & 20 & 6 & 32 & M & 0 & 13 & 33 & 164 & 393 \\
 &  &  &  &  &  & 16 & 27 & 110 & 273 \\
\hline
20240627 & 15 & 7 & 65 & F & 2 & 03 & 46 & 124 & 339 \\
 &  &  &  &  &  & 04 & 22 & 0 & 59 \\
 &  &  &  &  &  & 06 & 28 & 4 & 63 \\
\hline
20240924 & 15 & 7 & 65 & F & 1 & 05 & 25 & 46 & 141 \\
 &  &  &  &  &  & 12 & 49 & 52 & 201 \\
\hline
20241017 & 15 & 10 & 62 & F & 1 & 02 & 1 & 254 & 509 \\
 &  &  &  &  &  & 05 & 37 & 62 & 197 \\
 &  &  &  &  &  & 09 & 17 & 68 & 169 \\
 &  &  &  &  &  & 11 & 27 & 170 & 393 \\
 &  &  &  &  &  & 16 & 7 & 232 & 477 \\
\hline
20241112 & 15 & 10 & 62 & F & 1 & 02 & 21 & 210 & 461 \\
 &  &  &  &  &  & 05 & 3 & 244 & 493 \\
\hline
20241203 & 15 & 10 & 62 & F & 1 & 03 & 9 & 130 & 277 \\
 &  &  &  &  &  & 07 & 41 & 22 & 125 \\
 &  &  &  &  &  & 09 & 15 & 192 & 413 \\
\hline
20250313 & 15 & 9 & 45 & M & 2 & 03 & 2 & 252 & 507 \\
 &  &  &  &  &  & 14 & 22 & 44 & 131 \\
\hline
20250328 & 15 & 12 & 43 & F & 1 & 02 & 6 & 226 & 463 \\
 &  &  &  &  &  & 06 & 4 & 236 & 479 \\
 &  &  &  &  &  & 11 & 16 & 212 & 455 \\
 &  &  &  &  &  & 12 & 31 & 40 & 141 \\
 &  &  &  &  &  & 16 & 13 & 222 & 469 \\
\hline
20250612 & 15 & 12 & 43 & F & 1 & 07 & 8 & 214 & 443 \\
 &  &  &  &  &  & 09 & 68 & 28 & 191 \\
\hline
20250626 & 15 & 12 & 43 & F & 3 & 03 & 19 & 200 & 437 \\
 &  &  &  &  &  & 05 & 13 & 196 & 417 \\
\end{tabular}
\end{ruledtabular}
\caption{Colony data. For each colony: experiment date, time-lapse interval, donor, age, sex and passage of the cells, number of non-dividing `inactive' cells ($N_{\rm inactive}$), number of cells at generation 8 ($N_{k=8}$), and total number of cells in the lineage ($N$), given by the sum of cells occurring at generation $k=0,1,\dots 8$. This last number corresponds to the total number of nodes in the colony tree. Due to the presence of inactive cells, the number of cells at generation $8$ is less than $2^8=256$. 
}
\end{table}

\eject
We report here the complete set of BMSC correlations measured in this work.

\begin{table}[H]
\renewcommand{\arraystretch}{1.3}
\begin{ruledtabular}
\begin{tabular}{ccl@{\hspace{22mm}}ccl}
$(u,d)$ & $\rho(u,d)$ & & $(u,d)$ & $\rho(u,d)$ & \\
\hline
$(1,0)$ & $+0.037 \pm 0.021$ & $\rho_\mathrm{md}$ & $(5,1)$ & $-0.018 \pm 0.049$ &  \\
$(1,1)$ & $+0.383 \pm 0.030$ & $\rho_\mathrm{ss}$ & $(4,3)$ & $+0.033 \pm 0.029$ &  \\
$(2,0)$ & $+0.016 \pm 0.028$ & $\rho_\mathrm{GmGd}$ & $(5,2)$ & $+0.002 \pm 0.041$ &  \\
$(2,1)$ & $+0.054 \pm 0.021$ &  & $(6,1)$ & $-0.038 \pm 0.044$ &  \\
$(3,0)$ & $+0.013 \pm 0.030$ &  & $(4,4)$ & $+0.064 \pm 0.044$ &  \\
$(2,2)$ & $+0.180 \pm 0.027$ & $\rho_\mathrm{cc}$ & $(5,3)$ & $-0.015 \pm 0.029$ &  \\
$(3,1)$ & $+0.001 \pm 0.025$ &  & $(6,2)$ & $-0.067 \pm 0.043$ &  \\
$(4,0)$ & $-0.028 \pm 0.036$ &  & $(5,4)$ & $-0.017 \pm 0.028$ &  \\
$(3,2)$ & $+0.044 \pm 0.028$ &  & $(6,3)$ & $-0.012 \pm 0.045$ &  \\
$(4,1)$ & $-0.008 \pm 0.034$ &  & $(5,5)$ & $+0.042 \pm 0.033$ &  \\
$(5,0)$ & $-0.038 \pm 0.041$ &  & $(6,4)$ & $-0.034 \pm 0.037$ &  \\
$(3,3)$ & $+0.084 \pm 0.032$ &  & $(6,5)$ & $-0.045 \pm 0.029$ &  \\
$(4,2)$ & $-0.015 \pm 0.031$ &  & $(6,6)$ & $+0.015 \pm 0.039$ &  \\
\end{tabular}
\end{ruledtabular}
\caption{{\bf All kin correlations measured in BMSC lineage trees.}
Pearson correlations $\rho(u,d)$ of the cell-cycle time between two cells separated by $u$ steps up and $d$ steps down, so that their genealogical
distance is $D=u+d$ (by convention $u\ge d$). Horizontal pairs are those with $u=d$, vertical pairs those
with $d=0$; the third column gives the shorthand name used in the literature.
 All lineages are tracked up to the birth of the eighth generation, so that cell-cycle times are measured up to the seventh. 
Errors are determined as explained in Sec.~\ref{sec:intra-colony-errors} from 32 colonies in 11 independent
experiments. We report only the correlations for which at least two points are available in the finite-size
scaling used to remove the bias of the estimator; this excludes the pair $(6,0)$ and all pairs 
$(7,d)$.}
\label{tab:all_correlations}
\end{table}



\section{Published kin correlations and the test of the RMT prediction}

The RMT parameter-free prediction, $\rho_\mathrm{cc}\approx\rho_\mathrm{ss}^2$, requires only
the sister--sister and cousin--cousin correlations of the cell-cycle time, so it can be tested on
any lineage dataset that reaches the second generation. We collected every such dataset we could
find in the literature, from bacteria to primary, immortalized and cancer mammalian cells. The
resulting fourteen systems are listed in Table~\ref{tab:SI_all_systems} and plotted in Fig.6 of the main text.

Six of the fourteen systems report Spearman rather than Pearson correlations. For jointly Gaussian
variables the two are related by $\rho_P = 2\sin(\pi\rho_S/6)$ \cite{kruskal1958ordinal}, a
correction of at most $0.018$ over the whole range of $\rho$, and therefore much smaller than any
of the error bars in Table~\ref{tab:SI_all_systems}; this is also what is found empirically on some
lineage data \cite{kuchen2020hidden}. Applying the correction to those six systems moves the fitted slope from
$1.000\pm0.062$ to $1.002\pm0.059$ and the intercept from $-0.006\pm0.024$ to $-0.007\pm0.023$, and
changes no individual deviation by more than $0.1\sigma$. We nevertheless prefer to quote each value exactly
as its source reports it: the relation above holds for Gaussian distributed variables, whereas
cell-cycle times are markedly non-Gaussian, so that the converted Pearson value would correspond to 
nothing clear.

\subsection{Origin of the published values}

Kin correlations are often re-extracted from older experiments by later authors, and the same
experiment can therefore appear in the literature with several sets of numbers. We adopted three
criteria, applied uniformly.

\emph{(i) The original over the recompilation.} Whenever a correlation is published both by the
group that performed the experiment and in a later compilation, we quote the original. In some cases the
original contains no kin correlations at all, and a reanalysis is the only source available: the
two \emph{S. elongatus} datasets of Martins \emph{et al.}, whose main text and supplementary
appendix report none, the \emph{S. elongatus} dataset of Yang \emph{et al.}, the
\emph{M. smegmatis} dataset of Priestman \emph{et al.}, and the EMT6 dataset of
Collyn-d'Hooghe \emph{et al.}; the grandmother--granddaughter correlation of HCT116 is likewise
available only from a reanalysis.

\emph{(ii) The error bars of the group that did the experiment.} Where both exist, the original
error bars are in every case we checked the more conservative ones. The reanalyses of
\cite{hughes2022patterns} reproduce the original central values faithfully, but with uncertainties
narrower by a factor $1.7$ for HCT116 and by a factor $3$ to $4$ for NIH 3T3. The likely reason is
the resampling unit: an error estimated by bootstrapping over all kin pairs treats pairs within the
same tree as independent, whereas a bootstrap over whole lineage trees, as performed by
\cite{kuchen2020hidden}, propagates the correlations between them. This is a statement about
method, and it is the main practical reason for criterion~(i).

\emph{(iii) The unperturbed condition, pooled over generations.} Where a source reports several
experimental conditions we quote the control one; where it separates replicates we quote their mean
with the standard error between them. Correlations are pooled over generations, as in our own BMSC
analysis, so that each kin correlation is estimated on all the pairs the trees provide.

\begin{table*}
\fontsize{6}{7.2}\selectfont
\renewcommand{\arraystretch}{1.25}
\setlength{\tabcolsep}{3pt}
\begin{ruledtabular}
\begin{tabular}{llcccccccc}
 & & & & & & \multicolumn{2}{c}{RMT prediction $\rho_\mathrm{cc}\approx\rho_\mathrm{ss}^2$} & & \\
\cline{7-8}
cells & type & est. & $\rho_\mathrm{md}$ & $\rho_\mathrm{ss}$ & $\rho_\mathrm{cc}$ & $\rho_\mathrm{ss}^2$ & deviation & $\rho_\mathrm{GmGd}$ & EPR $\sigma$ (bits) \\
\hline
BMSC & human primary & P & $0.04\pm0.02$ & $0.38\pm0.03$ & $0.18\pm0.03$ & $0.15\pm0.02$ & $1.0\sigma$~\checkmark & $0.02\pm0.03$ & $0.9\pm0.1$ \\
NIH 3T3 \cite{mura2019mathematical} & mouse immortalz. & P & $0.40\pm0.08$ & $0.60\pm0.05$ & $0.30\pm0.18$ & $0.36\pm0.06$ & $0.3\sigma$~\checkmark & $0.03\pm0.18$ & $2.1\pm0.8$ \\
TET21N \cite{kuchen2020hidden} & human cancer & S & $0.22\pm0.11$ & $0.59\pm0.05$ & $0.26\pm0.06$ & $0.35\pm0.06$ & $1.0\sigma$~\checkmark & $-0.03\pm0.04$ & $2.2\pm0.5$ \\
L1210 \cite{sandler2015lineage} & mouse cancer & S & $0.04\pm0.08$ & $0.71\pm0.07$ & $0.58\pm0.07$ & $0.50\pm0.10$ & $0.6\sigma$~\checkmark & -- & -- \\
\quad\emph{reanalysis} \cite{mosheiff2018inheritance} &  & S & $0.03\pm0.07$ & $0.88\pm0.02$ & $0.60\pm0.05$ & $0.77\pm0.04$ & $2.9\sigma$~$\times$ & -- & -- \\
EMT6 \cite{collyn1977time,mosheiff2018inheritance} & mouse cancer & S & $0.43\pm0.09$ & $0.80\pm0.05$ & $0.77\pm0.05$ & $0.64\pm0.08$ & $1.4\sigma$~\checkmark & -- & -- \\
HCT116 \cite{chakrabarti2018hidden} & human cancer & P & $-0.03\pm0.11$ & $0.73\pm0.05$ & $0.34\pm0.12$ & $0.53\pm0.07$ & $1.4\sigma$~\checkmark & $-0.08\pm0.23$ & $4.3\pm1.6$ \\
FUCCI-HeLa \cite{govindaraj2022transcriptional} & human cancer & P & $0.27\pm0.09$ & $0.67\pm0.09$ & $0.37\pm0.10$ & $0.45\pm0.12$ & $0.5\sigma$~\checkmark & -- & -- \\
HeLa \cite{froese1964distribution} & human cancer & P & $0.12$ & $0.90\pm0.05$ & $0.83\pm0.09$ & $0.81\pm0.09$ & $0.2\sigma$~\checkmark & -- & -- \\
\hline
\emph{S. elongatus} $\Delta kaiBC$ \cite{martins2018cell,hughes2022patterns} & cyanobact. & P & $-0.02\pm0.03$ & $0.48\pm0.03$ & $0.26\pm0.02$ & $0.23\pm0.03$ & $0.8\sigma$~\checkmark & $0.12\pm0.03$ & $1.0\pm0.2$ \\
\emph{S. elongatus} (Martins) \cite{martins2018cell,hughes2022patterns} & cyanobact. & P & $-0.25\pm0.02$ & $0.63\pm0.03$ & $0.40\pm0.02$ & $0.40\pm0.04$ & $0.1\sigma$~\checkmark & $-0.16\pm0.03$ & $3.1\pm0.4$ \\
\emph{S. elongatus} (Yang) \cite{yang2010circadian,mosheiff2018inheritance} & cyanobact. & S & $-0.33\pm0.10$ & $0.91\pm0.04$ & $0.78\pm0.05$ & $0.83\pm0.07$ & $0.5\sigma$~\checkmark & -- & -- \\
\emph{E. coli} \cite{mosheiff2018inheritance} & bacterium & S & $-0.06\pm0.25$ & $0.35\pm0.09$ & $0.12\pm0.09$ & $0.12\pm0.06$ & $0.0\sigma$~\checkmark & -- & -- \\
\emph{C. glutamicum} \cite{mosheiff2018inheritance} & bacterium & S & $-0.21\pm0.12$ & $0.19\pm0.09$ & $-0.05\pm0.11$ & $0.04\pm0.03$ & $0.7\sigma$~\checkmark & -- & -- \\
\emph{M. smegmatis} \cite{priestman2017mycobacteria,hughes2022patterns} & mycobacterium & P & $-0.16\pm0.04$ & $0.55\pm0.033$ & $0.05\pm0.04$ & $0.30\pm0.03$ & $4.7\sigma$~$\times$ & $-0.05\pm0.05$ & $1.9\pm0.3$~($\star$) \\
\end{tabular}
\end{ruledtabular}
\caption{{\bf Kin correlations used to test the RMT prediction.}
Mother--daughter, sister--sister, cousin--cousin and grandmother--granddaughter correlations of the
cell-cycle time, for every system in which $\rho_\mathrm{ss}$ and $\rho_\mathrm{cc}$ are both available.
Each value is quoted exactly as its source gives it, Pearson (P) or Spearman (S) as marked, with no
conversion between the two. Error bars are those published by the group that performed the experiment.
The deviation from the RMT prediction is defined as, 
$|\rho_\mathrm{cc}-\rho_\mathrm{ss}^2|/\sqrt{\sigma_\mathrm{cc}^2+\sigma_{\mathrm{ss}^2}^2}$, and the symbol
\checkmark\ marks the systems consistent with the RMT prediction within two standard errors.
The entropy production rate (EPR) $\sigma$ is calculated according to the RMT formula,
$\sigma= (\rho_\mathrm{ss}-\rho_\mathrm{GmGd})/(1-\rho_\mathrm{ss})$, and converted into bits per
division by dividing by $\ln 2$.
($\star$): the value for \emph{M. smegmatis} is not reliable, as the RMT prediction is not obeyed in that system.
The second L1210 line is not an independent experiment: it is the same data reanalysed over the second
generation only, 87 lineages \cite{mosheiff2018inheritance}, against the pooled analysis of the
original work, and it is not used in the fit of the main text, as we used for all data the pooled analysis, 
consistently with criterion~(iii).}
\label{tab:SI_all_systems}
\end{table*}

\subsection{Notes on individual systems}

\paragraph{BMSC.} This work.

\paragraph{NIH 3T3 \cite{mura2019mathematical}.} We quote the correlations of Fig.~S3A with their
published uncertainties.

\paragraph{TET21N \cite{kuchen2020hidden}.} Mean over the three biological replicates of Fig.~1E,
with the standard error between them; the grandmother--granddaughter correlation is read the same
way. This is the dataset on which the two-dimensional models discussed in the main text were
originally fitted.

\paragraph{L1210 \cite{sandler2015lineage,mosheiff2018inheritance}.} The two L1210 lines of
Table~\ref{tab:SI_all_systems} are the same experiment analysed in two different ways; only the
first is used in the fit of the main text, since including both would enter the same experiment
twice. The original work pools pairs over
generations and over eleven experiments; the reanalysis of \cite{mosheiff2018inheritance} restricts
the analysis to the second generation. Cousins first exist at the second generation,
so the restriction removes almost no cousin pairs but a large fraction of the sister pairs, which
is why $\rho_\mathrm{ss}$ moves from $0.71$ to $0.88$ while $\rho_\mathrm{cc}$ moves only from
$0.58$ to $0.60$. We quote the pooled analysis, consistently with criterion~(iii). 

\paragraph{EMT6 \cite{collyn1977time,mosheiff2018inheritance}.} The 1977 paper reports no
cousin correlations, and the values we quote come from a later reanalysis. The original authors
state that cycle time, dispersion and correlations all increase with the age of the culture, so
this system is explicitly non-stationary; the entry should be read with that in mind.

\paragraph{HCT116 \cite{chakrabarti2018hidden}.} The three correlations are from the main text of
the original work. We use the untreated condition; the value $\rho_\mathrm{md}=0.07$ quoted
elsewhere refers to the full tree, cisplatin-treated branches included. The
grandmother--granddaughter correlation is available only from \cite{hughes2022patterns}.

\paragraph{FUCCI-HeLa \cite{govindaraj2022transcriptional}.} Two
serum conditions reported separately; we quote the standard $10\%$ condition. The trees reach the
second generation only, so no grandmother--granddaughter correlation is available.

\paragraph{HeLa \cite{froese1964distribution}.} The four series of the original work give
$\rho_\mathrm{ss}=0.98$, $0.95$, $0.91$ and $0.77$, whose mean and standard error are the
$0.90\pm0.05$ we quote; $\rho_\mathrm{cc}=0.83$ is measured in Series~II, and
$\rho_\mathrm{md}=0.12$ is the overall value. Froese reports no uncertainties on $\rho_\mathrm{cc}$, hence 
we conservatively assign the same uncertainty as the one propagated to
$\rho_\mathrm{ss}^2$, namely $0.09$. A Fisher interval based on the $\sim 30$ colonies followed
in that series would give $0.06$, so this choice gives the system a smaller weight in the fit
of the main text, not a larger one.
Of the early literature, this is the only dataset in which the cousin--cousin correlation 
was measured at all.

\paragraph{S. elongatus \cite{martins2018cell,yang2010circadian,hughes2022patterns,mosheiff2018inheritance}.}
Three independent experiments: the wild type and the circadian-clock-deficient mutant
$\Delta kaiBC$ of Martins \emph{et al.}, and the dataset of Yang \emph{et al.} None of the original
papers reports kin correlations. The data of Martins \emph{et al.} have been reanalysed
independently twice, in Spearman \cite{mosheiff2018inheritance}, giving
$(\rho_\mathrm{ss},\rho_\mathrm{md},\rho_\mathrm{cc})=(0.63,-0.16,0.34)$ for the wild type and
$(0.41,-0.17,0.21)$ for the mutant, and in Pearson \cite{hughes2022patterns}, giving
$(0.63,-0.25,0.40)$ and $(0.48,-0.02,0.26)$; the Spearman values are equal to or slightly smaller
in magnitude than the Pearson ones, and the only appreciable difference is in $\rho_\mathrm{md}$
of the mutant --- the one quantity the prediction does not use. We quote the Pearson reanalysis.

\paragraph{E. coli  and C. glutamicum \cite{mosheiff2018inheritance}.} Correlations
measured by the authors on their own data.

\paragraph{M. smegmatis  \cite{priestman2017mycobacteria,hughes2022patterns}.} The original
paper \cite{priestman2017mycobacteria} reports no kin correlations, hence the only available data are those of the
reanalysis of \cite{hughes2022patterns}. This is the single system that violates the RMT prediction.
Here, however, the interdivision times are not measured directly---images were
acquired every $15$ minutes, against a mean cycle of $2.5$ hours---but
obtained as the difference between two instants interpolated from
exponential fits to the single-cell growth curves \cite{priestman2017mycobacteria}. 


\end{document}